\documentclass[11pt,a4paper]{article}
\usepackage{iftex}

\ifPDFTeX
  \ifdefined\pdfinfoomitdate\pdfinfoomitdate=1\relax\fi
  \ifdefined\pdfsuppressptexinfo\pdfsuppressptexinfo=-1\relax\fi
\fi

\ifPDFTeX\usepackage[utf8]{inputenc}\fi

\usepackage[
  a4paper,
  textwidth=6.5in,
  top=1in,
  headheight=14pt,
  headsep=25pt,
  bottom=16mm,
  includefoot,
  footskip=18pt,
]{geometry}
\usepackage{setspace}

\usepackage{
  amsmath,
  amssymb,
  amsthm,
  mathtools,
  mathrsfs,
  dsfont,
  array
}
\allowdisplaybreaks
\usepackage{xifthen}

\usepackage[T1]{fontenc}
\usepackage{mathpazo,tgpagella}
\usepackage{bm}
\ifXeTeX
  \usepackage[protrusion=true]{microtype}
\else
  \usepackage[tracking=true,expansion=true,protrusion=true]{microtype}
\fi
\usepackage{etoolbox}

\usepackage{xcolor}
\definecolor{Black}{RGB}{0, 0, 0}
\definecolor{White}{RGB}{255, 255, 255}
\definecolor{Gray}{RGB}{127, 127, 127}
\definecolor{LightGray}{RGB}{216, 216, 216}
\definecolor{Orange}{RGB}{237, 125, 49}
\definecolor{LightOrange}{RGB}{251, 229, 214}
\definecolor{Yellow}{RGB}{255, 192, 0}
\definecolor{LightYellow}{RGB}{255, 242, 200}
\definecolor{Blue}{RGB}{0, 0, 255}
\definecolor{LightBlue}{RGB}{222, 235, 247}
\definecolor{Green}{RGB}{0, 128, 0}
\definecolor{LightGreen}{RGB}{226, 240, 217}
\definecolor{Navy}{RGB}{30, 70, 235}
\definecolor{LightNavy}{RGB}{218, 227, 243}

\usepackage[boxed, commentsnumbered, linesnumbered, ruled, vlined]{algorithm2e}

\makeatletter
\ifXeTeX\else
\ifdefstring{\MT@version}{2025/02/11 v3.2a}{%
  \def\ManuscriptPatchShowHyphens#1#2#3#4#5{%
    \MT@exp@cs\patchcmd{showhyphens }
      {\color@begingroup}{\color@begingroup\pdfadjustspacing\z@}
      {}{\PackageError{manuscript}{Unable to patch showhyphens}{Update microtype to version 3.2b or later.}}}
  \patchcmd{\MT@setup@expansion}
    {\MT@ifdefined@n@TF{showhyphens }}
    {\ManuscriptPatchShowHyphens}
    {}{\PackageError{manuscript}{Unable to patch microtype expansion setup}{Update microtype to version 3.2b or later.}}%
}{}%
\fi
\makeatother

\usepackage{titlesec,needspace}

\usepackage[
  plainpages=false,
  pagebackref=true,
  colorlinks=true,
  linkcolor=Navy,
  citecolor=Green,
  urlcolor=Green,
]{hyperref}

\renewcommand*{\backref}[1]{}
\renewcommand*{\backrefalt}[4]{\ifcase#1\or#2\else#2\fi}
\patchcmd{\thebibliography}
  {\section*{\refname}}
  {\phantomsection\section*{\refname}\addcontentsline{toc}{section}{\refname}}
  {}{\PackageError{manuscript}{Unable to add bibliography to contents}{}}

\usepackage{enumitem}
\setlist[itemize]{noitemsep, topsep=0pt}

\usepackage{prettyref}
\usepackage[nameinlink,capitalise,noabbrev]{cleveref}
\crefname{section}{Section}{Sections}
\crefname{subsection}{Section}{Sections}
\crefname{appendix}{Appendix}{Appendices}

\usepackage{thmtools}
\makeatletter
\@ifundefined{newcounteralias}{}{%
  \renewcommand\thmt@autorefsetup{%
    \@xa\def\csname\thmt@envname autorefname\@xa\endcsname
      \@xa{\thmt@thmname}}%
}
\makeatother
\declaretheorem[name=Theorem,numberwithin=section]{theorem}

\newcommand{\newthm}[4][]{%
  \declaretheorem[name=#2, sibling=theorem,
    refname={#2,#3}, Refname={#2,#3}, #1]{#4}}

\newthm{Lemma}{Lemmas}{lemma}
\newthm{Observation}{Observations}{observation}
\newthm{Claim}{Claims}{claim}
\newthm{Fact}{Facts}{fact}
\newthm{Property}{Properties}{property}
\newthm{Proposition}{Propositions}{proposition}
\newthm{Corollary}{Corollaries}{corollary}
\newthm{Conjecture}{Conjectures}{conjecture}
\newthm{Hypothesis}{Hypotheses}{hypothesis}

\newthm[style=definition]{Remark}{Remarks}{remark}
\newthm[style=definition]{Condition}{Conditions}{condition}
\newthm[style=definition]{Definition}{Definitions}{definition}
\newthm[style=definition]{Problem}{Problems}{problem}
\newthm[style=definition]{Example}{Examples}{example}
\newthm[style=definition]{Assumption}{Assumptions}{assumption}
\newthm[style=definition]{Question}{Questions}{question}
\newthm[style=definition]{Notation}{Notations}{notation}
\newthm[style=definition]{Construction}{Constructions}{construction}

\makeatletter
\newcommand*{\FixTheoremHyperAnchor}[1]{%
  \@namedef{theH#1}{\theHsection.\arabic{theorem}}%
}
\forcsvlist{\FixTheoremHyperAnchor}{%
  theorem,lemma,observation,claim,fact,property,proposition,corollary,%
  conjecture,hypothesis,remark,condition,definition,problem,example,%
  assumption,question,notation,construction}
\makeatother

\makeatletter
\newcommand*{\brainberry@newnamedref}[2]{%
  \newrefformat{#1}{\hyperref[##1]{#2~\ref*{##1}}}}
\brainberry@newnamedref{thm}{Theorem}
\brainberry@newnamedref{lem}{Lemma}
\brainberry@newnamedref{ppt}{Property}
\brainberry@newnamedref{pps}{Proposition}
\brainberry@newnamedref{def}{Definition}
\brainberry@newnamedref{problem}{Problem}
\brainberry@newnamedref{cor}{Corollary}
\brainberry@newnamedref{fig}{Figure}
\brainberry@newnamedref{tab}{Table}
\brainberry@newnamedref{fact}{Fact}
\brainberry@newnamedref{claim}{Claim}
\brainberry@newnamedref{alg}{Algorithm}
\brainberry@newnamedref{cond}{Condition}
\brainberry@newnamedref{obs}{Observation}
\brainberry@newnamedref{item}{Item}
\brainberry@newnamedref{step}{Step}
\brainberry@newnamedref{cons}{Constraint}
\brainberry@newnamedref{app}{Appendix}
\brainberry@newnamedref{line}{Line}
\brainberry@newnamedref{rem}{Remark}
\makeatother
\newrefformat{eq}{\hyperref[#1]{(\ref*{#1})}}

\ExplSyntaxOn
\regex_const:Nn \c__brainberry_appendix_anchor_regex
  { \A ( appendix \. | (sub)* section \. [A-Z]+ ( \. | \Z ) ) }
\cs_new_protected:Npn \brainberrysectionrefname #1
  {
    \exp_args:NNe \regex_match:NnTF
      \c__brainberry_appendix_anchor_regex
      { \getrefbykeydefault{#1}{anchor}{} }
      { Appendix }
      { Section }
  }
\ExplSyntaxOff
\newrefformat{sec}{\hyperref[#1]{\brainberrysectionrefname{#1}~\ref*{#1}}}

\newcommand{\pref}{\prettyref}
\newcommand{\conditionref}[1]{\hyperref[#1]{\textup{\ref*{#1}}}}

\makeatletter
\renewenvironment{proof}[1][\proofname]{\par
  \pushQED{\qed}%
  \normalfont \topsep6\p@\@plus6\p@\relax
  \trivlist
  \item[\hskip\labelsep
              \phantomsection
              \itshape
              #1\@addpunct{.}]\ignorespaces
}{%
  \popQED\endtrivlist\@endpefalse
}
\makeatother

\renewcommand{\epsilon}{\varepsilon}

\newcommand{\Z}{\mathbb{Z}}

\newcommand{\R}{\mathbb{R}}

  \let\Pr\relax
  \DeclareMathOperator{\Pr}{Pr}
  \newcommand{\E}{\mathbb E}


\newcommand{\set}[2][]{%
  \ifthenelse{\isempty{#1}}
    {\left\{#2\right\}}
    {\left\{#2\right\}_{#1}}%
}


\DeclareMathOperator{\Cov}{Cov}
\DeclareMathOperator{\osc}{osc}

\newcommand{\DTV}[2]{\mathrm{d}_{\mathrm{TV}}\left({#1},{#2}\right)}

\let\eps\epsilon

\newcommand{\Id}{\textnormal{Id}}

\DeclareMathOperator{\Var}{Var}
\DeclareMathOperator{\vbl}{vbl}

\makeatletter
\patchcmd{\algocf@caption@algo}
  {\hyper@refstepcounter{algocf}}
  {\hyper@makecurrent{algocf}}
  {}{\PackageError{manuscript}{Unable to defer algorithm anchors}{}}
\pretocmd{\algocf@captiontext}
  {\leavevmode\Hy@raisedlink{\hyper@anchorstart{\@currentHref}\hyper@anchorend}}
  {}{\PackageError{manuscript}{Unable to anchor algorithm captions}{}}
\makeatother
\titlespacing*{\section}{0pt}{2.2ex plus .6ex minus .3ex}{1.1ex plus .2ex}
\titlespacing*{\subsection}{0pt}{1.8ex plus .5ex minus .3ex}{.8ex plus .2ex}
\titlespacing*{\subsubsection}{0pt}{1.5ex plus .4ex minus .2ex}{.6ex plus .2ex}
\setlist[itemize]{itemsep=0pt, parsep=0pt, topsep=2pt, partopsep=0pt}
\setlist[enumerate]{itemsep=0pt, parsep=0pt, topsep=2pt, partopsep=0pt}
\setlength{\emergencystretch}{2em}
\setlength{\parfillskip}{0pt plus .8\textwidth}
\setstretch{1.1}
\AtBeginDocument{%
  \setlength{\abovedisplayskip}{5pt plus 2pt minus 2pt}%
  \setlength{\belowdisplayskip}{5pt plus 2pt minus 2pt}%
  \setlength{\abovedisplayshortskip}{2pt plus 2pt}%
  \setlength{\belowdisplayshortskip}{4pt plus 2pt minus 2pt}}
\setlength{\textfloatsep}{12pt plus 2pt minus 3pt}
\setlength{\intextsep}{10pt plus 2pt minus 3pt}
\allowdisplaybreaks[1]
\clubpenalty=10000
\widowpenalty=10000
\widowpenalties 3 10000 10000 0
\displaywidowpenalty=10000
\raggedbottom
\AtBeginEnvironment{proof}{\Needspace{4\baselineskip}}
\AtBeginEnvironment{theorem}{\Needspace{6\baselineskip}}

\newcommand{\ind}{\mathbf{1}}

\numberwithin{equation}{section}

\setcounter{tocdepth}{1}
\let\brainberrymathbb\mathbb
\renewcommand{\mathbb}[1]{\ifstrequal{#1}{1}{\mathds{1}}{\brainberrymathbb{#1}}}
\newenvironment{manuscriptpart}{\par}{\par}
\makeatletter
\renewcommand{\@maketitle}{%
  \begingroup
  \centering
  \let\footnote\thanks
  {\LARGE\@title\par}
  \vspace{.8em}%
  {\large\begin{tabular}[t]{c}\@author\end{tabular}\par}
  \ifx\@date\@empty\else\medskip{\large\@date\par}\fi
  \endgroup}
\newcommand{\manuscriptcontents}{%
  \par\medskip
  \begingroup\normalsize\setstretch{1}%
  \patchcmd{\l@section}{1.0em \@plus\p@}{.5em \@plus\p@}{}{}%
  \tableofcontents
  \endgroup
  \par\medskip}
\makeatother
\usepackage{graphicx}
\makeatletter
\patchcmd{\@maketitle}{\vspace{.8em}}{\vspace{1.8em}}{}{}
\makeatother

\title{Single-Site Glauber Dynamics Samples Solutions\\
of Random $k$-SAT up to Reconstruction}
\author{%
  Chunyang Wang\thanks{National Institute of Informatics, Tokyo, Japan.
    Email: \href{mailto:c_wang@nii.ac.jp}{\texttt{c\_wang@nii.ac.jp}}.}
  \qquad
  Yitong Yin\thanks{\raggedright State Key Laboratory for Novel Software Technology,
    New Cornerstone Science Laboratory,
    Nanjing University, Nanjing, China.
    Emails:
    \href{mailto:yinyt@nju.edu.cn}{\texttt{yinyt@nju.edu.cn}} (Yitong Yin),
    \href{mailto:yixiaoyu@smail.nju.edu.cn}{\texttt{yixiaoyu@smail.nju.edu.cn}} (Yixiao Yu),
    \href{mailto:zhangyiyao@smail.nju.edu.cn}{\texttt{zhangyiyao@smail.nju.edu.cn}} (Yiyao Zhang).}
  \qquad
  Yixiao Yu\footnotemark[2]
  \qquad
  Yiyao Zhang\footnotemark[2]%
}
\date{}
\hypersetup{pdftitle={Single-Site Glauber Dynamics Samples Solutions of Random k-SAT up to Reconstruction},pdfauthor={Chunyang Wang, Yitong Yin, Yixiao Yu, Yiyao Zhang}}

\begin{document}
\pagenumbering{roman}
\maketitle
\thispagestyle{empty}
\vspace{2em}
\begin{abstract}
\setlength{\parskip}{5pt}
\setlength{\parindent}{0pt}
We give an efficient algorithm for almost-uniform sampling of solutions
to random $k$-SAT up to the reconstruction threshold.
For every sufficiently large fixed $k$ and every fixed density below
this threshold, the algorithm runs in time polynomial in $n$ and
$1/\eps$, where $\eps$ is the total variation error.
The reconstruction threshold was recently determined by
Wang, Yin, Yu, and Zhang (2026) to be
\[
 \alpha_{\mathrm{rec}}(k)=\frac{2^k}{k}
 \bigl(\ln k+\ln\ln k+\gamma_*+o_k(1)\bigr),
 \qquad \gamma_*\approx 0.871.
\]

We obtain this result by proving that single-site Glauber dynamics
can track equilibrium as the formula grows.
Starting from independent fair bits, we insert the clauses one at a
time and perform a fixed number of Glauber updates after each insertion.
With high probability over the formula, a single trajectory tracks
the uniform solution distribution of every successive prefix
in total variation.

Adding a clause can leave even an exact sample outside the new support.
We develop a general criterion for \emph{mixing after conditioning}
that combines a weak comparison of Dirichlet forms with a directional
weak Poincar\'e inequality controlling the change of mean under
conditioning.
\end{abstract}
\clearpage
\thispagestyle{empty}
\setcounter{tocdepth}{2}
\manuscriptcontents
\thispagestyle{empty}
\clearpage
\pagenumbering{arabic}

\section{Introduction}

How hard is it to sample almost uniformly from the solutions of a random $k$-SAT formula? Statistical physics ties this question to an experiment that starts with a uniform solution already in hand~\cite{KMRTSZ07,MRT11}.

Let $\Phi$ consist of $m$ independent uniform $k$-clauses on $n$ Boolean variables. Draw a uniform solution and choose a variable $v$ uniformly at random. Hide all values at distance less than $r$ from $v$, including the value at $v$ itself. How much do the remaining values, taken together, tell us about $v$ beyond what the formula alone reveals?

This is the \emph{reconstruction} problem. At low clause density $\alpha=m/n$, the expected absolute change in the probability that $v$ is true vanishes as we take $n$ and then $r$ to infinity. The infimum of the densities at which a positive effect persists is the \emph{reconstruction threshold} $\alpha_{\mathrm{rec}}(k)$ (\pref{sec:random-ksat}).

Reconstruction concerns a single typical variable in a sample from equilibrium. Sampling asks us to generate the entire joint law from the formula alone.
\begin{center}
\itshape
Can local dynamics sample almost uniformly in polynomial time all the way up to the onset of reconstruction?
\end{center}

We prove that the answer is yes for random $k$-SAT. For every sufficiently large fixed $k$ and every fixed $\delta>0$, the guarantee holds with high probability over the formula at each density $\alpha\le\alpha_{\mathrm{rec}}(k)-\delta$ (\pref{thm:main} and \pref{cor:sampling}).

\paragraph{Sampling as the formula grows.}
The random formula suggests its own initialization. Before the first clause, independent fair bits give an exact sample. Adding a clause conditions the current uniform distribution on one event. Our sampler tracks these distributions with a single evolving assignment.

Reveal the clauses one at a time. After each insertion run the same number of updates. Each update chooses a variable uniformly at random. If flipping it would preserve every currently satisfied clause, resample it with a fair coin. Otherwise leave it unchanged. We show that for any inverse-polynomial error, a polynomial number of updates per clause suffices to keep the law of the assignment within that error of uniform at the end of every stage.

\begin{figure}[htbp]
\centering
\includegraphics[width=.8\linewidth]{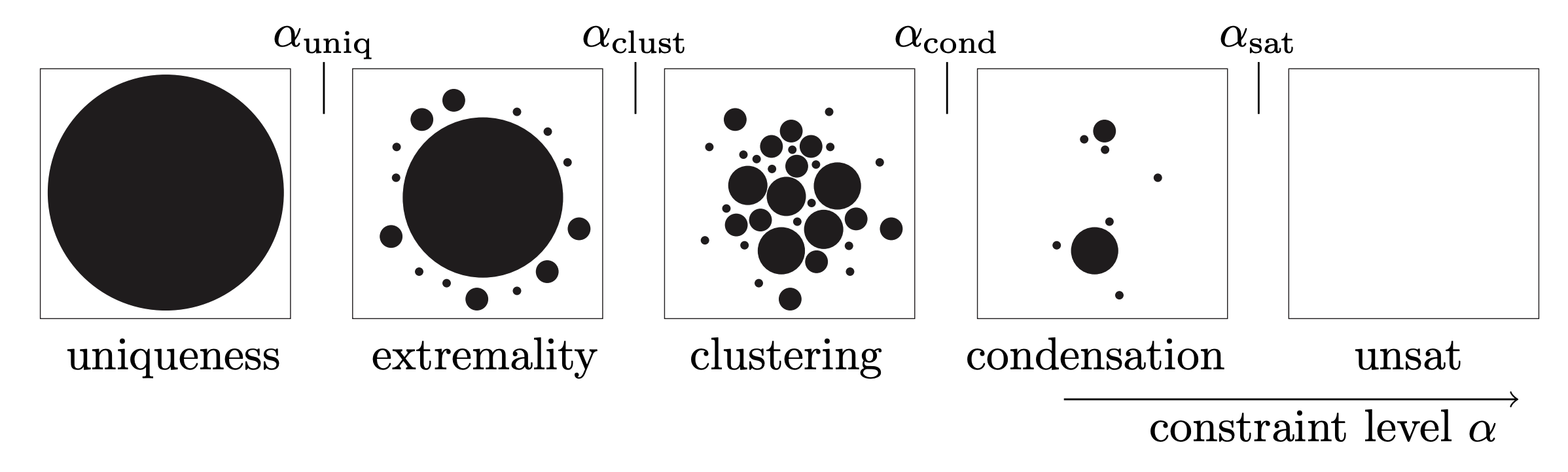}
\caption{Heuristic diagram of the solution-space geometry of a random $k$-SAT formula as the density $\alpha$ increases from left to right (reproduced from~\cite[Figure~1]{DSS22}, adapted from~\cite{KMRTSZ07}). The clustering threshold $\alpha_{\mathrm{clust}}$ is predicted to coincide with the reconstruction threshold $\alpha_{\mathrm{rec}}$.}
\label{fig:phase}
\end{figure}

\paragraph{Why reconstruction?}
Random $k$-SAT is the average-case counterpart of the classical satisfiability problem~\cite{Coo71}. It is a central model for studying phase transitions and computational complexity in random constraint satisfaction problems (CSPs)~\cite{MSL92,MPZ02,Ach09}.
The cavity method predicts that well before solutions disappear, the uniform distribution splits among exponentially many clusters of exponentially small mass~\cite{MPZ02,KMRTSZ07}. See \pref{fig:phase}.
In the one-step replica symmetry breaking (1RSB) description, the equations defining the onset of clustering at Parisi parameter $1$ coincide with the recursion for reconstruction on trees~\cite{MM06,KMRTSZ07,MRTS08}.
This identifies clustering with reconstruction in the statistical-physics prediction~\cite{GM07,KMRTSZ07}. The same picture predicts that local Markov chains can sample efficiently up to clustering and slow down exponentially beyond it~\cite{KMRTSZ07,ZK07,KZ10,ZK10}. Finding a solution may remain easy above clustering~\cite{ZK07}.

\paragraph{The gap between structure and algorithms.}
Wang, Yin, Yu, and Zhang~\cite[Theorem~1.2]{WYYZ26} determined the reconstruction threshold of random $k$-SAT,
\[
 \alpha_{\mathrm{rec}}(k)=\frac{2^k}{k}\bigl(\ln k+\ln\ln k+\gamma_*+o_k(1)\bigr),
 \qquad \gamma_*\approx 0.871.
\]
Our guarantee is stated in terms of $\alpha_{\mathrm{rec}}(k)$ itself. For each sufficiently large fixed $k$, it applies at every fixed density strictly below this threshold, regardless of the size of the $o_k(1)$ term. The dynamics need no estimate of the threshold.

Locating the threshold precisely has been subtle. An early calculation~\cite{MRTS08} predicted a constant term of $1$ in the parentheses above. Later work on hypergraph bicoloring and graph coloring~\cite{BS20} suggested that $1$ marks rigidity and that clustering occurs earlier. Rigorous results had been obtained for graph coloring~\cite{Sly09,MRT11} and, to leading order, for hypergraph bicoloring~\cite{MRT11}. For random $k$-SAT, non-reconstruction was previously known up to densities $2^k/\mathrm{poly}(k)$~\cite{CLWYY25}.

Up to densities approaching reconstruction asymptotically in $k$, a polynomial-time algorithm can join two supplied independent uniform solutions by a path of $O_k(n)$ single-variable flips with high probability~\cite[Theorem~1.1]{WYYZ26}. This leaves open how to generate either endpoint. Many such paths may pass through the same few transitions, so connectivity alone gives no mixing bound.

Previous polynomial-time sampling guarantees for random $k$-SAT~\cite{GGGY21,CGGGHMM24,HWY23,CLWYY25,HLY26} reached densities $2^k/k^c$ for constants $c\ge1$, at least a logarithmic factor below reconstruction.\footnote{While finalizing this manuscript,
we learned of concurrent work by Galanis, \v{S}tefankovi\v{c},
and Zhang~\cite{GSZ26} on sampling solutions of random $k$-SAT
up to the reconstruction threshold.}
Even for search, Coja-Oghlan's guarantee~\cite{CO10} reaches $(1-o_k(1))2^k(\ln k)/k$, matching only the leading term. Belief propagation guided decimation already fails at densities of order $2^k/k$~\cite{Coj11}.

\paragraph{From equilibrium to dynamics.}
Even a proof of rapid mixing from every solution of a fixed formula would leave the problem of finding a solution from which to start. At density zero we can start in exact equilibrium. At each insertion it then suffices to bound the error caused by conditioning on one new clause. For an observable that varies slowly along the chain, the key quantity is how much this conditioning changes its mean. Our criterion for \emph{mixing after conditioning} formalizes this idea (\pref{thm:insertion}). For random $k$-SAT, non-reconstruction bounds the effect of distant spins, and an overlap estimate controls the biases of the individual marginals. We use these two facts together with the random signs of the incoming clause to control the change of mean.

\subsection{Our results}

Write $\Phi=\Phi(k,n,m)=(c_1,\ldots,c_m)$ for the random formula on $[n]=\{1,\ldots,n\}$, with $n\ge k$.
Write $\Phi_i=(c_1,\ldots,c_i)$ for the first $i$ clauses and $\Phi_0$ for the empty formula. For a satisfiable formula $\Psi$, let $\mu_\Psi$ be the uniform distribution on its solution set $\Omega_\Psi$. Whenever $\Phi$ is satisfiable, the successive targets satisfy
\[
 \mu_{\Phi_0}=\operatorname{Unif}(\{-1,+1\}^n),
 \qquad
 \mu_{\Phi_i}=\mu_{\Phi_{i-1}}(\,\cdot\mid c_i\text{ is satisfied}\,).
\]
We call the process \emph{incremental Glauber dynamics}. We advance after $T$ updates even if some clauses remain unsatisfied. We therefore define the update on all assignments.

\begin{definition}[Glauber dynamics]\label{def:glauber}
Let $\Psi$ be a formula on $[n]$ and let $\sigma\in\{-1,+1\}^n$ (whose values $\sigma_v$ we also call \emph{spins}).
A step of the \emph{Glauber dynamics} for $\Psi$ from $\sigma$ proceeds as follows:
\begin{enumerate}[label=\textup{(\roman*)}]
\item Choose $v\in[n]$ uniformly at random.
\item If flipping $\sigma_v$ violates no clause of $\Psi$ currently satisfied by $\sigma$, resample $\sigma_v\sim\operatorname{Unif}(\{-1,+1\})$; otherwise leave $\sigma$ unchanged.
\end{enumerate}
\end{definition}

From a solution of $\Psi$, a step resamples $\sigma_v$ from its conditional distribution under $\mu_\Psi$ given the other variables, as in the usual Glauber dynamics for $\mu_\Psi$.

\begin{algorithm}[ht]
\caption{Incremental Glauber dynamics}\label{alg:sampler}
\SetKwInOut{Input}{Input}
\SetKwInOut{Output}{Output}
\Input{A $k$-SAT formula $\Phi=(c_1,\ldots,c_m)$ on $[n]$ and an integer step count $T\ge 1$.}
\Output{An assignment $\sigma\in\{-1,+1\}^n$.}
Draw $\sigma\sim\operatorname{Unif}(\{-1,+1\}^n)$\;
\For{$i\gets 1$ \KwTo $m$}{
 Update $\sigma$ by $T$ steps of the Glauber dynamics for $\Phi_i=(c_1,\ldots,c_i)$ (\pref{def:glauber})\;
}
\Return{$\sigma$}\;
\end{algorithm}

Suppose an insertion starts at a solution of $\Phi_{i-1}$. While $c_i$ is false, the update is exactly Glauber dynamics for $\Phi_{i-1}$. As soon as $c_i$ holds, the same rule gives Glauber dynamics on the solutions of $\Phi_i$. The sampler needs no estimate of the probability that a uniform solution of $\Phi_{i-1}$ satisfies $c_i$.

For a run of \pref{alg:sampler} with $T$ updates per insertion, let $X_0^{(T)}$ be the initial assignment and $X_i^{(T)}$ the assignment at the end of stage $i$. We condition on the ordered formula $\Phi$ and take the law over the initial assignment and the updates.

\begin{theorem}[Tracking equilibrium up to reconstruction]\label{thm:main}
Fix a sufficiently large integer $k$ and $\delta>0$. Let $\Phi=(c_1,\ldots,c_m)$ consist of independent uniform $k$-clauses on $n$ variables, where
\begin{equation}\label{eq:sampling-range}
 0\le \alpha=m/n\le\alpha_{\mathrm{rec}}(k)-\delta.
\end{equation}
There exists $c_0=c_0(k,\delta)>0$ such that, with probability $1-o_n(1)$ over $\Phi$, every prefix is satisfiable and
\[
 \max_{0\le i\le m}
 \DTV{\mathcal L(X_i^{(T)}\mid\Phi)}{\mu_{\Phi_i}}
 \le \eps
\]
simultaneously for every $\mathrm{e}^{-c_0 n}\le\eps<1$ and every integer $T\ge T_0:=\lceil n^7/\eps^3\rceil$.
At $T=T_0$, the entire run takes $O_k(n^9/\eps^3)$ time.
\end{theorem}

A single run tracks the uniform distribution at every stage. The choice $T=T_0$ requires no advance knowledge of the final density. The bound concerns the marginal law at each stage and allows correlations between successive assignments.

\begin{corollary}[Almost-uniform sampling up to reconstruction]\label{cor:sampling}
Under the hypotheses of \pref{thm:main}, there is an algorithm running in time polynomial in $n$ and $1/\eps$ for fixed $k$ and $\delta$ such that, with high probability over $\Phi$, for every $0<\eps<1$ its output law is within total variation distance $\eps$ of $\mu_\Phi$.
\end{corollary}
\begin{proof}
On the event in \pref{thm:main}, take $i=m$ for $\eps\ge\mathrm{e}^{-c_0 n}$. For smaller $\eps$, enumerate all assignments and choose uniformly among the satisfying ones. This gives an exact sample in time $O_k(n2^n)\le O_k(n\eps^{-(\ln 2)/c_0})$.
\end{proof}

\begin{remark}[Finding a solution]
Taking $\eps=1/n$ gives $T=n^{10}$ and running time $O_k(n^{12})$ for sufficiently large $n$. On the event in \pref{thm:main}, the final assignment violates the formula with probability at most $1/n$. Thus the guarantee for search extends the leading-order result of Coja-Oghlan~\cite{CO10} to include the $\ln\ln k$ and constant terms in the expansion of $\alpha_{\mathrm{rec}}(k)$.
\end{remark}

\paragraph{Mixing after conditioning.}
Consider a single insertion starting from an exact sample from $\mu_{\Phi_{i-1}}$. If $c_i$ excludes any old solution, this starting distribution gives positive mass to a set that has probability zero under $\mu_{\Phi_i}$. Thus even the ideal start lies outside the usual warm-start setting.

Our second main result treats this problem for a general reversible chain. Let $P$ be a Markov kernel on a finite set $\Omega$, reversible with respect to a probability distribution $\mu$. For $S\subseteq\Omega$ with $p=\mu(S)>0$, write $\mu_S=\mu(\cdot\mid S)$. Let $P_S$ follow $P$ except that each move from $S$ to $\Omega\setminus S$ is replaced by a self-loop. The set $S$ is closed under $P_S$, and $\mu_S$ is stationary.

Write $\mu P_S^T$ for the law after $T$ steps from $\mu$ and $\mathrm{d}_{\mathrm{TV}}$ for total variation distance. Since $\mu_S$ is stationary for $P_S$, the decomposition $\mu=p\mu_S+(1-p)\mu(\cdot\mid S^c)$ gives, for $p<1$,
\[
 \DTV{\mu P_S^T}{\mu_S}
   =(1-p)\,\DTV{\mu(\cdot\mid S^c)P_S^T}{\mu_S}.
\]
The error comes from the mass initially outside $S$. It depends on how quickly that mass enters $S$ and how it spreads out after entry. The old chain describes the first part of this evolution and the restriction to $S$ describes the second. Our criterion uses the Dirichlet forms of both chains.
Let $\mathcal E$ be the Dirichlet form of $P$ with respect to $\mu$,
\[
 \mathcal E(f,f)=\frac12\sum_{x,y\in\Omega}\mu(x)P(x,y)\bigl(f(x)-f(y)\bigr)^2,
\]
and let $\mathcal E_S$ be the Dirichlet form of $P_S$ on $S$ with respect to $\mu_S$ (the same sum with $\mu_S$ in place of $\mu$ and $x,y\in S$, for $f:S\to\R$).
Write $\osc(f)=\max f-\min f$.

\begin{theorem}[Mixing after conditioning]\label{thm:insertion}
Let $P$ be lazy (meaning $P(x,x)\ge 1/2$ for every $x\in\Omega$) and reversible with respect to $\mu$, and let $S$, $P_S$, $\mu_S$, $\mathcal{E}$, and $\mathcal{E}_S$ be as above. Suppose that the following two conditions hold with some $\Gamma,\omega,\eta\ge0$.
\begin{enumerate}[label=\textup{(\Roman*)},font=\bfseries,widest=II,leftmargin=*,align=left,itemsep=4pt]
\item\label{item:extension} \textup{\textbf{Weak comparison of Dirichlet forms.}}
Each $f:S\to\R$ has an extension $\overline f:\Omega\to\R$ with
\[
 \mathcal{E}(\overline f,\overline f)
 \le \Gamma\,\mathcal{E}_S(f,f)+\eta \osc(f)^2.
\]
\item\label{item:projected} \textup{\textbf{Directional weak Poincar\'e inequality.}}
For every $f:\Omega\to\R$,
\[
 \bigl(\E_\mu[f]-\E_{\mu_S}[f]\bigr)^2
 \le \omega\Bigl(\mathcal{E}(f,f)+\eta \osc(f)^2\Bigr).
\]
\end{enumerate}
Then for every integer $T\ge1$,
\[
 \DTV{\mu P_S^T}{\mu_S}\le\sqrt{\omega\left(\frac{\Gamma+\omega}{4T}+3\eta\right)}.
\]
\end{theorem}

Neither condition requires a bound on the likelihood ratio of the start $\mu$ to the target $\mu_S$, which is infinite wherever $\mu$ puts mass outside $S$.
\conditionref{item:extension} says that a function on $S$ that varies slowly under $P_S$ extends to a function on $\Omega$ that varies slowly under $P$.
\conditionref{item:projected} controls how much conditioning on $S$ changes the mean of a function that varies slowly under $P$.

To see why we call \conditionref{item:projected} \emph{directional}, recall the \emph{weak Poincar\'e inequality} (WPI) of R\"ockner and Wang~\cite{RW01}. In the single-instance form of~\cite[Section~1.1]{HMRW24}, it states that there exist $\Gamma_{\mathrm{WPI}}>0$ and $\eta_{\mathrm{WPI}}\ge0$ such that
\[
 \Var_\mu(f)\le \Gamma_{\mathrm{WPI}}\,\mathcal E(f,f)+\eta_{\mathrm{WPI}}\,\osc(f)^2\qquad\text{for all }f:\Omega\to\R.
\]
The additive error allows for poorly connected sets of small measure, as do the terms with $\eta$ in \pref{thm:insertion}.

The WPI controls the full squared $L^2(\mu)$ norm of $f-\E_\mu[f]$. For one conditioning step, \conditionref{item:projected} requires control only in the direction of the density change $h_S=\ind[\cdot\in S]/p-1$. Indeed,
\[
 \E_\mu[f]-\E_{\mu_S}[f]
 =-\frac{\Cov_\mu(f,\ind[\cdot\in S])}{p}
 =-\bigl\langle f-\E_\mu[f],h_S\bigr\rangle_{L^2(\mu)}.
\]
Since $\|h_S\|_{L^2(\mu)}^2=(1-p)/p$, Cauchy--Schwarz and the WPI imply \conditionref{item:projected} with
\[
 \omega=\Gamma_{\mathrm{WPI}} \cdot \frac{1-\mu(S)}{\mu(S)},
 \qquad \eta=\frac{\eta_{\mathrm{WPI}}}{\Gamma_{\mathrm{WPI}}}.
\]
By Thomson's principle (cf.\ the dynamic version in~\cite[Proposition~3.2 and Lemma~6.1]{HJLWZ26}), for $\eta=0$ and an irreducible chain $P$ on the support of $\mu$, the smallest valid $\omega$ is the minimal energy of a flow along the transitions of $P$ that transports $\mu$ to $\mu_S$ (more generally, both are infinite when no such flow exists), so $\omega$ is small when the mass that $\mu$ places outside $S$ can be moved into $S$ cheaply.

Two lines of work are closest to \pref{thm:insertion}. The Nash-type inequalities of Mathieu and Picco~\cite[(2.7)]{MP03} also involve the initial distribution, and the action bounds for annealing~\cite{GTC25,HJLWZ26} also measure the motion of a target by the energy of a flow. The main theorems of these works assume full support, so they do not apply when conditioning removes part of the support. We give a more detailed comparison in \pref{sec:related}.

\subsection{Technical overview}

\paragraph{From a single insertion to the entire run.}
Fix the ordered formula and write $\nu_j=\mathcal L(X_j^{(T)}\mid\Phi)$. Let $K_i$ be the Glauber kernel for $\Phi_i$ on all assignments. The triangle inequality and contraction of total variation give
\[
 \max_{0\le j\le m}\DTV{\nu_j}{\mu_{\Phi_j}}\le
 D(T):=\sum_{i=1}^m\DTV{\mu_{\Phi_{i-1}}K_i^T}{\mu_{\Phi_i}}.
\]
As in the analysis of simulated annealing in~\cite{HMRW24}, the $i$-th term starts from the exact previous target. This is why we can analyze each insertion on the old solution set even if the actual run has strayed outside it.
Take $\mu=\mu_{\Phi_{i-1}}$, $S=\Omega_{\Phi_i}$ and $P$ the Glauber dynamics on the solutions of $\Phi_{i-1}$ in \pref{thm:insertion}. On this set, $K_i$ acts as $P_S$.

For random $k$-SAT, with high probability both conditions hold at every insertion, simultaneously for $\mathrm{e}^{-\gamma n}\le\eta\le1/n$, where $\gamma=\gamma(k,\delta)>0$, with $\Gamma=2n^2\eta^{-1/20}$ and $\sum_i\omega_i\le m\Gamma$ (\cref{thm:ksat-comparison,thm:functional}).
Cauchy--Schwarz lets us sum the error bounds using just this aggregate estimate. Taking $\eta=(\eps/n)^5$ gives $D(T_0)\le\eps$, and stationarity gives $D(T)\le D(T_0)$ for $T\ge T_0$ (\pref{sec:mixing}).

\paragraph{Mixing from outside the support.}
We prove \pref{thm:insertion} by following a test function backwards.
For $g:\Omega\to[0,1]$, the error $\E_{\mu P_S^T}[g]-\E_{\mu_S}[g]$ equals the difference of means $\E_\mu[f]-\E_{\mu_S}[f]$ for $f=P_S^Tg$. \conditionref{item:projected} controls its square in terms of the Dirichlet form $\mathcal E(f,f)$ under the unrestricted chain.
So it suffices that $f$ is smooth under $P$, and not only under $P_S$.
On $S$, this is the usual smoothing: after $T$ lazy steps, $\mathcal E_S(f|_S,f|_S)=O(1/T)$.
\conditionref{item:extension} transfers this smoothness to $\Omega$ through an extension $\overline f$ of $f|_S$, and it remains to control $f_0=f-\overline f$, which vanishes on $S$.
Since $P_S$ moves as $P$ outside $S$, the cross term of $f_0$ with $f$ involves only one step of $P_S$, which changes $f$ by $O(1/\sqrt T)$; and since $f_0$ vanishes on $S$, \conditionref{item:projected} applied to $|f_0|$ bounds its mean under $\mu$ (\pref{sec:mixing}).

\paragraph{Locality of clause insertion.}
The $k$ uniformly chosen variables of $c_i$ are typically far apart in $\Phi_{i-1}$. Below reconstruction, a typical spin remains nearly unbiased even given all distant spins. We use this fact in both conditions of \pref{thm:insertion}.
\begin{itemize}
\item \conditionref{item:extension}: outside a small exceptional set, we extend functions to solutions of $\Phi_{i-1}$ that violate $c_i$ by averaging over local repairs. We compare moves of $P$ that avoid this set using short paths of $P_S$ and charge the rest to the additive error.
\item \conditionref{item:projected}: we bound the change of mean via covariances of $f$ with spin products in $c_i$. Smoothness controls the error in averaging $f$ over disjoint tree interiors. Given the exterior, this average is fixed and spins in distinct interiors are independent, so their conditional means multiply.
\end{itemize}

\paragraph{Local uniformity on average.}
In sampling algorithms based on the Lov\'asz Local Lemma,
\emph{local uniformity} refers to the near-uniformity of
single-variable marginals under suitable partial
assignments~\cite{Moi19,FGYZ21,HWY23}.\footnote{The term
\emph{local uniformity} is also used in the analysis of
Glauber dynamics for graph colorings~\cite{HV06}, where
it describes typical local properties of a configuration,
such as the number of available colors at a vertex.}
For random $k$-SAT, we establish an averaged form of this
property below reconstruction. Even after revealing all
distant spins of a uniform solution, a typical spin remains
nearly unbiased.

For a fixed solution, we measure the \emph{local bias} of
a spin by the absolute value of its conditional mean given
the spins at distance at least $r$, for a fixed radius $r$.
We set the bias to one if the local tree or degree condition
fails. With high probability over the formula, the mean
squared local bias over variables is at most $k2^{-k/2}$
for all but an exponentially small fraction of solutions.
This holds simultaneously for all prefixes, even after
deleting a sufficiently small fraction of the variables
(\pref{thm:local-uniformity}).

Non-reconstruction controls how much revealing distant spins
changes a marginal. Local uniformity on average additionally
requires that the marginal itself be nearly unbiased.
We establish the latter using an overlap estimate for two
independent uniform solutions.

This property enters the proof through the locality of
clause insertion. The variables of a new clause are typically
far apart, so conditioned on the distant spins they behave
like nearly independent fair coins. This allows a violated
clause to be repaired by local changes, as required by
\conditionref{item:extension}, and causes products of many
well-separated spins to nearly average out, as required by
\conditionref{item:projected}. The exceptional solutions are
absorbed by the additive errors in \pref{thm:insertion}.

\paragraph{Repairs and the weak comparison.}
We prove \conditionref{item:extension} in \pref{sec:repair} by
averaging over local repairs and comparing the repaired solutions
along short paths of legal flips. Let $\Omega_{i-1}$ and $\Omega_i$
be the solution sets before and after we insert clause $c_i$.
The extension $\overline f:\Omega_{i-1}\to\R$ agrees with
$f:\Omega_i\to\R$ on $\Omega_i$. For each normal solution
$\sigma$ of $\Phi_{i-1}$ that violates $c_i$
(\pref{lem:repair-typical}), we follow an idea of Smith~\cite{Smi15}
and define $\overline f(\sigma)$ as the expected value of $f$
at a random repair in $\Omega_i$. Our repair adapts the local
updates of Wang, Yin, Yu, and Zhang~\cite{WYYZ26} to reassign
a small set of spins and resample nearby tree interiors with
fixed boundaries, conditioned on satisfying the affected clauses.

We use the path comparison of Diaconis and Saloff-Coste~\cite{DSC93}
to bound the Dirichlet form of $\overline f$. For two normal solutions
one flip apart, we compare their repair averages through a common
distribution that ignores the differing spin. If only one violates
$c_i$, we also compare $f$ at the other solution with its repair
average. The
\emph{layered Dirichlet form} records both comparisons
(\pref{lem:layer-extension}). By local uniformity on average,
most affected clauses are likely to be satisfied before
conditioning. This limits the mass at intermediate solutions
and hence the weight of paths through each flip.

\paragraph{The directional weak Poincar\'e inequality.}
To prove \conditionref{item:projected}, let $\mu=\mu_{\Phi_{i-1}}$ and let $g_i$ be the indicator of clause $c_i$. At insertion $i$, we have $\E_\mu[f]-\E_{\mu_{\Phi_i}}[f]=-\Cov_\mu(f,g_i)/\E_\mu[g_i]$.
We then maximize the squared covariance under a joint bound on the second moment and the layered Dirichlet form. With $b$ deletions and $\eta=2^{-kb}$, the resulting quadratic form $Q$ enters $\omega_i$ through the factor $2^{kb}Q(g_i)$ (\cref{lem:projected-insertion,lem:q-properties}).

To prove $\sum_i\omega_i\le m\Gamma$ by Markov's inequality, we show that $\E[Q(g_i)]$ decays exponentially in $b$, conditional on the prefix remaining locally uniform on average after up to $b$ deletions.
We fix the variables of $c_i$ and expand $g_i$ in its independent literal signs. Since these signs leave $Q$ fixed, Fourier orthogonality expresses $\E[Q(g_i)]$ as a weighted sum of $\E[Q(\chi_I)]$ over spin parities $\chi_I(\sigma)=\prod_{v\in I}\sigma_v$.
We prove the same decay for each parity by induction on the remaining deletion budget $j$, initially $b$ (\pref{lem:parity-induction}).

We use local resampling to bound $Q(\chi_I)$ by $\Var(\E[\chi_I\mid\text{exterior}])$ plus an error controlled by the layered Dirichlet form. For separated spins the conditional means multiply, so we obtain decay in $|I|$ by averaging over their locations and using local uniformity on average (\pref{lem:local-averaging}). This suffices for $|I|>3j$. For a single spin, however, the leading bound is independent of $j$.

For $1\le |I|\le3j$, we use the cavity method~\cite{MZ02,MMZ06,KMRTSZ07} to delete $v\in I$ and its incident clauses, as in~\cite{WYYZ26}.
We add $v$ back with the same number of clauses, choosing their other variables and literal signs at random. Each solution of the smaller formula now has weight proportional to its number of extensions at $v$. We again use local resampling to control the resulting change in the test function's second moment.
With the clause variables fixed, we expand each clause indicator in the Fourier basis of its literal signs. Averaging over the signs cancels the cross terms, leaving us to bound $Q$ on spin parities of the smaller formula with $j-1$ deletions left (\pref{sec:small-supports}).

\subsection{Related work}\label{sec:related}

\paragraph{Adding constraints one at a time.}
Jerrum~\cite{Jer95} added edges one at a time to estimate the number of colorings. Updating a sample after a constraint insertion is central to dynamic sampling~\cite{FVY21}, sampling on sparse random graphs~\cite{Eft16,Eft22}, and sampling in the local lemma regime~\cite{WY24,LWYZZ26,JMP26,Ach26}.

Related dynamics arise in the statistical physics of incremental search~\cite{KK07,KK08,Zho10,ZW10,HZ12}. While the earlier clauses hold and the new one is false, each legal flip in \pref{alg:sampler} has probability $1/(2n)$ per update. Whenever a flip is possible, the choice of variable conditional on a flip agrees with the unbiased walk in Zhou's \textsc{SeqSat}~\cite[Section~III and note~34]{Zho10}, which advances at first satisfaction. Our sampling guarantee uses a prescribed number of updates at every prefix.

\paragraph{Sampling on random graphs.}
Most rigorous sampling results on sparse random graphs concern proper colorings and the hard-core model.
For $q$-colorings of $G(n,d/n)$, the Glauber dynamics, possibly with blocks around vertices of high degree, mixes in polynomial time when $q$ is large in terms of $d$~\cite{MS10,Eft14}, and for large $d$ already up to the uniqueness threshold $q\ge(1+o_d(1))d$~\cite{LiY26,Sch26}.

Efthymiou~\cite{Eft16,Eft22} introduced a different approach, which builds the graph one edge at a time and updates the configuration locally after each insertion; it reaches the uniqueness threshold for colorings and goes beyond uniqueness for symmetric models on hypergraphs.
Galanis and Zhang~\cite{GZcol26,GZhc26} pushed this approach to the non-reconstruction threshold.
For all sufficiently large $d$, they sample $q$-colorings of $G(n,d/n)$ for $q\ge d/\ln d$, the scale of the reconstruction threshold~\cite{Sly09}, and the hard-core model on random $d$-regular graphs at every activity for which the $d$-regular tree is non-reconstructible.
To do so, for colorings they correct the bias of the local updates by weights and a final rejection step, and for the hard-core model they average over the regular completions of the partially exposed graph.
They also outline an extension of the coloring sampler to random not-all-equal $k$-SAT at every fixed density below its reconstruction threshold~\cite[Remark~1.3 and Section~6]{GZcol26}; it relies on uniform marginals, which random $k$-SAT lacks.

\pref{alg:sampler} uses no importance weights or final rejection step. Local repairs enter only in the proof of the mixing criterion's hypotheses.

\paragraph{Worst-case constraint satisfaction problems.}
For worst-case CSPs, counting and sampling are studied under local lemma conditions.
Let $p$ be the largest probability that a uniform assignment violates a constraint and $D$ the maximum number of other constraints sharing a variable with any one constraint.
Starting with Moitra~\cite{Moi19}, a line of work~\cite{GLLZ19,FGYZ21,FHY21,JPV21,HWY22,WY24} has relaxed these conditions, and the counting and sampling Lov\'asz Local Lemma now ensures efficient algorithms whenever $4\mathrm{e}p(D+1)^2\le1$~\cite{LWYZZ26,Ach26}; Jain, Mizgerd, and Pham~\cite{JMP26} prove an asymmetric version with a sufficiently small universal constant in place of $1/(4\mathrm{e})$, in polynomial expected time with an exponent independent of the local parameters.

The symmetric condition is tight up to constant factors: for every even $k\ge2$, unless $\mathrm{NP}=\mathrm{RP}$, no polynomial-time almost-uniform sampler works even for monotone $k$-SAT formulas of maximum dependency degree $D\le 2\mathrm{e}\,2^{k/2}$~\cite[Appendix~A]{LWYZZ26}, building on the counting hardness reduction in~\cite{BGGGS19}.
For $k$-SAT, $p=2^{-k}$, so the symmetric condition requires every variable to occur in $O(2^{k/2})$ clauses and the asymmetric one in $O(2^k)$ clauses, whereas near the reconstruction threshold a variable of a random formula occurs in $k\alpha\sim2^k\ln k$ clauses on average.

\paragraph{Solution geometry and computational barriers.}
The predicted sampling barrier at clustering is one instance of a broader conjectured link between phase transitions in the geometry of solutions and the onset of computational hardness~\cite{AC08,KZ08,Sun26}.
On bounded-degree graphs, rapid relaxation of Glauber dynamics implies decay of correlations between a spin and distant spins~\cite[Theorem~1.5]{BKMP05}. Under a permissivity condition, point-to-set correlations also yield lower bounds on relaxation times~\cite{MS06}.
For random $k$-SAT, at densities $(2^k/k)(\ln k+\ln\ln k+c)$ with constant $c\ge\ln(34/13)\approx0.961$, the solution space shatters into regions of exponentially small mass separated by linear Hamming distances and linear energy barriers~\cite[Theorem~1.4]{WYYZ26}. Whether shattering begins at reconstruction remains open.
Rigorous evidence comes from restricted classes of algorithms.
For search in random $k$-SAT, Bresler and Huang~\cite{BH22} used a many-way overlap gap property to show that low-degree polynomials fail at density $(1+o_k(1))\kappa^*2^k(\ln k)/k$ for a constant $\kappa^*\approx4.911$, within a constant factor of the density reached by the algorithm of~\cite{CO10}.

For sampling, El Alaoui, Montanari, and Sellke~\cite{AMS22} introduced stable sampling algorithms and showed that none of them samples from the Sherrington--Kirkpatrick model at inverse temperature $\beta>1$.
Such stability arguments also rule out stable samplers for the antiferromagnetic Ising model on sparse random graphs at inverse temperature $\beta/\sqrt d$, for every fixed $\beta>1$ and sufficiently large average degree $d$, a regime beyond the condensation threshold asymptotically in $d$~\cite[Theorem~1.1]{HPP25}, and for the symmetric binary perceptron at every density, although search is efficient at low density~\cite{AG24}.

\paragraph{Approximate counting.}
The classical reductions between approximate counting and almost-uniform sampling for self-reducible problems~\cite{JVV86} pin variables, and pinning variables of a random $k$-SAT formula leaves clauses shorter than $k$, outside the input distribution of \pref{thm:main}.
Inserting clauses one at a time~\cite{Jer95,WY24} avoids pinning, but in general the known guarantees for the two problems on random instances can differ.

For the hard-core model on random $d$-regular graphs, Galanis and Zhang~\cite{GZhc26} sample up to tree reconstruction, at tree occupation density $(1+o_d(1))(\ln d)/d$, whereas Chen, Wang, and Zhang~\cite[Corollary~1.3]{CWZ26} approximate the partition function deterministically, with high probability over the graph, at every fixed rational tree occupation density below the replica symmetry breaking threshold.
This second threshold is asymptotic to $2(\ln d)/d$ and is predicted to coincide with condensation (see~\cite{CWZ26}).

\paragraph{Mixing from a warm start.}
A Markov chain can approach its stationary distribution $\pi$ quickly from a well-chosen initial distribution $\mu$ even when it mixes slowly from the worst state.
Classical analyses measure how warm $\mu$ is by the likelihood ratio $\mu/\pi$, bounded uniformly~\cite{LS93}, in $L^2(\pi)$~\cite{LV06}, or through a R\'enyi divergence~\cite{AC24,KV25}, and combine it with a conductance bound or a functional inequality for the chain.
From such a start, a weak Poincar\'e inequality suffices for mixing~\cite[Theorem~2.1]{RW01} (see also~\cite{ALPW22,ALPW26}), and such inequalities have recently been proved for spin glasses and disordered spin systems~\cite{HMRW24,AEGP26,DLSS26,HouLY26}.

Successive targets can form a sequence of warm starts, for example along a temperature schedule~\cite{LV06,HMRW24,HouLY26}, or, in the sampler of El Alaoui, Eldan, Gheissari, and Piana~\cite[Theorem~1.4 and Proposition~3.6]{AEGP26}, by adding one vertex at a time with an independent spin and running the Glauber dynamics on the growing domain.
Guo, Tao, and Chen~\cite{GTC25} and He, Jiang, Lei, Wang, and Zhang~\cite{HJLWZ26} bound the error of annealing by the action of the path of targets instead, which requires no rapid mixing at any fixed target.
In all of these works, each start is absolutely continuous with respect to the next target, except for the componentwise bound of~\cite[Lemma~5.1]{HJLWZ26}. That bound allows any start, but it includes a term for the discrepancy between the start and the first target, in total variation or KL divergence, which does not decay with the running time. For the start $\mu$ and targets supported on $S$, as in \pref{thm:insertion}, this discrepancy is at least $1-\mu(S)$.

Clause insertion can lose absolute continuity. Whenever a new clause excludes an old solution, the previous uniform distribution puts positive mass outside the new support.
Few results dispense with a bound on the likelihood ratio.
Mathieu and Picco~\cite{MP03} bound convergence from an arbitrary initial distribution $\mu$, for reversible chains whose stationary distribution $\pi$ has full support, by Nash-type inequalities in which $\E_\mu[|f|]$ replaces $\E_\pi[|f|]$ for $f$ with $\E_\pi[f]=0$, together with the corresponding inequality for $\pi$.
Gheissari and Sinclair~\cite{GS23} and Galanis, Goldberg, and Smolarova~\cite{GGS23} show that Glauber dynamics for the low-temperature Ising model and for the random-cluster model converges in polynomial or quasi-polynomial time from extreme configurations or their mixtures, even where it mixes slowly from the worst state. \space
\begin{manuscriptpart}
\section{Preliminaries}\label{sec:prelim}

\subsection{Markov chains and Dirichlet forms}

Let $\mu$ be a probability distribution on a finite set $\Omega$. For $f:\Omega\to\R$, we write $\E_\mu[f]=\E_{X\sim\mu}[f(X)]$.
We define the \emph{total variation distance} between two distributions $\mu$ and $\nu$ on $\Omega$ by
\[
 \DTV{\mu}{\nu}
 =\frac{1}{2}\sum_{\sigma\in\Omega}|\mu(\sigma)-\nu(\sigma)|
 =\sup_{0\le g\le 1}|\E_\mu[g]-\E_\nu[g]|.
\]

Let $P$ be a Markov kernel on $\Omega$, that is, the transition matrix of a Markov chain. We write $\mu P$ for the distribution after one step from $\mu$.
We say a kernel $P$ is \emph{lazy} if $P(\sigma,\sigma)\ge1/2$ for every $\sigma\in\Omega$.
For $g:\Omega\to\R$, let $(Pg)(\sigma)=\sum_{\tau\in\Omega}P(\sigma,\tau)g(\tau)$.
Since $\E_{\mu P}[g]=\E_\mu[Pg]$ and $0\le Pg\le 1$ whenever $0\le g\le 1$, we have $\DTV{\mu P}{\nu P}\le\DTV{\mu}{\nu}$.

We call $\mu$ a \emph{stationary distribution} of the chain if $\mu P=\mu$.
The chain is \emph{reversible} with respect to $\mu$ if the detailed balance identity $\mu(\sigma)P(\sigma,\tau)=\mu(\tau)P(\tau,\sigma)$ holds for every pair of states $\sigma,\tau\in\Omega$; summing over $\sigma$ shows $\mu P=\mu$.

For $f,g:\Omega\to\R$, we write $\Cov_\mu(f,g)=\E_\mu[fg]-\E_\mu[f]\E_\mu[g]$ and $\Var_\mu(f)=\Cov_\mu(f,f)$.
For $P$ reversible with respect to $\mu$, the associated bilinear \emph{Dirichlet form} is
\begin{equation}\label{eq:dirichlet}
 \mathcal{E}_P(f,g)
 =\frac{1}{2}\sum_{\sigma,\tau\in\Omega}\mu(\sigma)P(\sigma,\tau)\bigl(f(\sigma)-f(\tau)\bigr)\bigl(g(\sigma)-g(\tau)\bigr)
 =\E_\mu\bigl[f(\Id-P)g\bigr].
\end{equation}

\subsection{Random \texorpdfstring{$k$}{k}-SAT}\label{sec:random-ksat}

Let $k\ge2$, $n\ge k$, and $m\ge0$ be integers. In $\Phi=\Phi(k,n,m)=(c_1,\ldots,c_m)$, the $m$ clauses are independent, each clause $c$ having variable set $\vbl(c)$ uniform among the $k$-subsets of $[n]$ and independent uniform literal signs in $\{-1,+1\}$ on $\vbl(c)$, counting repeated clauses separately.
An assignment $\sigma\in\{-1,+1\}^{[n]}$ satisfies $c$, written $\sigma\models c$, if it agrees with at least one of these signs.
We write $\sigma\models\Phi$ if $\sigma$ satisfies every clause of $\Phi$.
An event holds \emph{with high probability} if its probability is $1-o_n(1)$.

We use the same notation for formulas $\Psi$ on arbitrary finite variable sets $V=V(\Psi)$, writing $Z(\Psi)=|\Omega_\Psi|$ and taking any expectation or quantity carrying an indicator $\ind[Z(\Psi)>0]$ (or defined only for satisfiable $\Psi$) to be zero whenever $\Psi$ is unsatisfiable.
The \emph{solution graph} joins two solutions $\sigma,\tau\in\Omega_\Psi$ if their Hamming distance $\mathrm{d}_{\mathrm{H}}(\sigma,\tau)$ is one; we write $E(\Omega_\Psi)$ for its set of unordered edges.
For a satisfiable formula $\Psi$ on $[n]$, no step of the Glauber dynamics (\pref{def:glauber}) leaves $\Omega_\Psi$. Along every edge $\{\sigma,\tau\}\in E(\Omega_\Psi)$, both transition probabilities equal $1/(2n)$ and $\mu_\Psi(\sigma)=\mu_\Psi(\tau)=1/Z(\Psi)$, so the restriction of the dynamics to $\Omega_\Psi$ is reversible with respect to $\mu_\Psi$, and by \eqref{eq:dirichlet} its Dirichlet form is
\begin{equation}\label{eq:heat-bath}
 \mathcal{E}_\Psi(f,f)
 =\frac{1}{2n\cdot Z(\Psi)}
   \sum_{\{\sigma,\tau\}\in E(\Omega_\Psi)}
   \bigl(f(\sigma)-f(\tau)\bigr)^2.
\end{equation}

The \emph{variable dependency graph} of a formula $\Psi$ has vertex set $V(\Psi)$, with two distinct variables adjacent if and only if they occur in a common clause.
We write $\operatorname{dist}_\Psi(u,v)$ for their distance in this graph, with distance $\infty$ between components.
For $U\subseteq V(\Psi)$, we write $\sigma_U$ for the restriction of $\sigma$ to $U$.

The \emph{factor graph} of $\Psi$ is the bipartite graph joining each clause occurrence to its variables.
For $U\subseteq V(\Psi)$, let $m_\Psi(U)$ count the clauses that contain at least one variable in $U$. With $k_c(U)=|\vbl(c)\cap U|$ for a clause $c$, the \emph{excess} of $U$ is $\operatorname{ex}_\Psi(U)=\sum_{c\in\Psi:\,k_c(U)>0}(k_c(U)-1)$. We write $\Psi-U$ for the formula obtained by removing the variables in $U$ and all clauses meeting $U$.

Let $\Psi$ consist of $m'$ independent uniform $k$-clauses on a set $V$ of at least $k$ variables, and fix $F\subseteq V$.\label{sec:prelim-local}
Conditionally on the indices of the clauses meeting $F$ and on their signed literals on $F$, the clauses of $\Psi-F$ (empty if $|V\setminus F|<k$), in their original order, are independent uniform $k$-clauses on $V\setminus F$; for each clause $c$ meeting $F$, its other $k-k_c(F)$ variables form a uniform subset of $V\setminus F$ and carry independent uniform signs; and all of these are independent.

\paragraph{Reconstruction.}
Fix $k$ and a density $\alpha\ge 0$, draw $\Phi=\Phi(k,n,\lfloor\alpha n\rfloor)$ and an independent $v\sim\operatorname{Unif}([n])$, and fix an integer $r\ge1$.
If $\Phi$ is unsatisfiable, we set $p_v=q_{v,r}=0$.
Otherwise, with $\Phi$ and $v$ fixed, we draw $X\sim\mu_\Phi$ and define
\[
 p_v=\Pr[X_v=+1],
 \qquad
 q_{v,r}=\Pr\bigl[X_v=+1\mid X_w\text{ for all }w\text{ with }\operatorname{dist}_\Phi(v,w)\ge r\bigr].
\]
The absolute change $|q_{v,r}-p_v|$ is the total variation distance between the distribution of $X_v$ and its conditional distribution given the spins at distance at least $r$ from $v$.
Its expectation over $\Phi$, $v$, and $X$ is nonincreasing in $r$ by conditional Jensen's inequality, since each increase in $r$ reveals fewer variables; hence $\limsup_{n\to\infty}\E[|q_{v,r}-p_v|]$ is nonincreasing in $r$ and the limit below exists.
We define the \emph{reconstruction correlation}
\[
 R_k(\alpha)=\lim_{r\to\infty}\limsup_{n\to\infty}\E\bigl[|q_{v,r}-p_v|\bigr].
\]
We say that \emph{non-reconstruction} holds at density $\alpha$ if $R_k(\alpha)=0$.

We set $\alpha_*=2^{k+1}(\ln k)/k$. By the satisfiability lower bound of Achlioptas and Peres~\cite[Theorem~2]{AP04} (stated in our model as \pref{thm:ap04}), since $\alpha_*<2^k\ln 2-2k$ for large $k$ and removing clauses preserves satisfiability, the formula $\Phi$ is satisfiable with high probability for sufficiently large $k$ and every $0\le\alpha\le\alpha_*$.
Among these densities, the \emph{reconstruction threshold} is
\begin{equation}\label{eq:rec-below-star}
 \alpha_{\mathrm{rec}}(k)=\inf\bigl(\{0\le\alpha\le\alpha_*:R_k(\alpha)>0\}\cup\{\alpha_*\}\bigr)\le\alpha_*.
\end{equation}
Every density in \eqref{eq:sampling-range} is strictly below $\alpha_{\mathrm{rec}}(k)$, so $R_k(\alpha)=0$ by definition.
Wang, Yin, Yu, and Zhang~\cite[Theorem~1.2]{WYYZ26} use the same $R_k$ and show that, for sufficiently large $k$, $\inf\{\alpha\ge0:R_k(\alpha)>0\}=(2^k/k)(\ln k+\ln\ln k+\gamma_*+o_k(1))<\alpha_*$. Hence the first set in \eqref{eq:rec-below-star} is nonempty, and $\alpha_{\mathrm{rec}}(k)$ is the threshold displayed in the introduction.

The following lemma, proved in \pref{sec:app-counts}, bounds the solution count and the excess of small variable sets.

\begin{lemma}[Excess of small sets]\label{lem:excess}
For every sufficiently large $k$, there is $\kappa_0=\kappa_0(k)\in(0,1/4]$ such that the following holds for every fixed $C\ge0$ and every deterministic integer $0\le m\le\alpha_*n+C$.
Let $\mathcal G_{\mathrm{ex}}$ be the event that $\Phi=\Phi(k,n,m)$ satisfies
\[
 Z(\Phi)\ge 2^n\exp\!\left(-\frac{n}{3\sqrt k}\right)
 \qquad\text{and}\qquad
 \operatorname{ex}_\Phi(F)\le\frac{11}{10}|F|
 \quad\text{for every }F\subseteq[n]\text{ with }|F|\le 2\kappa_0 n.
\]
Then $\Pr[\mathcal G_{\mathrm{ex}}]=1-o_n(1)$. Moreover, on $\mathcal G_{\mathrm{ex}}$ both bounds hold for every prefix $\Phi_i$, which is therefore satisfiable.
\end{lemma}

\end{manuscriptpart}
\begin{manuscriptpart}
\section{Mixing after conditioning and the proof of the main theorem}\label{sec:mixing}

Each clause insertion conditions the current target distribution on satisfying the new clause. We first analyze a single conditioning step and then sum the errors over all insertions.

\subsection{Proof of the mixing criterion}

The main step in \pref{thm:insertion} is to control the Dirichlet form of $P_S^Tg$ on $\Omega$. We first restrict the function to $S$, where the chain is reversible, and then use \conditionref{item:extension} and \conditionref{item:projected} to control the contribution from outside $S$.

\begin{lemma}[Lazy chains]\label{lem:dirichlet-decay}
Let $P$ be a lazy Markov kernel on a finite set $\Omega$. For $g:\Omega\to[0,1]$ and an integer $T\ge1$, set $f=P^Tg$.
The following hold:
\begin{enumerate}[label=\textup{(\roman*)}]
\item\label{item:one-step} For every $\sigma\in\Omega$, $|(Pf)(\sigma)-f(\sigma)|\le 1/(2\sqrt T)$.
\item\label{item:decay} If $P$ is reversible with respect to a distribution $\mu$ on $\Omega$, then $\mathcal{E}_P(f,f)\le 1/(4T)$.
\end{enumerate}
\end{lemma}

\begin{proof}
Since $P$ is lazy, $Q=2P-\Id$ is a Markov kernel.
Expanding $P^T=((\Id+Q)/2)^T$ and using $j\binom{T}{j}=T\binom{T-1}{j-1}$, we obtain
\[
 Pf-f=(Q-P)f
 =\frac{1}{2^T}\sum_{j=0}^T\binom{T}{j}
 \left(\frac{2j}{T}-1\right)\left(Q^j Pg-\frac12\right).
\]
Under the binomial weights, $2j/T-1$ has mean zero and variance $1/T$.
Since $0\le Q^j Pg\le1$, Cauchy--Schwarz bounds $|Pf-f|$ by $1/(2\sqrt T)$ at every state, proving part~\conditionref{item:one-step}.

For part~\conditionref{item:decay}, detailed balance ensures that neither $P$ nor $Q$ leaves the support of $\mu$.
Restricted to this support, $P$ is self-adjoint in $L^2(\mu)$ and has spectrum in $[0,1]$ since $Q$ has spectrum in $[-1,1]$.
With $h=g-\E_\mu[g]$, we have $f-\E_\mu[f]=P^Th$, so by \eqref{eq:dirichlet} and the spectral theorem,
\[
 \mathcal E_P(f,f)=\E_\mu\bigl[h(\Id-P)P^{2T}h\bigr]
 \le\max_{0\le\lambda\le1}(1-\lambda)\lambda^{2T}\,\Var_\mu(g)\le\frac{1}{4T},
\]
since $T(1-\lambda)\lambda^{2T}\le(1-\lambda)\sum_{t=0}^{T-1}\lambda^t\le1$ and $\Var_\mu(g)\le1/4$.
\end{proof}

\begin{proof}[Proof of \pref{thm:insertion}]
The lazy chain $P_S$ preserves $S$ and inherits detailed balance there from $P$. Thus $\mu_S$ is stationary, and for $g:\Omega\to[0,1]$ and $f=P_S^Tg$ we have
\[
 \E_{\mu P_S^T}[g]-\E_{\mu_S}[g]=\E_\mu[f]-\E_{\mu_S}[f].
\]
As $0\le f\le1$, by \conditionref{item:projected} and the definition of total variation it suffices to show
\begin{equation}\label{eq:boundary-smoothing}
 \mathcal{E}(f,f)\le\frac{\Gamma+\omega}{4T}+2\eta.
\end{equation}

For the restriction of $P_S$ to $S$, we have $\mathcal{E}_S(f|_S,f|_S)\le 1/(4T)$ by \pref{lem:dirichlet-decay}\conditionref{item:decay}.
By \conditionref{item:extension}, $f|_S$ has an extension $\overline f$ with $\mathcal{E}(\overline f,\overline f)\le\Gamma/(4T)+\eta$.
We may truncate $\overline f$ to $[0,1]$ since this preserves its values on $S$ and cannot increase the Dirichlet form \eqref{eq:dirichlet}.
For $f_0=f-\overline f$, we have
\begin{equation}\label{eq:form-expansion}
 \mathcal{E}(f,f)=\mathcal{E}(\overline f,\overline f)+2\mathcal{E}(f_0,f)-\mathcal{E}(f_0,f_0).
\end{equation}

The cross term depends only on the rows where $P$ and $P_S$ agree, since $f_0$ vanishes on $S$. Thus
\[
 \mathcal{E}(f_0,f)=\E_\mu[f_0(\Id-P)f]=\E_\mu[f_0(\Id-P_S)f].
\]
We have $|f_0|\le1$, $\E_{\mu_S}[|f_0|]=0$, and $\mathcal{E}(|f_0|,|f_0|)\le\mathcal{E}(f_0,f_0)$ by \eqref{eq:dirichlet} and $\bigl||a|-|b|\bigr|\le|a-b|$. For the three inequalities below we use \pref{lem:dirichlet-decay}\conditionref{item:one-step} for $P_S$, \conditionref{item:projected} for $|f_0|$, and $\sqrt{xy}\le x+y/4$, respectively.
\[
 2\bigl|\mathcal{E}(f_0,f)\bigr|
 \le\frac{\E_\mu[|f_0|]}{\sqrt T}
 \le\sqrt{\bigl(\mathcal{E}(f_0,f_0)+\eta\bigr)\frac{\omega}{T}}
 \le\mathcal{E}(f_0,f_0)+\eta+\frac{\omega}{4T}.
\]
In \eqref{eq:form-expansion}, the terms in $\mathcal{E}(f_0,f_0)$ cancel. We obtain \eqref{eq:boundary-smoothing} since $\mathcal{E}(\overline f,\overline f)\le\Gamma/(4T)+\eta$.
\end{proof}

\Needspace{7\baselineskip}
\subsection{Tracking equilibrium over successive clause insertions}

Following the annealing argument of Huang, Mohanty, Rajaraman, and Wu~\cite[Proof of Theorem~4.13 of the full version]{HMRW24}, we reduce the sampling error to the error at each insertion starting from a uniform solution of the preceding formula.

Fix a satisfiable ordered formula $\Phi$. For $0\le j\le m$, write $\Omega_j=\Omega_{\Phi_j}$, $\mu_j=\mu_{\Phi_j}$ and $\nu_j=\mathcal L(X_j^{(T)}\mid\Phi)$. Let $K_j$ be the Glauber kernel for $\Phi_j$ on $\{-1,+1\}^n$ (\pref{def:glauber}).
Since $\nu_i=\nu_{i-1}K_i^T$, by the triangle inequality and contraction of total variation,
\[
 \DTV{\nu_i}{\mu_i}\le\DTV{\nu_{i-1}}{\mu_{i-1}}+\DTV{\mu_{i-1}K_i^T}{\mu_i}.
\]
Iterating from $\nu_0=\mu_0$ up to each $j$ and using nonnegativity gives
\begin{equation}\label{eq:telescoping}
 \max_{0\le j\le m}\DTV{\nu_j}{\mu_j}
 \le D(T):=\sum_{i=1}^m\DTV{\mu_{i-1}K_i^T}{\mu_i}.
\end{equation}
The set $\Omega_i$ is closed under $K_i$ and its restriction there is reversible with respect to $\mu_i$ (\pref{sec:random-ksat}). Thus $\mu_iK_i=\mu_i$ on the full cube. By contraction, each summand is nonincreasing in $T$, so $D(T)\le D(T_0)$ for $T\ge T_0$.

At insertion $i$, take $\Omega=\Omega_{i-1}$, $\mu=\mu_{i-1}$, $S=\Omega_i$, and $P=K_{i-1}|_{\Omega_{i-1}}$ in \pref{thm:insertion}.
Since $\Omega_m\subseteq S$, we have $\mu(S)>0$ and $\mu_S=\mu_i$. Here $P$ is reversible with respect to $\mu$ by \pref{sec:random-ksat}, and lazy by \pref{def:glauber} since the resampled spin keeps its value with probability at least $1/2$.

For $\sigma\in\Omega_{i-1}$ violating $c_i$, the update under $K_i$ is unchanged since the satisfied clauses are exactly those of $\Phi_{i-1}$. For $\sigma\in S$, the only change is that a flip out of $S$ becomes a self-loop. Thus $K_i|_{\Omega_{i-1}}=P_S$, with $\mathcal{E}=\mathcal{E}_{i-1}$ and $\mathcal{E}_S=\mathcal{E}_i$, where $\mathcal{E}_j=\mathcal{E}_{\Phi_j}$ as in \eqref{eq:heat-bath}.

For the next two theorems, fix a sufficiently large $k$ and $\delta>0$, and suppose $\alpha=m/n$ satisfies \eqref{eq:sampling-range}. In each theorem there exists $\gamma=\gamma(k,\delta)>0$ such that, with high probability over $\Phi$, the formula is satisfiable and the stated conclusion holds for every $\mathrm{e}^{-\gamma n}\le\eta\le1/n$ with $\Gamma=2n^2\eta^{-1/20}$. We defer the proofs of \cref{thm:ksat-comparison,thm:functional} to \pref{sec:repair} and \pref{sec:comparison}, respectively.

\begin{theorem}[Weak comparison for clause insertion]\label{thm:ksat-comparison}
For each $1\le i\le m$ and every $f:\Omega_i\to\R$, there is an extension $\overline f:\Omega_{i-1}\to\R$ of $f$ with
\[
 \mathcal{E}_{i-1}(\overline f,\overline f)\le \Gamma\,\mathcal{E}_i(f,f)+\eta\,\osc(f)^2.
\]
\end{theorem}

\begin{theorem}[Directional weak Poincar\'e inequality for clause insertion]\label{thm:functional}
There are coefficients $\omega_1,\ldots,\omega_m\ge0$, depending on $\eta$, with $\sum_{i=1}^m\omega_i\le m\Gamma$ such that, for each $1\le i\le m$ and every $f:\Omega_{i-1}\to\R$,
\[
 \bigl(\E_{\mu_{i-1}}[f]-\E_{\mu_i}[f]\bigr)^2
 \le\omega_i\Bigl(\mathcal{E}_{i-1}(f,f)+\eta\,\osc(f)^2\Bigr).
\]
\end{theorem}

\begin{proof}[Proof of \pref{thm:main}]
For sufficiently large $k$ and fixed $\delta>0$, let $\gamma$ be the smaller of the two constants in \cref{thm:ksat-comparison,thm:functional} and set $c_0=\gamma/6$.
With high probability over $\Phi$, both conclusions hold for every $\mathrm{e}^{-\gamma n}\le\eta\le1/n$. We assume this event throughout the proof.

Fix $\mathrm{e}^{-c_0 n}\le\eps<1$. It suffices to bound $D(T_0)$ for $T_0=\lceil n^7/\eps^3\rceil$. Set $\eta=(\eps/n)^5$.
For large $n$, we have $5\ln(n/\eps)\le5\ln n+5c_0n\le\gamma n$ and $\eta=(\eps/n)^5\le1/n$, so $\eta$ lies in the required range.
Applying \pref{thm:insertion} term by term in \eqref{eq:telescoping} and using Cauchy--Schwarz gives
\begin{align*}
 D(T_0)&\le\sum_{i=1}^m\sqrt{\omega_i\left(\frac{\Gamma+\omega_i}{4T_0}+3\eta\right)}\\
 &\le\sqrt{\left(\sum_i\omega_i\right)
           \left(\frac{m\Gamma+\sum_i\omega_i}{4T_0}+3m\eta\right)}.
\end{align*}
We have $\sum_i\omega_i\le m\Gamma$ by \pref{thm:functional} and $T_0\eta\le 2n^2\eps^2\le\Gamma$, so the second factor inside the square root is at most $7m\Gamma/(2T_0)$.
Since $\sqrt{7/2}\le2$, $\Gamma=2n^2(n/\eps)^{1/4}$, and $m\le\alpha_*n$ by \eqref{eq:sampling-range} and \eqref{eq:rec-below-star}, for sufficiently large $n$,
\[
 D(T_0)\le\frac{2m\Gamma}{\sqrt{T_0}}
 \le 4m\left(\frac{\eps}{n}\right)^{5/4}
 \le 4\alpha_* n^{-1/4}\eps\le\eps.
\]
This proves the claim for every $T\ge T_0$ on the same event. Each update checks at most $m$ clauses of size $k$. Including initialization, the running time is $O(n+km^2T)$, which at $T=T_0$ is $O_k(n^9/\eps^3)$.
\end{proof}

\Needspace{9\baselineskip}
\paragraph{A coupling for the entire run.}
The proof also gives a joint guarantee for the stage endpoints. Fix a formula on the event of \pref{thm:main} and admissible $\eps,T$. Write $X_i=X_i^{(T)}$. We can couple the run to a sequence $Y_0,\ldots,Y_m$ with $\mathcal L(Y_i\mid\Phi)=\mu_i$ for each $i$ so that
\[
 \Pr[X_i=Y_i\text{ for all }0\le i\le m\mid\Phi]\ge 1-\eps.
\]
In particular, with probability at least $1-\eps$ the assignment satisfies the current prefix at the end of \emph{every} stage.

Set $Y_0=X_0$. At stage $i$, use the same fresh updates that take $X_{i-1}$ to $X_i$ to evolve $Y_{i-1}$ to $Z_i$. Inductively $Z_i$ has law $\mu_{i-1}K_i^T$. Fix a maximal coupling of this law and $\mu_i$. Given $Z_i$, sample $Y_i$ from the conditional distribution of the second coordinate given that the first is $Z_i$. Then $Y_i\sim\mu_i$, and a first disagreement at stage $i$ requires $Z_i\ne Y_i$. Thus the probability of any disagreement is at most
\[
 \sum_{i=1}^m\Pr[Z_i\ne Y_i\mid\Phi]
 =\sum_{i=1}^m\DTV{\mu_{i-1}K_i^T}{\mu_i}
 =D(T)\le\eps
\]
by the bound on the sum in \eqref{eq:telescoping} proved above. The $Y_i$ may be dependent. The algorithm never constructs them. \space
\end{manuscriptpart}
\begin{manuscriptpart}
\section{Local uniformity on average below reconstruction}\label{sec:tail}

In sampling algorithms based on the Lov\'asz Local Lemma, \emph{local uniformity} ensures that the marginal of each marked variable remains nearly uniform under every assignment of the other marked variables~\cite{Moi19,FGYZ21}. In random $k$-SAT, even the unconditional marginal of a high-degree variable can be close to $0$ or $1$~\cite{GGGY21,HWY23}.

We prove \emph{local uniformity on average}. For a fixed solution $\sigma$ and each variable $v$, consider the marginal of $v$ given the values in $\sigma$ outside a ball of fixed radius around $v$. We assign the maximum bias of one to variables whose neighborhoods fail the tree or degree conditions below. For all but an exponentially small fraction of solutions, the mean squared bias over the variables is at most $k2^{-k/2}$.

Below reconstruction, this bound holds with high probability simultaneously for every prefix and every formula obtained from a prefix by deleting a sufficiently small fraction of the variables (\pref{thm:local-uniformity}, proved in \cref{sec:bias-tail-proof,sec:mean-bias}). We also establish decoupling and product bounds for local biases (\cref{lem:interiors,lem:bias-product}).

\subsection{Local biases and average local uniformity}

For a formula $\Psi$, a variable $v\in V(\Psi)$, and an integer $r\ge0$, let $B_{\Psi,r}(v)$ be the induced subgraph of the factor graph on all vertices within graph distance $2r$ of $v$ (centered at $v$)~\cite[Definition~2.1]{WYYZ26}.
Since the factor graph is bipartite, the factor-graph distance from $v$ to any variable $w\in V(\Psi)$ is $2\operatorname{dist}_\Psi(v,w)$.
We partition the variables in the ball into the \emph{interior} and the \emph{boundary},
\[
 B^\circ_{\Psi,r}(v)=\{w\in V(\Psi):\operatorname{dist}_\Psi(v,w)<r\},
 \qquad
 \partial B_{\Psi,r}(v)=\{w\in V(\Psi):\operatorname{dist}_\Psi(v,w)=r\}.
\]
The clauses of $B_{\Psi,r}(v)$ are precisely the clauses of $\Psi$ meeting $B^\circ_{\Psi,r}(v)$, and all their variables lie in $B^\circ_{\Psi,r}(v)\cup\partial B_{\Psi,r}(v)$.

\begin{definition}[Locally tree-like variables]\label{def:locally-tree-like}
Let $r,\Delta_0\ge 1$ be integers, let $\Psi$ be a formula, and let $v\in V(\Psi)$. We say that $v$ is \emph{$(r,\Delta_0)$-locally tree-like} in $\Psi$ if the factor-graph ball $B_{\Psi,r}(v)$ is a tree and every variable $w\in V(\Psi)$ with $\operatorname{dist}_\Psi(v,w)\le 2r$ occurs in at most $\Delta_0$ clauses of $\Psi$.
\end{definition}

\begin{lemma}[Neighborhood size]\label{lem:ball-size}
Let $k\ge2$ and $r,\Delta_0\ge1$ be integers, set $n_0=n_0(k,r,\Delta_0)=\sum_{t=0}^{2r}((k-1)\Delta_0)^t$, and let $\Psi$ be a formula with clauses of size at most $k$. Then $|B^\circ_{\Psi,r}(u)|\le n_0$ for every $(r,\Delta_0)$-locally tree-like variable $u\in V(\Psi)$, and for every $x\in V(\Psi)$ at most $n_0$ variables $u\in V(\Psi)$ are $(r,\Delta_0)$-locally tree-like with $\operatorname{dist}_\Psi(u,x)\le 2r$.
\end{lemma}

\begin{proof}
Let $G_0$ be the subgraph of the variable dependency graph of $\Psi$ induced by the variables occurring in at most $\Delta_0$ clauses; every vertex of $G_0$ has degree at most $(k-1)\Delta_0$, so at most $\sum_{t=0}^{2r}((k-1)\Delta_0)^t=n_0$ vertices lie within distance $2r$ in $G_0$ of any given vertex.
By \pref{def:locally-tree-like}, if $u\in V(\Psi)$ is $(r,\Delta_0)$-locally tree-like, then every variable within distance $2r$ of $u$ in $\Psi$ lies in $G_0$. Hence $|B^\circ_{\Psi,r}(u)|\le n_0$; moreover, for any $x\in V(\Psi)$, every vertex on a shortest path in $\Psi$ from $x$ to a locally tree-like $u$ with $\operatorname{dist}_\Psi(u,x)\le 2r$ lies in $G_0$ (in particular, $x\in V(G_0)$ whenever any such $u$ exists), so every such $u$ lies within distance $2r$ of $x$ in $G_0$, leaving at most $n_0$ possibilities. This proves \pref{lem:ball-size}.
\end{proof}

\Needspace{4\baselineskip}
\begin{definition}[Local bias]\label{def:local-bias}
Let $r,\Delta_0\ge1$ be integers, let $\Psi$ be a satisfiable formula, let $v\in V(\Psi)$, and let $\sigma\in\Omega_\Psi$.
The \emph{local bias} at $v$ under $\sigma$ is
\[
 \beta_{\Psi,v}(\sigma)=
 \begin{cases}
  \Bigl|\E_{X\sim\mu_\Psi}\bigl[X_v\mid X_w=\sigma_w\text{ for all }w\notin B^\circ_{\Psi,r}(v)\bigr]\Bigr|,
  & \text{if $v$ is $(r,\Delta_0)$-locally tree-like in $\Psi$},\\[3pt]
  1, & \text{otherwise}.
 \end{cases}
\]
\end{definition}

Since all clauses meeting $B^\circ_{\Psi,r}(v)$ lie in $B_{\Psi,r}(v)$, the conditional expectation in \pref{def:local-bias} depends on $\sigma$ only through $\sigma_{\partial B_{\Psi,r}(v)}$.
In the setting of \pref{sec:random-ksat}, the spins outside $B^\circ_{\Phi,r}(v)$ are those at distance at least $r$ from $v$, so $\beta_{\Phi,v}(X)=|2q_{v,r}-1|$ for satisfiable $\Phi$ and $X\sim\mu_\Phi$ whenever $v$ is locally tree-like.
A local bias is thus small when the marginal bias $|2p_v-1|$ is small and the distant spins carry little information about $X_v$; non-reconstruction controls the second on average, and the overlap of two independent solutions controls the first, since $\sum_{v}(2p_v-1)^2=\E[X\cdot Y]$ for independent $X,Y\sim\mu_\Phi$.
For a satisfiable formula $\Psi$, the \emph{sum of squared local biases} is $\mathrm{Bias}_\Psi(\sigma)=\sum_{v\in V(\Psi)}\beta_{\Psi,v}(\sigma)^2$ ($\sigma\in\Omega_\Psi$).
We set $\xi_k=k2^{-k/2}$.

\begin{definition}[Average local uniformity]\label{def:locally-uniform}
Let $k\ge2$ and $r,\Delta_0\ge1$ be integers, and let $\eps_0\ge0$. A formula $\Psi$ is \emph{$\eps_0$-locally uniform on average} (with respect to $r,\Delta_0$) if it is satisfiable and
\[
 \Pr_{\sigma\sim\mu_\Psi}\bigl[\mathrm{Bias}_\Psi(\sigma)>\xi_k\,|V(\Psi)|\bigr]\le \eps_0.
\]
\end{definition}

Thus $\xi_k$ bounds the mean squared local bias over variables for each nonexceptional solution, and $\eps_0$ bounds the fraction of exceptional solutions. Since every variable that is not locally tree-like has local bias $1$, there are at most $\xi_k|V(\Psi)|$ such variables whenever $\Psi$ satisfies the definition with $\eps_0<1$.

\begin{theorem}[Local uniformity on average below reconstruction]\label{thm:local-uniformity}
For every sufficiently large $k$ and every $\delta>0$, there exist integers $r,\Delta_0\ge1$ and a constant $\kappa>0$, depending only on $k$ and $\delta$, such that if $\alpha=m/n$ satisfies \eqref{eq:sampling-range}, then with high probability over $\Phi=\Phi(k,n,m)$, the formula $\Phi_i-F$ is $\mathrm{e}^{-\kappa n}$-locally uniform on average (with respect to $r,\Delta_0$) for every $0\le i\le m$ and every $F\subseteq[n]$ with $|F|\le\kappa n$.
\end{theorem}

\subsection{From the mean to an exponential tail}\label{sec:bias-tail-proof}

To prove \pref{thm:local-uniformity}, we bound the log exponential moment of $\mathrm{Bias}_{\Phi_i-F}$: we control its expectation for each prefix $\Phi_i$ via \pref{lem:mean-bias}, place each prefix $\Phi_i$ near a typical formula via McDiarmid's bounded-differences inequality~\cite[Lemma~1.2]{McD89}, and transfer the bound to $\Phi_i-F$ by deleting variables.

For a satisfiable formula $\Psi$ and a real parameter $\vartheta\ge0$, we reweight solutions by
\begin{equation}\label{eq:reweighted}
 Z_\vartheta(\Psi)=\sum_{\sigma\in\Omega_\Psi}\mathrm{e}^{\vartheta\,\mathrm{Bias}_\Psi(\sigma)},
 \qquad
 \mu_{\Psi,\vartheta}(\sigma)=\frac{\mathrm{e}^{\vartheta\,\mathrm{Bias}_\Psi(\sigma)}}{Z_\vartheta(\Psi)}
 \qquad(\sigma\in\Omega_\Psi).
\end{equation}
Thus $Z_0(\Psi)=Z(\Psi)$ and $\mu_{\Psi,0}=\mu_\Psi$.

We defer the proof of the next lemma to \pref{sec:mean-bias}.

\begin{lemma}[Expected sum of squared biases under reweighting]\label{lem:mean-bias}
For every sufficiently large $k$ and every $\delta>0$, there exist integers $r,\Delta_0\ge1$ and a constant $\vartheta_0>0$, depending only on $k$ and $\delta$, such that, for all sufficiently large $n$, every integer $0\le m'\le(\alpha_{\mathrm{rec}}(k)-\delta)n$, and every $0\le\vartheta\le\vartheta_0$, the formula $\Psi=\Phi(k,n,m')$ satisfies
\[
 \E_\Psi\bigl[\ind[Z(\Psi)>0]\,\E_{\mu_{\Psi,\vartheta}}[\mathrm{Bias}_\Psi]\bigr]\le\frac{n\xi_k}{4}.
\]
\end{lemma}

To control how deleting clauses or variables affects $\mathrm{Bias}_\Psi$ and $Z_\vartheta$, set $c_{\mathrm{loc}}=kn_0$ with $n_0=n_0(k,r,\Delta_0)$ from \pref{lem:ball-size}. For every formula $\Psi$ with clauses of size at most $k$ and each clause occurrence $c$,
\begin{equation}\label{eq:bias-lipschitz}
 \bigl|\mathrm{Bias}_\Psi(\sigma)-\mathrm{Bias}_{\Psi\setminus\{c\}}(\sigma)\bigr|\le c_{\mathrm{loc}}
 \qquad(\sigma\in\Omega_\Psi).
\end{equation}
Indeed, deletion preserves local tree-likeness, and a shortest path to $\vbl(c)$ avoids $c$, so deleting $c$ preserves distances to $\vbl(c)$. A variable whose bias changes is therefore locally tree-like in $\Psi\setminus\{c\}$ and within distance $2r$ of $\vbl(c)$ there, since farther away neither its $r$-ball nor the degrees of variables within distance $2r$ change. By \pref{lem:ball-size} in $\Psi\setminus\{c\}$, at most $kn_0$ variables qualify, and each squared bias lies in $[0,1]$.

For every satisfiable $\Psi$ with clauses of size at most $k$ and every $U\subseteq V(\Psi)$, deleting the $m_\Psi(U)$ clauses meeting $U$ changes $\mathrm{Bias}$ at each solution by at most $c_{\mathrm{loc}}m_\Psi(U)$ and leaves $U$ isolated with local bias zero.
Each solution in $\Omega_{\Psi-U}$ has $2^{|U|}$ extensions in $\{-1,+1\}^{V(\Psi)}$ satisfying all clauses avoiding $U$, and these extensions include $\Omega_\Psi$; restricting the sum to $\Omega_\Psi$ shows that for every $\vartheta\ge 0$,
\begin{equation}\label{eq:deletion-lower}
 2^{|U|}Z_\vartheta(\Psi-U)\ge\mathrm{e}^{-\vartheta c_{\mathrm{loc}}m_\Psi(U)}Z_\vartheta(\Psi).
\end{equation}

We set $\Delta_k=100\cdot 2^k\ln k=50k\alpha_*$. The next lemma bounds the incident clauses and deletion ratios of small attached sets (proved in \pref{sec:app-deletion}).

\begin{lemma}[Incident clauses and deleting variables]\label{lem:counts}
Let $k$ be sufficiently large, let $\kappa_0$ be as in \pref{lem:excess}, and fix $C\ge 0$. For all sufficiently large $n$ (depending only on $k$ and $C$), fix:
\begin{itemize}
 \item integers $0\le m\le\alpha_*n+C$ and $1\le b\le\kappa_0 n$;
 \item a deterministic family $\mathcal R$ of at most $\mathrm{e}^{2kb}$ subsets of $[n]$, each of size at most $k^2 b$;
 \item integers $r,\Delta_0\ge1$ and a real $\vartheta\ge0$ satisfying $\vartheta c_{\mathrm{loc}}\Delta_k\le1$.
\end{itemize}
Let $\Phi=\Phi(k,n,m)$, and call $F\subseteq[n]$ \emph{attached} if, for some $R\in\mathcal R$, every connected component of the subgraph of the variable dependency graph of $\Phi$ induced by $F$ meets $R$. With $Z_\vartheta$ as in \eqref{eq:reweighted}, the probability that $\mathcal G_{\mathrm{ex}}$ holds and some attached $F$ violates either of the bounds
\begin{enumerate}[label=\textup{(\roman*)}]
 \item\label{item:counts-incident} $m_{\Phi}(F)\le\Delta_k b/5$ (for $|F|\le 2b$), or
 \item\label{item:counts-deletion} $2^{|F|}Z_\vartheta(\Phi-F)\le\mathrm{e}^{kb/16}Z_\vartheta(\Phi)$ (for $|F|\le b$),
\end{enumerate}
is at most $\mathrm{e}^{-kb}$.
\end{lemma}

\begin{proof}[Proof of \pref{thm:local-uniformity}]
Fix $r$, $\Delta_0$, and $\vartheta_0$ from \pref{lem:mean-bias} and $\kappa_0$ from \pref{lem:excess}.
To apply \pref{lem:counts}, we choose $0<\vartheta\le\vartheta_0$ satisfying
\[
 \vartheta c_{\mathrm{loc}}\Delta_k\le 1,
 \qquad
 \frac{\vartheta\xi_k}{k}\le\kappa_0,
\]
and set $b_*=\lfloor\vartheta n\xi_k/k\rfloor$, so that $1\le b_*\le\kappa_0 n$ for all sufficiently large $n$. We then choose $\kappa\in(0,1/8]$ so that, with $\mathcal U_*$ the family of all subsets of $[n]$ of size at most $2\kappa n$, for all sufficiently large $n$,
\begin{equation}\label{eq:kappa-choice}
 2\kappa n\le b_*,\qquad
 |\mathcal U_*|\le\mathrm{e}^{2kb_*}.
\end{equation}
These conditions hold for small $\kappa$ since $b_*=\Theta_{k,\delta}(n)$, there are at most $(\mathrm{e}n/j)^j$ subsets of size $j\ge1$, and $x\ln(\mathrm{e}/x)\to0$ as $x\downarrow0$.

For satisfiable $\Psi$, we write $\Lambda(\Psi)=\ln(Z_\vartheta(\Psi)/Z(\Psi))=\ln\E_{\mu_\Psi}[\mathrm{e}^{\vartheta\,\mathrm{Bias}_\Psi}]\ge 0$.
By Markov's inequality applied to $\mathrm{e}^{\vartheta\,\mathrm{Bias}_{\Phi_i-F}}$, it suffices to show that with high probability, for every $0\le i\le m$ and every $F\subseteq[n]$ with $|F|\le\kappa n$, the formula $\Phi_i-F$ is satisfiable and $\Lambda(\Phi_i-F)\le 3\vartheta n\xi_k/4$.
We first bound the change in $\Lambda$ upon deleting a set $U\in\mathcal U_*$.
Call a $k$-SAT formula $\Psi$ on $[n]$ \emph{regular} if it is satisfiable and every $U\in\mathcal U_*$ satisfies $m_\Psi(U)\le\Delta_k b_*/5$ and $2^{|U|}Z_{\vartheta'}(\Psi-U)\le\mathrm{e}^{kb_*/16}Z_{\vartheta'}(\Psi)$ for both $\vartheta'\in\{0,\vartheta\}$.
By \pref{lem:excess} applied to $\Phi$ (since $m\le(\alpha_{\mathrm{rec}}(k)-\delta)n\le\alpha_*n$ by \eqref{eq:sampling-range} and \eqref{eq:rec-below-star}), with probability $1-o_n(1)$ every prefix $\Phi_i$ satisfies the event $\mathcal G_{\mathrm{ex}}$ and is therefore satisfiable. Since each $U\in\mathcal U_*$ meets every component of its induced subgraph, it is attached (with $R=U$) and has $|U|\le b_*$; applying \pref{lem:counts} (with $b=b_*$ and seed family $\mathcal U_*$) to each of the $m+1$ prefixes and both $\vartheta'\in\{0,\vartheta\}$ shows that every prefix $\Phi_i$ is regular with probability $1-o_n(1)-2(m+1)\mathrm{e}^{-kb_*}=1-o_n(1)$.

For any regular $\Psi$ and any $U\in\mathcal U_*$, since $\Psi$ is satisfiable, so is $\Psi-U$. Combining the deletion bound in regularity with \eqref{eq:deletion-lower} and $\vartheta' c_{\mathrm{loc}}m_\Psi(U)\le\vartheta c_{\mathrm{loc}}\Delta_k b_*\le b_*$, we have for both $\vartheta'\in\{0,\vartheta\}$,
\[
 -b_*\le\ln\frac{2^{|U|}Z_{\vartheta'}(\Psi-U)}{Z_{\vartheta'}(\Psi)}\le\frac{kb_*}{16}.
\]
Subtracting the logarithms for $\vartheta'=\vartheta$ and $\vartheta'=0$, we obtain
\begin{equation}\label{eq:lambda-deletion}
 |\Lambda(\Psi-U)-\Lambda(\Psi)|\le(1+k/16)b_*
 \le \frac{1}{12}\vartheta n\xi_k,
\end{equation}
since $b_*\le\vartheta n\xi_k/k$ and $1/k+1/16\le1/12$ for $k\ge48$.

Call a regular formula $\Psi$ \emph{typical} if $\Lambda(\Psi)\le\vartheta n\xi_k/2$.
By Jensen's inequality, $\Lambda(\Psi)=-\ln\E_{\mu_{\Psi,\vartheta}}[\mathrm{e}^{-\vartheta\,\mathrm{Bias}_\Psi}]\le\vartheta\,\E_{\mu_{\Psi,\vartheta}}[\mathrm{Bias}_\Psi]$ for satisfiable $\Psi$, so \pref{lem:mean-bias} with $m'=i$ (as $i\le m$ and $\vartheta\le\vartheta_0$) shows $\E[\ind[Z(\Phi_i)>0]\,\Lambda(\Phi_i)]\le\vartheta n\xi_k/4$. By Markov's inequality ($\Lambda\ge0$), $\Pr[Z(\Phi_i)>0,\ \Lambda(\Phi_i)>\vartheta n\xi_k/2]\le1/2$. Since every prefix is regular with high probability, $\Phi_i$ is typical with probability at least $1/2-o_n(1)\ge1/4$ for all sufficiently large $n$.

We next show that every prefix is close to a typical formula.
For sufficiently large $n$ and every $0\le i\le m$, a typical $i$-clause formula exists by the preceding paragraph; let $d_i\in\{0,\ldots,i\}$ be the minimum number of clause replacements needed to make $\Phi_i$ typical.
For $i\ge1$, $d_i$ changes by at most one upon replacing any of the $i$ independent clauses of $\Phi_i$, so McDiarmid's bounded-differences inequality bounds both $\Pr[d_i\le\E[d_i]-t]$ and $\Pr[d_i\ge\E[d_i]+t]$ by $\mathrm{e}^{-2t^2/i}$ for $t>0$. Since $\Pr[d_i=0]\ge1/4>\mathrm{e}^{-2}$, the first bound at $t=\E[d_i]$ shows $\E[d_i]\le\sqrt i\le\kappa n/2$ for sufficiently large $n$, and the second at $t=\kappa n/2$ shows $\Pr[d_i>\kappa n]\le\exp(-\kappa^2n^2/(2i))$.
For $i=0$, the formula $\Phi_0$ is deterministic and typical for sufficiently large $n$, so $d_0=0$. Since $\sum_{i=1}^m \exp(-\kappa^2n^2/(2i))\le\alpha_*n\,\mathrm{e}^{-\kappa^2n/(2\alpha_*)}=o_n(1)$, with high probability every prefix $\Phi_i$ is regular and within $\kappa n$ replacements of a typical formula.

Fix such a prefix $\Phi_i$ and a corresponding typical formula $\widetilde\Psi$.
Choosing one variable from each of the two clauses at every differing position produces a set $U$ of size at most $2\kappa n$ with $\Phi_i-U=\widetilde\Psi-U$.
For any $F\subseteq[n]$ with $|F|\le\kappa n$, both $U$ and $F$ belong to $\mathcal U_*$.
Applying \eqref{eq:lambda-deletion} to $(\Phi_i,F)$, $(\Phi_i,U)$, and $(\widetilde\Psi,U)$, we obtain
\begin{align*}
 \Lambda(\Phi_i-F)&\le \Lambda(\Phi_i)+\frac{1}{12}\vartheta n\xi_k\le \Lambda(\Phi_i-U)+\frac{1}{6}\vartheta n\xi_k\\
 &=\Lambda(\widetilde\Psi-U)+\frac{1}{6}\vartheta n\xi_k\le \Lambda(\widetilde\Psi)+\frac{1}{4}\vartheta n\xi_k\le\frac{3}{4}\vartheta n\xi_k.
\end{align*}

Finally, $\Phi_i-F$ is satisfiable (as $\Phi_i$ is regular), and since $|V(\Phi_i-F)|=n-|F|\ge(7/8)n$, applying Markov's inequality to $\mathrm{e}^{\vartheta\,\mathrm{Bias}_{\Phi_i-F}}$ shows
\[
 \Pr_{\sigma\sim\mu_{\Phi_i-F}}\bigl[\mathrm{Bias}_{\Phi_i-F}(\sigma)>\xi_k\,|V(\Phi_i-F)|\bigr]
 \le\exp\bigl(\Lambda(\Phi_i-F)-\vartheta\xi_k(n-|F|)\bigr)
 \le\mathrm{e}^{-\vartheta n\xi_k/8}
 \le\mathrm{e}^{-\kappa n},
\]
since $\kappa n\le b_*/2\le\vartheta n\xi_k/(2k)\le\vartheta n\xi_k/8$ by \eqref{eq:kappa-choice} and $k\ge4$. Hence $\Phi_i-F$ is $\mathrm{e}^{-\kappa n}$-locally uniform on average, proving \pref{thm:local-uniformity}.
\end{proof}

\subsection{Expected sum of squared biases below reconstruction}\label{sec:mean-bias}

We now prove \pref{lem:mean-bias}, the single step using non-reconstruction: we bound $\E[(2p_v-1)^2]$ via the overlap bound of \pref{lem:overlap} and transfer the bound to $\E[(2q_{v,r}-1)^2]$ at fixed densities by non-reconstruction, pass to a uniform $r$ via compactness and \pref{lem:wyyz-marginal-limit}, choose $\Delta_0$ via \pref{lem:local-tree}, and extend to small $\vartheta>0$ via \pref{lem:local-stability}.
In this subsection, for an integer $m'\ge 0$, $v\sim\operatorname{Unif}([n])$ is independent of the formula $\Psi=\Phi(k,n,m')$, and $p_v$ and $q_{v,r}$ are defined as in \pref{sec:random-ksat} with $\Psi$ in place of $\Phi$.

We use the convergence of local marginals from Wang, Yin, Yu, and Zhang~\cite{WYYZ26} (proved up to density $2^k(\ln 2-1/\ln k)>\alpha_*$), who adopt the same definition of $q_{v,r}$ (including the zero convention on unsatisfiable formulas).

\begin{lemma}[Convergence of local marginals, {\cite[Lemma~6.2(ii)]{WYYZ26}}]\label{lem:wyyz-marginal-limit}
For sufficiently large $k$, every $0\le\alpha\le\alpha_*$, and every fixed integer $r\ge1$, along any deterministic sequence of integer pairs $(n,m')$ with $n\to\infty$, $m'\ge0$, and $m'/n\to\alpha$, the conditional marginal $q_{v,r}$ for $\Psi=\Phi(k,n,m')$ converges in distribution to a limit depending only on $k$, $\alpha$, and $r$.
\end{lemma}

The next two lemmas are proved in \pref{sec:app-deletion} and \pref{app:stability}, respectively.

\begin{lemma}[Local tree structure]\label{lem:local-tree}
Fix integers $k\ge 2$ and $r\ge 1$, and let $|B_{\Psi,r}(v)|$ denote the number of vertices (variables and clauses) in the factor-graph ball $B_{\Psi,r}(v)$. Then
\begin{gather*}
 \lim_{\Delta_0\to\infty}\limsup_{n\to\infty}\sup_{0\le m'\le\alpha_*n}\Pr\bigl[v\text{ is not $(r,\Delta_0)$-locally tree-like in }\Psi\bigr]=0,\\
 \lim_{M_0\to\infty}\limsup_{n\to\infty}\sup_{0\le m'\le\alpha_*n}\Pr\bigl[|B_{\Psi,r}(v)|>M_0\bigr]=0.
\end{gather*}
\end{lemma}

\begin{lemma}[Local stability]\label{lem:local-stability}
Fix a sufficiently large integer $k$ and integers $r,\Delta_0\ge1$. Let $0\le m'\le\alpha_*n$ be a deterministic integer and let $0\le\vartheta=o_n(1)$ be deterministic.
Let $\Psi=\Phi(k,n,m')$, let $v\sim\operatorname{Unif}([n])$ be independent of $\Psi$, and set $\mu=\mu_\Psi$ and $\nu=\mu_{\Psi,\vartheta}$ as in \eqref{eq:reweighted} (with respect to $r,\Delta_0$). Then
\[
 \E_{\Psi,v}\Bigl[\ind[Z(\Psi)>0]\,\bigl|\E_\nu[\beta_{\Psi,v}^2]-\E_\mu[\beta_{\Psi,v}^2]\bigr|\Bigr]=o_n(1).
\]
\end{lemma}

\begin{proof}[Proof of \pref{lem:mean-bias}]
If $\delta>\alpha_{\mathrm{rec}}(k)$, no integer $m'$ satisfies $0\le m'\le(\alpha_{\mathrm{rec}}(k)-\delta)n$ and \pref{lem:mean-bias} holds vacuously; assume $\delta\le\alpha_{\mathrm{rec}}(k)$. Every such $m'$ satisfies $m'\le(\alpha_*-\delta)n$ by \eqref{eq:rec-below-star}.
We choose $r$, $\Delta_0$, and $\vartheta_0$ in this order.
As in \pref{sec:random-ksat}, conditional Jensen's inequality shows that $\E[(2q_{v,r}-1)^2]$ is nonincreasing in $r$ (here $(2q_{v,r}-1)^2\equiv1$ when $\Psi$ is unsatisfiable), so the $r$-limit below exists.

Fix a density $\alpha\in[0,\alpha_{\mathrm{rec}}(k)-\delta]$ and $m'=\lfloor\alpha n\rfloor$. On satisfiable $\Psi$, we have $\E_{\mu_\Psi}[X_v]=2p_v-1$, so $\E_v[(2p_v-1)^2]=\E_{X,Y}[X\cdot Y]/n$ for independent $X,Y\sim\mu_\Psi$; since $|X\cdot Y|\le n$, \pref{lem:overlap} and the bound $(2p_v-1)^2\le1$ off its high-probability event show $\E[(2p_v-1)^2]\le\xi_k/32+o_n(1)$. Since $|(2y-1)^2-(2x-1)^2|\le 4|y-x|$ for $x,y\in[0,1]$,
\[
 \E\bigl[(2q_{v,r}-1)^2\bigr]\le\E\bigl[(2p_v-1)^2\bigr]+4\E\bigl[|q_{v,r}-p_v|\bigr],
\]
and passing to the limit using $R_k(\alpha)=0$ shows
\[
 \lim_{r\to\infty}\limsup_{n\to\infty}\E\bigl[(2q_{v,r}-1)^2\bigr]\le \frac{\xi_k}{32}<\frac{\xi_k}{16}.
\]

We claim that a single $r$ ensures $\E[(2q_{v,r}-1)^2]\le \xi_k/16$ for all sufficiently large $n$ and every $0\le m'\le(\alpha_{\mathrm{rec}}(k)-\delta)n$.
Otherwise, by compactness we extract a violating sequence with strictly increasing $n_j\to\infty$, $r_j\to\infty$, and $0\le m_j\le(\alpha_{\mathrm{rec}}(k)-\delta)n_j$ such that $m_j/n_j\to\alpha\in[0,\alpha_{\mathrm{rec}}(k)-\delta]$. For any fixed $r'\ge1$, decreasing $r_j$ to $r'$ preserves the violation for sufficiently large $j$, by monotonicity in $r$.
By \pref{lem:wyyz-marginal-limit} along $\{(n_j,m_j)\}$ and along $(n,\lfloor\alpha n\rfloor)$, and by boundedness and continuity of $y\mapsto(2y-1)^2$ on $[0,1]$, the limit of $\E[(2q_{v,r'}-1)^2]$ along $\{(n_j,m_j)\}$ equals its limit at $m'=\lfloor\alpha n\rfloor$. Hence this limit is at least $\xi_k/16$ for every $r'\ge1$, contradicting the strict bound above.

Fix this $r$. By \pref{lem:local-tree}, we choose $\Delta_0$ so that $v$ is not $(r,\Delta_0)$-locally tree-like with probability at most $\xi_k/16$ for all sufficiently large $n$ and every $0\le m'\le(\alpha_{\mathrm{rec}}(k)-\delta)n$.
If $v$ is locally tree-like, then $\beta_{\Psi,v}(X)=|2q_{v,r}-1|$ for satisfiable $\Psi$ and $X\sim\mu_\Psi$ by \pref{def:local-bias}.
Since $\beta_{\Psi,v}\le 1$,
\[
 n^{-1}\E_\Psi\bigl[\ind[Z(\Psi)>0]\,\E_{\mu_\Psi}[\mathrm{Bias}_\Psi]\bigr]
 =\E_{\Psi,v}\bigl[\ind[Z(\Psi)>0]\,\E_{\mu_\Psi}[\beta_{\Psi,v}^2]\bigr]
 \le\E\bigl[(2q_{v,r}-1)^2\bigr]+\frac{\xi_k}{16}\le\frac{\xi_k}{8}.
\]

Finally, suppose no $\vartheta_0>0$ suffices. Then there exists a violating sequence with strictly increasing $n_j\to\infty$, $0\le m_j\le(\alpha_{\mathrm{rec}}(k)-\delta)n_j$, and $0\le\vartheta_j\to 0$; we set $m'(n_j)=m_j$ and $\vartheta(n_j)=\vartheta_j$ along $\{n_j\}$, and $m'(n)=0$ and $\vartheta(n)=0$ for $n\notin\{n_j\}$ ($n\ge k$).
Since $n^{-1}\mathrm{Bias}_\Psi=\E_v[\beta_{\Psi,v}^2]$, \pref{lem:local-stability} with $\vartheta=\vartheta(n)$ and the bound above show that along $\{n_j\}$, $n_j^{-1}\E_\Psi[\ind[Z(\Psi)>0]\,\E_{\mu_{\Psi,\vartheta_j}}[\mathrm{Bias}_\Psi]]\le \xi_k/8+o_j(1)$, which is at most $\xi_k/4$ for sufficiently large $j$, contradicting the choice of the sequence and proving \pref{lem:mean-bias}.
\end{proof}

\subsection{Separated positions and bias products}

\pref{thm:local-uniformity} bounds the average of the squared local biases over the variables of a typical solution. We next need bounds for products of these biases.
For a sequence of (possibly dependent or repeated) variables $v_1,\ldots,v_s\in V(\Psi)$, we isolate the separated positions whose interiors decouple (\pref{lem:interiors}) and bound products of their squared local biases (\pref{lem:bias-product}).

\begin{definition}[Separated positions]\label{def:separated}
Let $r,\Delta_0\ge1$ and $s\ge0$ be integers, let $\Psi$ be a formula, and let $v_1,\ldots,v_s\in V(\Psi)$ be a sequence of variables.
Position $j\in[s]$ is \emph{separated} if $v_j$ is $(r,\Delta_0)$-locally tree-like in $\Psi$ and $\operatorname{dist}_\Psi(v_j,v_{j'})>2r$ for every $j'\in[s]\setminus\{j\}$.
\end{definition}

In particular, repeated occurrences of the same variable are never separated.

\begin{lemma}[Disjoint balls and independent interiors]\label{lem:interiors}
Let $r,\Delta_0\ge1$ and $s\ge0$ be integers, let $\Psi$ be a formula, and let $v_1,\ldots,v_s\in V(\Psi)$ have separated positions $S_{\mathrm{sep}}\subseteq[s]$ (\pref{def:separated}).
\begin{enumerate}[label=\textup{(\roman*)}]
\item\label{item:interiors-disjoint} The factor-graph balls $B_{\Psi,r}(v_j)$ ($j\in S_{\mathrm{sep}}$) are pairwise disjoint and contain no other entry $v_{j'}$ ($j'\ne j$).
\item\label{item:interiors-independent} If $\Psi$ is satisfiable, then conditionally on the spins outside $D_{\mathrm{sep}}=\bigcup_{j\in S_{\mathrm{sep}}}B^\circ_{\Psi,r}(v_j)$, the spins on the interiors $B^\circ_{\Psi,r}(v_j)$ ($j\in S_{\mathrm{sep}}$) are mutually independent under $\mu_\Psi$, with each marginal depending only on the spins on $\partial B_{\Psi,r}(v_j)$ and coinciding with its conditional distribution given all spins outside $B^\circ_{\Psi,r}(v_j)$.
\end{enumerate}
\end{lemma}

\begin{proof}
For part~\conditionref{item:interiors-disjoint}, if $j\in S_{\mathrm{sep}}$ and $j'\ne j$, then $\operatorname{dist}_\Psi(v_j,v_{j'})\ge2r+1$ by \pref{def:separated}. Hence $v_{j'}\notin B_{\Psi,r}(v_j)$, and the factor-graph distance between $v_j$ and $v_{j'}$ is at least $4r+2$. Since every vertex of $B_{\Psi,r}(v_j)$ lies within factor-graph distance $2r$ of $v_j$, the triangle inequality shows that the factor-graph balls $B_{\Psi,r}(v_j)$ ($j\in S_{\mathrm{sep}}$) are pairwise disjoint (sharing neither variables nor clauses).

For part~\conditionref{item:interiors-independent}, every clause meeting $B^\circ_{\Psi,r}(v_j)$ lies in $B_{\Psi,r}(v_j)$. By part~\conditionref{item:interiors-disjoint}, these clauses are pairwise disjoint across $j\in S_{\mathrm{sep}}$ and every boundary $\partial B_{\Psi,r}(v_j)$ lies outside $D_{\mathrm{sep}}$. Since $\mu_\Psi$ is uniform on $\Omega_\Psi$, fixing the spins outside $D_{\mathrm{sep}}$ therefore makes the feasible extensions on $D_{\mathrm{sep}}$ the Cartesian product of the feasible extensions on each $B^\circ_{\Psi,r}(v_j)$ ($j\in S_{\mathrm{sep}}$), each constrained only by the spins on $\partial B_{\Psi,r}(v_j)$ (matching the constraints when all spins outside $B^\circ_{\Psi,r}(v_j)$ are fixed). This proves \pref{lem:interiors}.
\end{proof}

For a satisfiable formula $\Psi$, $\sigma\in\Omega_\Psi$, and a sequence $v_1,\ldots,v_s\in V(\Psi)$, we set $\widehat\beta_j(\sigma)=\beta_{\Psi,v_j}(\sigma)$ if position $j$ is separated and $\widehat\beta_j(\sigma)=1$ otherwise (when $v_1,\ldots,v_s$ are distinct, we also index by variable and write $\widehat\beta_{v_j}$).
The next lemma bounds products of $\widehat\beta_j(\sigma)^2$ for dependent random variables $v_1,\ldots,v_s$; for a uniformly random subset of $V(\Psi)$ and the local biases $\beta_{\Psi,v}(\sigma)$ themselves, such a bound follows from~\cite[Lemma~2.5]{WYYZ26}.

\begin{lemma}[Products of squared local biases]\label{lem:bias-product}
Let $k\ge2$, $r,\Delta_0,N\ge1$, and $s\ge0$ be integers, and with $n_0$ as in \pref{lem:ball-size}, let $\theta>0$ satisfy $2n_0s\le\theta^2N$. Let $\Psi$ be a satisfiable formula on $N$ variables with clauses of size at most $k$. Fix $\sigma\in\Omega_\Psi$ with $\mathrm{Bias}_\Psi(\sigma)\le\theta N$, and let $(v_1,\ldots,v_s)$ be a random sequence in $V(\Psi)$ such that, for each $j\in[s]$ and every $v\in V(\Psi)$,
\[
 \Pr\bigl[v_j=v\mid (v_{j'})_{j'\ne j}\bigr]\le\frac{2}{N}
 \qquad\text{almost surely}.
\]
Then, for every fixed $J\subseteq[s]$,
\[
 \E\Bigl[\prod_{j\in J}\widehat\beta_j(\sigma)^2\Bigr]
 \le(4\theta)^{|J|}.
\]
\end{lemma}

\begin{proof}
A close pair of entries spoils both positions even though a single pass detects the conflict only on the second draw. We therefore expose the sequence in both the forward and reverse orders, catching every non-separated locally tree-like position in at least one pass, and combine the two product bounds by Cauchy--Schwarz.
In the forward order, let $E_j^+$ be the event that $v_j$ is $(r,\Delta_0)$-locally tree-like and lies within distance $2r$ of some earlier draw $v_{j'}$ ($j'<j$). Define $E_j^-$ analogously in the reverse order (within distance $2r$ of some later draw $v_{j'}$ with $j'>j$). For each $j\in[s]$, we set
\[
 Y_j^\pm=\beta_{\Psi,v_j}(\sigma)^2+\theta+\theta^{-1}\ind[E_j^\pm].
\]

In either order, the conditional probability bound in the lemma holds given the preceding draws by iterated expectation.
Consequently, $\E[\beta_{\Psi,v_j}(\sigma)^2\mid\text{preceding draws}]\le (2/N)\mathrm{Bias}_\Psi(\sigma)\le 2\theta$.
Moreover, by \pref{lem:ball-size}, at most $n_0$ locally tree-like variables lie within distance $2r$ of each preceding draw, so at most $n_0 s$ choices for $v_j$ trigger $E_j^\pm$. Since $2n_0 s\le\theta^2N$,
\[
 \E\bigl[Y_j^\pm\mid\text{preceding draws}\bigr]
 \le 2\theta+\theta+\frac{2n_0 s}{\theta N}\le 4\theta.
\]
Since $Y_j^+$ depends only on $(v_1,\ldots,v_j)$ and $Y_j^-$ depends only on $(v_j,\ldots,v_s)$, peeling off the last (respectively, first) index of $J$ via the tower property shows
\[
 \E\Bigl[\prod_{j\in J}Y_j^+\Bigr]\le(4\theta)^{|J|},
 \qquad
 \E\Bigl[\prod_{j\in J}Y_j^-\Bigr]\le(4\theta)^{|J|}.
\]

We claim that $\widehat\beta_j(\sigma)^4\le Y_j^+ Y_j^-$ in all cases. If position $j$ is separated or $v_j$ is not locally tree-like, then $\widehat\beta_j(\sigma)=\beta_{\Psi,v_j}(\sigma)$ by the definition of $\widehat\beta_j$ and \pref{def:local-bias}, and $Y_j^\pm\ge\beta_{\Psi,v_j}(\sigma)^2$. Otherwise, $v_j$ is locally tree-like but not separated, so at least one of $E_j^+$ or $E_j^-$ holds; one of $Y_j^+,Y_j^-$ is then at least $\theta^{-1}$ while the other is at least $\theta$, making $Y_j^+Y_j^-\ge 1=\widehat\beta_j(\sigma)^4$.
Applying Cauchy--Schwarz therefore shows
\[
 \E\Bigl[\prod_{j\in J}\widehat\beta_j(\sigma)^2\Bigr]
 \le\E\Bigl[\prod_{j\in J}Y_j^+\Bigr]^{1/2}\E\Bigl[\prod_{j\in J}Y_j^-\Bigr]^{1/2}
 \le(4\theta)^{|J|},
\]
proving \pref{lem:bias-product}.
\end{proof}
\end{manuscriptpart}
\begin{manuscriptpart}
\color{black}
\setlength{\parfillskip}{0pt plus .62\linewidth}
\section{The weak comparison of Dirichlet forms}\label{sec:repair}

To prove \pref{thm:ksat-comparison}, we extend $f:\Omega_i\to\R$ to $\overline f:\Omega_{i-1}\to\R$ with $\overline f|_{\Omega_i}=f$. We average $f$ over local repairs of solutions that violate $c_i$ and compare the repaired solutions along paths in $\Omega_i$. The additive error accounts for edges with an endpoint in a small set $\mathcal B$ of assignments (\pref{lem:repair-typical}).

Fix sufficiently large $k$, $\delta>0$ and $\alpha=m/n$ satisfying \eqref{eq:sampling-range}. Take $n$ sufficiently large in terms of $k$ and $\delta$. Let $\mathcal G_{\mathrm{rep}}$ be the event that $\mathcal G_{\mathrm{ex}}$ holds and $\Phi_i-F$ is $\mathrm{e}^{-\kappa n}$-locally uniform on average for every $0\le i\le m$ and $F\subseteq[n]$ with $|F|\le\kappa n$. Since $m\le\alpha_*n$ by \eqref{eq:rec-below-star}, this event holds with high probability over $\Phi$ by \pref{lem:excess} and \pref{thm:local-uniformity}.

\subsection{Extending a function to relaxed solutions}\label{sec:repair-layers}

We first extend $f$ to relaxed solutions, which need only satisfy the clauses that avoid a set $U$ of variables. For $U=\{v\}$ with $v\in\vbl(c_i)$, all remaining clauses belong to $\Phi_{i-1}$. This relaxation therefore contains every old solution.

\begin{definition}[Relaxed solutions and extensions]\label{def:layers}
For a formula $\Psi$ and $U\subseteq V(\Psi)$, the \emph{layer} indexed by $U$ consists of the \emph{relaxed solutions}
\[
 \mathcal X_U(\Psi)=
 \{\sigma\in\{-1,+1\}^{V(\Psi)}:
 \sigma\models c\text{ for every }c\in\Psi\text{ with }\vbl(c)\cap U=\varnothing\}.
\]
A set $U$ is \emph{attached} to $R\subseteq V(\Psi)$ if each connected component of the variable dependency graph induced by $U$ contains a variable of $R$. For a seed set $R$ and an integer $\ell\ge0$, let
\[
 \mathcal U(\Psi,R,\ell)=
 \{U\subseteq V(\Psi): |U|\le\ell,\ U\text{ is attached to }R\}.
\]
For satisfiable $\Psi$, define the maximum ratio of relaxed solutions to solutions by
\[
 \Xi(\Psi,R,\ell)=\max_{U\in\mathcal U(\Psi,R,\ell)}
 \frac{|\mathcal X_U(\Psi)|}{Z(\Psi)}.
\]
An \emph{extension} of $f:\Omega_\Psi\to\R$ to these layers is a family $\widehat f=(\widehat f_U)_{U\in\mathcal U(\Psi,R,\ell)}$ with $\widehat f_\varnothing=f$. Each $\widehat f_U:\mathcal X_U(\Psi)\to\R$ depends only on the spins outside $U$.
\end{definition}

Let $\mathcal U=\mathcal U(\Psi,R,\ell)$ and $\mathcal X_U=\mathcal X_U(\Psi)$. The spins in $U$ are free, so $|\mathcal X_U|=2^{|U|}Z(\Psi-U)$ and $\mathcal X_\varnothing=\Omega_\Psi$. For $U',U\in\mathcal U$, let $U'\prec U$ mean that $U$ is obtained from $U'$ by adding one variable. Then $\mathcal X_{U'}\subseteq\mathcal X_U$, but $\widehat f_{U'}$ and $\widehat f_U$ may differ on $\mathcal X_{U'}$.

A \emph{horizontal edge} joins two assignments one flip apart in the same layer. A \emph{vertical edge} joins the copies of the same assignment $\sigma\in\mathcal X_{U'}$ in layers $U'$ and $U$ with $U'\prec U$.

For $\Psi=\Phi_i$, take $R=\{v\}$ with $v\in\vbl(c_i)$ and $\ell\ge1$. We use $f$ on $\Omega_i$ and $\widehat f_{\{v\}}$ on $\Omega_{i-1}\setminus\Omega_i$. Along an edge between these sets, we first follow a vertical edge at the endpoint in $\Omega_i$ and then a horizontal edge in layer $\{v\}$.

For $q=1/(2^k k^2)$, we define the \emph{layered Dirichlet form} by
\begin{equation}\label{eq:weighted-energy}
 \mathcal{E}_{\mathrm{lay}}(\widehat f,\widehat f)
 =\sum_{U\in\mathcal U}\frac{q^{|U|}}{Z(\Psi)}
 \left(
 \sum_{\substack{\{\sigma,\sigma'\}\subseteq\mathcal X_U\\ \mathrm{d}_{\mathrm{H}}(\sigma,\sigma')=1}}
 (\widehat f_U(\sigma)-\widehat f_U(\sigma'))^2
 +\sum_{\substack{U'\in\mathcal U\\U'\prec U}}\sum_{\sigma\in\mathcal X_{U'}}
 (\widehat f_U(\sigma)-\widehat f_{U'}(\sigma))^2
 \right).
\end{equation}

Let $r,\Delta_0,\kappa$ be as in \pref{thm:local-uniformity}, $n_0$ as in \pref{lem:ball-size} and $\kappa_0$ as in \pref{lem:excess}. We take $\ell=b$ with $(\ln n)/k\le b\le\gamma n$. To apply the bounds on excess and local uniformity on average after enlarging $U$, we choose $\gamma=\gamma(k,\delta)>0$ so that
\begin{equation}\label{eq:gamma-small}
 5\gamma\le\kappa_0,\qquad
 10k\Delta_k\gamma\le\min\{\kappa,2^{-k}/n_0\}.
\end{equation}
For each such integer $b$ and each of \cref{lem:layer-extension,lem:repair-typical}, the probability over $\Phi$ and $R$ that $\mathcal G_{\mathrm{rep}}$ holds but the lemma fails is at most $1/n^4$.

\newcounter{repairpart}[theorem]
\def\theHrepairpart{\theHtheorem.\arabic{repairpart}}
\renewcommand{\therepairpart}{\textup{(\roman{repairpart})}}
\newcommand{\repairanchor}[1]{\refstepcounter{repairpart}\label{#1}}
\newcommand{\repairpart}[1]{\repairanchor{#1}\therepairpart\nobreakspace}
\Needspace{5\baselineskip}
\begin{lemma}[Extension to relaxed solutions]
\label{lem:layer-extension}
Let $\Psi=\Phi_i$ for $0\le i\le m$ and let
$R\subseteq[n]$ be independent of $\Psi$ with
$|R|\le3k^2b$.
Then \repairpart{item:ext-ratio}$\Xi(\Psi,R,b)\le k^{10^4 b}$
and \repairpart{item:ext-energy}every $f:\Omega_\Psi\to\R$
has an \hyperref[def:layers]{extension} $\widehat f$ satisfying
\[
 \mathcal{E}_{\mathrm{lay}}(\widehat f,\widehat f)
 \le 2n^2 k^{10^4 b}\,\mathcal{E}_\Psi(f,f)
 +2^{-kb}\,\osc(f)^2.
\]
\end{lemma}

\begin{proof}[Proof of \pref{thm:ksat-comparison}]
For each $i$ and $b$, we apply \pref{lem:layer-extension} to $\Phi_i$ with $R=\{v\}$ for every fixed $v\in[n]$. By a union bound over $m$ insertions, $n$ variables and at most $n$ choices of $b$, the failure probability is at most $\Pr[\mathcal G_{\mathrm{rep}}^c]+m/n^2=o_n(1)$. We can therefore choose $v\in\vbl(c_i)$ after seeing $c_i$.

Since $\Omega_i\subseteq\Omega_{i-1}\subseteq\mathcal X_{\{v\}}(\Phi_i)$, we set $\overline f=f$ on $\Omega_i$ and $\overline f=\widehat f_{\{v\}}$ on $\Omega_{i-1}\setminus\Omega_i$.
Consider an edge $\{x,y\}$ of $\Omega_{i-1}$. If both endpoints satisfy $c_i$ or both violate it, we use the horizontal edge in layer $\varnothing$ or $\{v\}$, respectively. If only $x$ satisfies $c_i$, we compare the values at $x$ and $y$ along the vertical edge at $x$ and the horizontal edge from $x$ to $y$ in layer $\{v\}$.
\[
 (\overline f(x)-\overline f(y))^2
 \le 2\bigl(f(x)-\widehat f_{\{v\}}(x)\bigr)^2
 +2\bigl(\widehat f_{\{v\}}(x)-\widehat f_{\{v\}}(y)\bigr)^2.
\]
Distinct edges of $\Omega_{i-1}$ use distinct horizontal edges. Each vertical edge at $x$ occurs at most once, since a flip can falsify $c_i$ only by changing its unique true literal. Even with the factor of two, the coefficient in \eqref{eq:heat-bath} is at most $1/(nZ(\Phi_{i-1}))\le q/Z(\Phi_i)$, the smaller of the two layer weights, \mbox{since $nq\ge1$ and $Z(\Phi_i)\le Z(\Phi_{i-1})$.}

For $\mathrm{e}^{-\gamma n}\le\eta\le1/n$, the least
integer $b$ with $2^{-kb}\le\eta$ satisfies
\begin{equation}\label{eq:scale}
 b=\left\lceil\frac{\log_2(1/\eta)}{k}\right\rceil,\qquad
 2^{kb}<2^k/\eta\le 1/\eta^2.
\end{equation}
Here $2^k\le n\le1/\eta\le\mathrm e^{\gamma n}$, so $(\ln n)/k\le b\le\gamma n$ for large $k$. Since $k^{4\cdot10^5}\le2^k$, we have \mbox{$k^{10^4 b}\le 2^{kb/40}\le\eta^{-1/20}$. By \pref{lem:layer-extension},}
\[
 \mathcal E_{i-1}(\overline f,\overline f)
 \le\mathcal E_{\mathrm{lay}}(\widehat f,\widehat f)
 \le\Gamma\,\mathcal E_i(f,f)+\eta\,\osc(f)^2. \qedhere
\]
\end{proof}

For the proof of \pref{lem:layer-extension} in \cref{sec:repair-kernel,sec:repair-walks}, we count sets $J\supseteq J_0$ attached to $R$. Fix $R,J_0\subseteq V(\Psi)$ and a variable order. Suppose each clause has size at most $k$. We start with $H=J_0$. At each step we test the first untested variable outside $J_0$ that belongs to $R$ or has a neighbor in $H$. We add it to $H$ independently with probability $q/(1+q)$ and repeat until no such variable remains.

If we accept exactly the tested variables in $J$, the search reaches all of $J$ since each component contains a variable of $R$. All tests are in $R$ or in clauses containing a variable of $J$. There are $|J\setminus J_0|$ acceptances and at most $|R|+km_\Psi(J)$ tests. Since $1/(1+q)\ge\exp(-q)$,
\begin{equation}\label{eq:search-prob}
 \Pr[H=J\mid\Psi]
 \ge q^{|J\setminus J_0|}\exp\bigl(-q(|R|+km_\Psi(J))\bigr).
\end{equation}
For $m_0\ge0$, we sum over the disjoint outcomes with $m_\Psi(J)\le m_0$ to obtain
\begin{equation}\label{eq:attached-count}
 \sum_{\substack{J\supseteq J_0\text{ attached to }R\\m_\Psi(J)\le m_0}}
 q^{|J\setminus J_0|}\le \exp\bigl(q(|R|+km_0)\bigr).
\end{equation}
For $m_0=\Delta_k b$ and $|R|\le k\Delta_k b$, the right side is at most $k^b$ since $qk\Delta_k=100(\ln k)/k$.

\subsection{Repairing a relaxed solution}\label{sec:repair-kernel}

To repair $\sigma\in\mathcal X_U$, we adapt the local repair and tree update of Wang, Yin, Yu, and Zhang~\cite[Sections~7.3 and~4.2]{WYYZ26}. We first enlarge $U$ to a set $I$. We then restore the dropped clauses by assigning spins in $I$ and resampling disjoint tree interiors outside $I$ with fixed boundary spins. Both steps use only the spins outside $U$. Thus two assignments differing only at $w$ have the same repair distribution when we start from $U\cup\{w\}$.

\Needspace{5\baselineskip}
Let $b,\Psi,R$ be as in \pref{lem:layer-extension} and $k_c(I)=|\vbl(c)\cap I|$. To allow both starting sets \mbox{and their enlargements, we consider}
\[
 \mathcal F=\bigcup_{w\in[n]}\mathcal U(\Psi,R\cup\{w\},4b).
\]
Let $T_c$ consist of the three variables of $c$ with smallest indices. For $I\in\mathcal F$, we satisfy $c$ inside $I$ if $T_c\subseteq I$. The clauses for which we seek a true literal outside $I$ form the set
\[
 \mathcal L_I=\{c\in\Psi:k_c(I)>0,\ T_c\nsubseteq I\}.
\]

For $k_c(I)>0$ and $v\in\vbl(c)\setminus I$, the pair $(c,v)$ is an \emph{exterior occurrence}. We form a sequence by listing $v$ once for each exterior occurrence $(c,v)$, including those of clauses with $T_c\subseteq I$. An occurrence is \emph{separated} if its position in this sequence is separated in $\Psi-I$ (\pref{def:separated}).

For a separated occurrence, its \emph{$I$-interior} and \emph{$I$-boundary} are $B^\circ_{\Psi-I,r}(v)$ and $\partial B_{\Psi-I,r}(v)$. The interior contains no other exterior occurrence. Hence among the clauses with $k_c(I)>0$, resampling this interior can affect only $c$, and only through $v$.

For $\sigma\in\mathcal X_I$, a separated occurrence $(c,v)$ is \emph{good} if the local bias at $v$ in $\Psi-I$ under $\sigma_{[n]\setminus I}$ is at most $1/k^2$. Resampling its interior then assigns either sign to $v$ with probability close to $1/2$. Let $g_c(I,\sigma)$ count the good occurrences in $c$.

\begin{lemma}[Normal relaxed solutions]\label{lem:repair-typical}
There is a set $\mathcal B$ of at most $2^{-100kb}Z(\Psi)$ assignments such that for every $I\in\mathcal F$,
\repairpart{item:repair-counts}$m_\Psi(I)\le\Delta_k b$ and \repairpart{item:repair-normal}every $\sigma\in\mathcal X_I\setminus\mathcal B$ satisfies
\[
 \sum_{c\in\Psi:\,k_c(I)>0}\max\{0,k-3-g_c(I,\sigma)\}\le10^4 b.
\]
\end{lemma}

We call an assignment $\sigma$ \emph{normal} if $\sigma\notin\mathcal B$. The term $k-3$ allows for one variable in $I$ and two exterior occurrences that are not good (see \pref{sec:repair-typical-proof}). We assume $\mathcal G_{\mathrm{rep}}$ and \pref{lem:repair-typical} and resolve ties in a fixed order.

If $c\in\mathcal L_I$ has no good occurrence, we add $T_c$ to $I$ so that we can satisfy $c$ inside $I$. To count these additions, we check that the selected clauses cannot acquire good occurrences as $I$ grows.

\begin{claim}\label{claim:good}
Let $I\subseteq J\subseteq[n]$. For $\sigma\in\mathcal X_I$ and $k_c(I)>0$, every good occurrence of $c$ for $J$ is good for $I$, so $g_c(J,\sigma)\le g_c(I,\sigma)$. Every $J$-boundary is disjoint from every $I$-interior.
\end{claim}

\begin{proof}
Suppose $(c,v)$ is good for $J$. Each clause restored in passing from $\Psi-J$ to $\Psi-I$ contains a variable of $J$ and avoids $I$, so it differs from $c$. By separation, none intersects the radius-$2r$ neighborhood of $v$ in $\Psi-J$. Thus the neighborhood, its degrees and its boundary spins are unchanged. Any other exterior occurrence for $I$ in this neighborhood would also be one for $J$. Hence $(c,v)$ remains separated with the same bias.

For $x$ on a $J$-boundary centered at $v$, every variable at distance less than $r$ from $x$ in $\Psi-J$ is distinct from $v$ and within distance $2r$ of $v$. By separation, none belongs to a clause containing a variable of $J$. This neighborhood of $x$ is unchanged in $\Psi-I$ and contains no center of an $I$-interior.
\end{proof}

For normal $\sigma\in\mathcal X_{I_0}$ with $I_0\in\mathcal F$ and $|I_0|\le2b$, we start at $I=I_0$ and repeat the rule above until every clause in $\mathcal L_I$ has a good occurrence. We call such an $I$ \emph{closed} at $\sigma$. Each selected clause still has no good occurrence by \pref{claim:good} and contributes at least $k/2$ to the sum in \pref{lem:repair-typical}\conditionref{item:repair-normal}. As long as $I\in\mathcal F$, we select at most $2\cdot10^4 b/k$ clauses and add at most three variables per clause. Hence $|I|\le3b$ for large $k$, so the next addition of at most three neighbors keeps $I$ in $\mathcal F$.

The final set is the \emph{closure} of $I_0$ at $\sigma$. Any closed $J$ containing the current $I$ must contain $T_c$ for each selected $c$, since $c$ has no good occurrence for $J$ either. The closure is therefore the smallest closed set containing $I_0$, and closures preserve inclusion. The choices depend only on spins outside $I_0$.

To satisfy the clauses with $T_c\subseteq I$ one at a time, we look for a variable of $I$ that occurs in just one remaining clause. We can then satisfy that clause without affecting the others. Since $|I|\le4b\le2\kappa_0 n$, the excess bound of \pref{lem:excess} applies to every subset of $I$. It forces the average number of occurrences per variable of $I$ to be less than two in every nonempty subfamily.

\begin{claim}\label{claim:peel}
Any family of distinct clause occurrences with $k_c(I)\ge3$ can be ordered as $e_1,\ldots,e_t$ with distinct $v_s\in\vbl(e_s)\cap I$ such that $v_s$ occurs in no later clause.
\end{claim}

\begin{proof}
For any nonempty subfamily, let $I'$ be the union of $\vbl(c)\cap I$ over its clauses. Since each contains at least three variables of $I'$, we have $2\sum_c k_c(I')\le3\operatorname{ex}_\Psi(I')<4|I'|$. Some variable occurs only once. We choose it for its clause, remove the clause and repeat.
\end{proof}

For the clauses with $T_c\subseteq I$, we set each $v_s$ to satisfy its literal in $e_s$. We set the other spins in $I$ to $1$ and denote the resulting assignment by $\tau_I^*$.

For each $c\in\mathcal L_I$, we group the $I$-interiors of all its separated occurrences. These groups depend only on $\Psi$ and $I$. Under $\mu_{\Psi-I}$, conditional on the spins outside the groups, the interiors are independent and their distributions depend only on their respective boundary spins (\pref{lem:interiors}\conditionref{item:interiors-independent}).
With the boundary spins fixed, we resample the groups independently, conditioning each on at least one true center literal in its clause. This event has positive probability since $I$ is closed. Each group affects only its own clause among those with $k_c(I)>0$. Thus the update preserves $\Psi-I$ and satisfies every clause in $\mathcal L_I$. We set the spins in $I$ to $\tau_I^*$ and denote the distribution of the resulting solution by $R_I(\sigma,\cdot)$.

Following Smith~\cite[Eq.~(9) and Theorem~4]{Smi15}, we assign each new state a distribution on the original states and average $f$ against it. For normal $\sigma\in\mathcal X_U$, this is the repair distribution for the closure $I$ of $U$ at $\sigma$. We set
\[
 \widehat f_U(\sigma)=R_I f(\sigma)
 =\E_{X\sim R_I(\sigma,\cdot)}[f(X)].
\]
We keep $\widehat f_\varnothing=f$ on all solutions. For $U\ne\varnothing$, both $I$ and the repair distribution depend only on the spins outside $U$. To extend $\widehat f_U$ to $\sigma\in\mathcal X_U\cap\mathcal B$, we use the value at any normal assignment agreeing with $\sigma$ outside $U$, or $\min f$ if none exists.

We count normal assignments with closure $I$ by sending unit mass from each to solutions according to $R_I$. To control the mass along paths between repairs, we allow a \emph{partial repair} that resamples a fixed collection of whole groups and copies $\tau_I^*$ on a fixed subset of $I$. Without the center conditions, resampling preserves counting measure on $\mathcal X_I$. Copying spins in $I$ merges at most $2^{4b}$ inputs.

Given the spins outside the groups, let $p_c$ be the probability under $\mu_{\Psi-I}$ that all center literals of $c\in\mathcal L_I$ are false. For each good occurrence, either sign at its center has probability at most $\exp(1/k^2)/2$, so $p_c\le\exp(1/k)/2^{g_c(I,\sigma)}$ by independence. Since $I$ is closed, $p_c\le3/4$. For normal $\sigma$, we have $p_c\le9/2^k$ for all but $10^4 b$ clauses. Hence $\sum_c p_c\le 10^4 b+9\Delta_k b/2^k\le10^3 b\ln k$ for large $k$. As $1-p_c\ge\exp(-2p_c)$, the mass at any output of a partial or full repair is at most
\begin{equation}\label{eq:cond-factor}
 2^{4b}\prod_{c\in\mathcal L_I}(1-p_c)^{-1}
 \le 2^{4b}\exp\left(2\sum_{c\in\mathcal L_I} p_c\right)
 \le k^{3\cdot10^3 b}.
\end{equation}
More generally, suppose an input measure on $\mathcal X_I$
has point masses at most $M$ and \eqref{eq:cond-factor}
holds throughout its support. For each input, conditioning
multiplies each transition probability by at most the product
in \eqref{eq:cond-factor}. Summing over inputs and using
the counting measure bound above, we obtain an output mass
of at most $M k^{3\cdot10^3 b}$ at each assignment.

\Needspace{6\baselineskip}
\subsection{Comparing repairs}\label{sec:repair-walks}

For normal assignments, we reduce the contributions of both types of edges in \eqref{eq:weighted-energy} to comparing repairs of the same assignment for sets $I\subseteq J$. Along a vertical edge between layers $U'\prec U$, the closure of $U'$ lies in that of $U$. Along a horizontal edge in layer $U$, the assignments $\sigma,\sigma'$ differ only at a variable $w$, but their closures $I,I'$ need not contain one another. The inputs agree outside $U\cup\{w\}$, so this set has a common closure $J$ containing $I$ and $I'$. Since $R_J f(\sigma)=R_J f(\sigma')$, we have
\[
 \bigl(\widehat f_U(\sigma)-\widehat f_U(\sigma')\bigr)^2
 \le 2\bigl(R_I f(\sigma)-R_J f(\sigma)\bigr)^2
 +2\bigl(R_{I'} f(\sigma')-R_J f(\sigma')\bigr)^2.
\]

By Jensen's inequality, it suffices to bound the mean squared difference of $f$ between two repaired solutions. We connect them by legal flips as in Diaconis and Saloff-Coste~\cite[Theorem~2.1]{DSC93}. We bound the coefficient of each squared difference by the maximum path length times the total mass of paths through that edge.

Let $\Psi$ be satisfiable with distinct variables in each clause. Fix disjoint blocks $K_1,\ldots,K_\ell$ of size at most $d$ and a finite measure $\nu$ on pairs of solutions $(X,Y)$ agreeing outside the blocks. Starting from $X^{(0)}=X$, we copy $Y$ on $K_t$ at step $t$ to obtain $X^{(t)}$, ending at $Y$.

\Needspace{9\baselineskip}
\begin{lemma}[Block bound]\label{lem:block-bound}
Suppose the following hold for every $1\le t\le\ell$.
\begin{enumerate}[label=\textup{(\roman*)}]
\item\label{item:block-path} For every $(X,Y)\in\operatorname{supp}(\nu)$, the assignment $X^{(t)}$ is a solution.
\item\label{item:block-forest} The block $K_t$ and its incident clauses induce a forest in the factor graph.
\item\label{item:block-mass} For each solution $\sigma$, the pairs with $X^{(t-1)}=\sigma$ have total mass at most $\nu_{\max}$.
\end{enumerate}
\begin{equation}\label{eq:block-bound}
 \text{Then for every $f:\Omega_\Psi\to\R$,}\enspace
 \int \bigl(f(X)-f(Y)\bigr)^2\,\mathrm{d}\nu(X,Y)
 \le \ell d\,2^d\nu_{\max}\;\sum_{\mathclap{\{x,y\}\in E(\Omega_\Psi)}}\;\bigl(f(x)-f(y)\bigr)^2.
\end{equation}
\end{lemma}

\begin{proof}
Fix $(X,Y)\in\operatorname{supp}(\nu)$. At step $t$, we flip the variables in $K_t$ where $X$ and $Y$ differ. For each clause with no literal true both before and after the step, we direct one edge from a variable whose literal becomes true to one whose literal becomes false. Both lie in $K_t$. A directed cycle would use distinct clauses and contradict \conditionref{item:block-forest}. In topological order the new literal becomes true before the old one becomes false, so every flip is legal.

Since the blocks are disjoint, the path has at most $\ell d$ flips and uses no edge twice. An edge identifies $K_t$ by the flipped variable and fixes $X^{(t-1)}$ outside $K_t$. At most $2^d$ choices remain, each of mass at most $\nu_{\max}$ by \conditionref{item:block-mass}. By Cauchy--Schwarz along each path, the coefficient of each squared difference after integration over $\nu$ is at most $\ell d\,2^d\nu_{\max}$.
\end{proof}

The repairs for $I\subseteq J$ may change the same spins. To keep the blocks disjoint, we copy the $J$-repair first and then undo the changes made by the $I$-repair outside those blocks.

\Needspace{6\baselineskip}
\begin{lemma}[Repair comparison]\label{lem:nested}
For $I,J\in\mathcal F$ with $I\subseteq J$ and every $f:\Omega_\Psi\to\R$,
\[
 \sum_{\substack{\sigma\in\mathcal X_I\setminus\mathcal B\\ I,J\text{ closed at }\sigma}}
 \bigl(R_I f(\sigma)-R_J f(\sigma)\bigr)^2
 \le k^{7\cdot 10^3 b}\sum_{\{x,y\}\in E(\Omega_\Psi)}\bigl(f(x)-f(y)\bigr)^2.
\]
\end{lemma}

\begin{proof}
For each normal assignment $\sigma$ in the sum, let $X\sim R_I(\sigma,\cdot)$ and $Y\sim R_J(\sigma,\cdot)$ be \mbox{independent repairs. By Jensen's inequality,}
\[
 \bigl(R_I f(\sigma)-R_J f(\sigma)\bigr)^2
 =\bigl(\E[f(X)-f(Y)]\bigr)^2\le\E[(f(X)-f(Y))^2].
\]
We apply \pref{lem:block-bound} to the resulting measure $\nu$ on pairs $(X,Y)$, with unit mass per input.

We first copy the groups of $J$-interiors from $Y$ one at a time. Their boundaries are unchanged by the $I$-repair and the other groups (\pref{claim:good} and \pref{lem:interiors}\conditionref{item:interiors-disjoint}). Each change preserves $\Psi-J$ and affects only its own clause among those with $k_c(J)>0$. A copied center satisfies that clause.
Every clause in $\mathcal L_J$ now has a true literal outside $J$. For the clauses with $T_c\subseteq J$, we copy $v_1,\ldots,v_t$ in the order of \pref{claim:peel}. Each $v_s$ satisfies $e_s$ without changing earlier chosen literals or later clauses. We then copy the remaining spins in $J$.

The current assignment now agrees with $Y$ on the union $J^+$ of $J$ and its groups. For each $I$-group $G$, we copy $Y$ on $G\setminus J^+$, where it agrees with $\sigma$. Each state is a partial $I$-repair followed by the full $J$-repair, which overwrites all overlaps. The first preserves $\Psi-J$ and the $J$-boundaries, so we reach $Y$ through solutions as required by \conditionref{item:block-path}.

The groups and singletons in $J^+$ and the nonempty sets $G\setminus J^+$ form disjoint blocks. For \conditionref{item:block-forest}, each group consists of disjoint trees in $\Psi-I$ or $\Psi-J$ by \pref{lem:interiors}\conditionref{item:interiors-disjoint}. In $\Psi$ only its own clause joins these trees at their centers, so each block induces a forest.

For \conditionref{item:block-mass}, each intermediate state results from a partial $I$-repair followed by a partial $J$-repair. Their groups and variables depend only on $I,J$ and the step. The first preserves the $J$-boundaries, so the second has the same conditional probabilities as at $\sigma$, even if the intermediate assignment lies in $\mathcal B$. Applying \eqref{eq:cond-factor} twice, we may take $\nu_{\max}=k^{6\cdot10^3 b}$.
By \pref{lem:repair-typical}, each repair uses at most $\Delta_k b$ groups. With at most $4b$ singletons, we have $\ell\le3\Delta_k b$. Each group has at most $k$ interiors of size at most $n_0$ by \pref{lem:ball-size}. With $d=kn_0$ fixed, $\ell d\,2^d\le k^b$ for large $n$ since $kb\ge\ln n$. \mbox{The coefficient in \eqref{eq:block-bound} is therefore at most $k^{7\cdot10^3 b}$.}
\end{proof}

\begin{proof}[Proof of \pref{lem:layer-extension}]
For fixed $w\in[n]$, the sets $J\in\mathcal U(\Psi,R\cup\{w\},4b)$ satisfy $m_\Psi(J)\le\Delta_k b$ by \pref{lem:repair-typical}. Since $|R\cup\{w\}|\le k\Delta_k b$, the sum in \eqref{eq:attached-count} is at most $k^b$. For $J_0=\varnothing$, this includes all layer indices, so $\sum_U q^{|U|}\le k^b$.
For $J_0=U$, we count the possible closures $J$ of $U$ and $U\cup\{w\}$. Each of the at most $2\cdot10^4 b/k$ selected clauses adds at most three variables. Including $w$, we have $|J\setminus U|\le10^5 b/k$ for large $n$. Since $q\ge\exp(-k)$, each such $J$ contributes at least $\exp(-10^5 b)$ to the sum. Each $J$ has at most $2^{4b}$ subsets, so for large $k$ there are at most \mbox{$2^{4b}k^b\exp(10^5 b)\le k^{10^3 b}$ pairs $I\subseteq J$.}

Each normal assignment sends unit mass to solutions and each solution receives at most $k^{3\cdot10^3 b}$ mass per closure. Hence $|\mathcal X_U|\le k^{4\cdot10^3 b}Z(\Psi)+|\mathcal B|\le k^{10^4 b}Z(\Psi)$.

For the horizontal edges in \eqref{eq:weighted-energy}, fix $U$ and the flipped variable $w$. Each normal assignment has at most one such neighbor, so its comparison with the common repair occurs at most once with coefficient two. By \pref{lem:nested}, the sum over these pairs $I\subseteq J$ is at most $2k^{8\cdot10^3 b}$ times the sum of squared differences over solution edges. The same bound holds for the vertical edges between fixed layers $U'\prec U$ since the closures are ordered by inclusion.
There are at most $n$ choices each of $w$ and $U'$. By $\sum_U q^{|U|}\le k^b$ and \eqref{eq:heat-bath}, the coefficient of $\mathcal E_\Psi(f,f)$ is at most $8n^2 k^{9\cdot10^3 b}\le 2n^2 k^{10^4 b}$.

For each $U$, at most $2n|\mathcal B|$ terms involve assignments in $\mathcal B$, each with squared difference at most $\osc(f)^2$. Their total weight is at most $2nk^b|\mathcal B|/Z(\Psi)\le2^{-kb}$ by \pref{lem:repair-typical} and $n\le\mathrm e^{kb}$.
\end{proof}

\end{manuscriptpart}
\begin{manuscriptpart}
\section{The directional weak Poincar\'e inequality}\label{sec:comparison}

At each insertion, the indicator of the incoming clause determines the direction in \pref{thm:functional}. To bound the sum of the insertion coefficients, we use the Fourier expansion of each indicator in the literal signs and average over these signs.

\begingroup
Fix an insertion $i$ and let $g_i=\ind[\cdot\models c_i]$ on the full cube. When $\Phi_i$ is satisfiable, $\mu_i$ is $\mu_{i-1}$ conditioned on $g_i=1$. Since $\E_{\mu_{i-1}}[g_i]=Z(\Phi_i)/Z(\Phi_{i-1})>0$, for every $f:\Omega_{i-1}\to\R$ we have
\[
 \E_{\mu_{i-1}}[f]-\E_{\mu_i}[f]
 =\E_{\mu_{i-1}}[f]-\frac{\E_{\mu_{i-1}}[fg_i]}{\E_{\mu_{i-1}}[g_i]}
 =-\frac{Z(\Phi_{i-1})}{Z(\Phi_i)}\Cov_{\mu_{i-1}}(f,g_i).
\]

Fix an integer scale $(\ln n)/k\le b\le\gamma n$ with $\gamma$ from \eqref{eq:gamma-small}. At insertion $i$ we start with a budget of $b$ variable deletions. We extend $f$ to $\mathcal X_U(\Phi_{i-1})$ for every $U$ with $|U|\le b$ whose components all meet the seed set $R$ (\pref{def:layers}). Thus we can delete $v$ alone exactly when $v\in R$. To allow this for every variable of $c_i$, choose $R\supseteq\vbl(c_i)$ with $|R|\le3k^2b$ by a fixed rule depending only on $b$ and $\vbl(c_i)$.
Write $\mathcal U=\mathcal U(\Phi_{i-1},R,b)$ for these layer indices and recall $\Xi=\Xi(\Phi_{i-1},R,b)$ and $q=2^{-k}k^{-2}$ from \pref{sec:repair-layers}.
For any extension $\widehat f$ with $\widehat f_\varnothing=f\not\equiv0$, multiply and divide by $\Xi^2\mathcal D(\widehat f)$, then bound the first factor by its supremum.
\begin{align}
 \bigl(\E_{\mu_{i-1}}[f]-\E_{\mu_i}[f]\bigr)^2
 &=\Cov_{\mu_{i-1}}(f,g_i)^2\left(\frac{Z(\Phi_{i-1})}{Z(\Phi_i)}\right)^2\notag\displaybreak[0]\\
 &=\frac{\Cov_{\mu_{i-1}}(f,g_i)^2}{\Xi^2\mathcal D(\widehat f)}
 \left(\Xi\frac{Z(\Phi_{i-1})}{Z(\Phi_i)}\right)^2
 \underbrace{\Bigl(\E_{\mu_{i-1}}[f^2]+k^bq^{-b}\mathcal E_{\mathrm{lay}}(\widehat f,\widehat f)\Bigr)}_{\mathcal D(\widehat f)}\label{eq:covariance-factorization}\\*
 &\le
 \underbrace{\sup_{\substack{\widehat h=(\widehat h_U)_{U\in\mathcal U}\\ \mathcal D(\widehat h)>0}}
 \frac{\Cov_{\mu_{i-1}}(\widehat h_\varnothing,g_i)^2}{\Xi^2\mathcal D(\widehat h)}}_{Q(g_i)}
 \left(\Xi\frac{Z(\Phi_{i-1})}{Z(\Phi_i)}\right)^2\mathcal D(\widehat f).\notag
\end{align}
The supremum ranges over all families of functions $\widehat h_U:\mathcal X_U(\Phi_{i-1})\to\R$ depending only on spins outside $U$. The base function $\widehat h_\varnothing$ varies over all functions on $\Omega_{i-1}$. Taking $\widehat h=\widehat f$ recovers the preceding quotient, while $Q(g_i)$ is independent of $f$. We bound the other two factors separately.
\endgroup

\Needspace{4\baselineskip}
\begin{lemma}[Insertion coefficients]\label{lem:projected-insertion}
Fix sufficiently large $k$ and $\delta>0$, and let $0\le m/n\le\alpha_{\mathrm{rec}}(k)-\delta$. With high probability over $\Phi$, every prefix is satisfiable and, for every scale $b$, insertion $i$ and $f:\Omega_{i-1}\to\R$, the coefficient $\omega_{i,b}=2n^2k^{50\,001b}q^{-b}Q(g_i)$ satisfies
\[
 \bigl(\E_{\mu_{i-1}}[f]-\E_{\mu_i}[f]\bigr)^2
 \le\omega_{i,b}\Bigl(\mathcal{E}_{i-1}(f,f)+2^{-kb}\,\osc(f)^2\Bigr).
\]
\end{lemma}

We prove this lemma just before \pref{sec:parity-induction}.

To bound $\sum_i\omega_{i,b}$ by Markov's inequality, we first average $Q(g_i)$ over the literal signs of $c_i$. Fixing a satisfiable $\Phi_{i-1}$ and $S=\vbl(c_i)$ fixes $R,\Xi,\mathcal D$ and leaves these signs independent and uniform. Each quotient in \eqref{eq:covariance-factorization} is quadratic in $g_i$. To cancel the cross terms after taking the supremum, we need the supremum itself to be quadratic.

Fix a satisfiable formula $\Psi$, a seed set $R$ and a remaining deletion budget $0\le j\le b$. Taking $\ell=j$ in \pref{def:layers} gives the family $\mathcal U(\Psi,R,j)$ of all $U\subseteq V(\Psi)$ with $|U|\le j$ such that every component of the variable dependency graph induced by $U$ meets $R$. Write $\mu=\mu_\Psi$ and $\Xi=\Xi(\Psi,R,j)$. For $t>0$ and $\varphi:\Omega_\Psi\to\R$, set
\[
 \mathcal D(\widehat h)=\E_\mu[\widehat h_\varnothing^2]+t\mathcal E_{\mathrm{lay}}(\widehat h,\widehat h),
 \qquad
 Q(\varphi)=\sup_{\substack{\widehat h=(\widehat h_U)_{U\in\mathcal U(\Psi,R,j)}\\ \mathcal D(\widehat h)>0}}
 \frac{\Cov_\mu(\varphi,\widehat h_\varnothing)^2}{\Xi^2\mathcal D(\widehat h)}.
\]
With the layers fixed, we vary all the functions $\widehat h_U:\mathcal X_U(\Psi)\to\R$, including $\widehat h_\varnothing$ on $\Omega_\Psi$. Each $\widehat h_U$ depends only on spins outside $U$. We restrict functions on the full cube to $\Omega_\Psi$.

\begin{lemma}[Properties of $Q$]\label{lem:q-properties}
For any such $\Psi,R,j$ and $t>0$, the following hold.
\begin{enumerate}[label=\textup{(\roman*)}]
\item\label{item:q-quadratic} $Q$ is a nonnegative quadratic form that vanishes on constants.
\item\label{item:q-variance} For every $\varphi$, we have $0\le Q(\varphi)\le \Xi^2Q(\varphi)\le\Var_\mu(\varphi)$.
\item\label{item:q-variational} The following variational identity holds for every $\varphi$.
\[
 \Xi^2Q(\varphi)=\sup_{\widehat h}\bigl\{2\E_\mu[\varphi\widehat h_\varnothing]-\mathcal D(\widehat h)\bigr\}-(\E_\mu[\varphi])^2.
\]
\end{enumerate}
\end{lemma}

We prove this lemma at the end of \pref{sec:small-supports}.

Apply part~\conditionref{item:q-quadratic} with $\Psi=\Phi_{i-1}$, $j=b$ and $t=k^bq^{-b}$. When we average $Q(g_i)$ over the independent literal signs, Fourier orthogonality cancels the cross terms. The same cancellation appears in the second moment calculations of Wei and Ermon~\cite[Lemma~4]{WE17} and Wang, Yin, Yu, and Zhang~\cite[Eq.~(A.3)]{WYYZ26}.

Let $\mathbf s=(s_u)_{u\in S}$ be the unique assignment to $S$ that violates $c_i$. Each \emph{falsifying sign} $s_u$ is the negative of the corresponding literal sign in \pref{sec:random-ksat}. Thus the $s_u$ are also independent and uniform.
Write $\chi_I(x)=\prod_{u\in I}x_u$ for the parity on $I$, with $\chi_\varnothing\equiv 1$. For each fixed assignment $\sigma$, the identity $\ind[\sigma_u=s_u]=(1+s_u\sigma_u)/2$ yields the Fourier expansion of $g_i(\sigma)$ in $\mathbf s$,
\begin{equation}\label{eq:clause-expansion}
 g_i(\sigma)=1-\prod_{u\in S}\ind[\sigma_u=s_u]
 =1-2^{-k}\prod_{u\in S}(1+s_u\sigma_u)
 =1-2^{-k}-2^{-k}\sum_{\varnothing\ne I\subseteq S}\chi_I(\mathbf s)\chi_I(\sigma).
\end{equation}

For $\varnothing\ne I\subseteq S$, the Fourier coefficient of $\chi_I(\mathbf s)$ is $\E_{\mathbf s}[g_i(\sigma)\chi_I(\mathbf s)]=-2^{-k}\chi_I(\sigma)$. Indeed, $\chi_I(\mathbf s)$ sums to zero over all $2^k$ sign choices, and $g_i(\sigma)$ removes only the term at $\mathbf s=\sigma_S$.

The constant term drops out of the covariance. Since $Q$ is quadratic, $Q(\sum_{\varnothing\ne I\subseteq S}a_I\chi_I)$ is a homogeneous quadratic polynomial in the $a_I$. Setting all other coefficients to zero shows that the coefficient of $a_I^2$ is $Q(\chi_I)$. For $a_I=\chi_I(\mathbf s)$, averaging over the signs cancels the cross terms. Indeed, each sign indexed by $I\cap J$ squares to one, so independence and symmetry yield
\[
 \E_{\mathbf s}[\chi_I(\mathbf s)\chi_J(\mathbf s)]
 =\E_{\mathbf s}\!\left[\prod_{u\in I\mathbin{\triangle}J}s_u\right]
 =\prod_{u\in I\mathbin{\triangle}J}\E_{s_u}[s_u]=\ind[I=J].
\]
Thus only the square terms remain, each with weight $(-2^{-k})^2=4^{-k}$.
\begin{equation}\label{eq:insertion-signs}
 \E_{\mathbf s}[Q(g_i)]
 =4^{-k}\E_{\mathbf s}\!\left[Q\left(\sum_{\varnothing\ne I\subseteq S}\chi_I(\mathbf s)\chi_I\right)\right]
 =4^{-k}\sum_{\varnothing\ne I\subseteq S}Q(\chi_I).
\end{equation}

For fixed $S$, only $\Phi_{i-1}$ remains random in \eqref{eq:insertion-signs}. To offset $q^{-b}$ in \pref{lem:projected-insertion}, we bound the conditional expectation of $Q(\chi_I)$ given that the prefix remains locally uniform on average after up to $b$ deletions.

Deleting variables can raise the clause density. For sufficiently large $k$ and fixed $\delta>0$, take $r,\Delta_0,2\kappa$ from \pref{thm:local-uniformity} with gap $\delta/2$ and choose $\gamma$ in \eqref{eq:gamma-small} small enough that $2\gamma\alpha_{\mathrm{rec}}(k)\le\delta$. Take $n$ sufficiently large in terms of $k,\delta$.
Let $\mathcal G_b(\Phi_{i-1})$ be the event that $\Phi_{i-1}-U$ is $\mathrm{e}^{-\kappa n}$-locally uniform on average (\pref{def:locally-uniform}) for every $|U|\le b$.

\begin{lemma}[Parities at a clause insertion]\label{lem:parity-induction}
Suppose $m/n$ satisfies \eqref{eq:sampling-range}. Fix an insertion $i$, a scale $b$ and $S=\vbl(c_i)$. For every fixed $R\supseteq S$ of size $2k^2b+b$ and every nonempty $I\subseteq S$, the quadratic form $Q$ in \eqref{eq:covariance-factorization} satisfies
\[
 \E_{\Phi_{i-1}}\bigl[Q(\chi_I)\mid\mathcal G_b(\Phi_{i-1})\bigr]\le (k^2 2^{-k})^b k^{-|I|}.
\]
\end{lemma}

We prove this lemma in \pref{sec:parity-induction}.

\begin{proof}[Proof of \pref{thm:functional}]
To apply \cref{lem:projected-insertion,lem:parity-induction} with the same $R$, start with $R=S=\vbl(c_i)$ and add the least-indexed remaining variables until $|R|=2k^2b+b$. This choice depends only on $S$ and $b$, and $2k^2b+b\le3k^2b<n$ by \eqref{eq:gamma-small}.

For each insertion, conditioning on $S$ and $\mathcal G_b(\Phi_{i-1})$ leaves the signs $\mathbf s$ of $c_i$ independent and uniform. Averaging over these signs by \eqref{eq:insertion-signs} and then over the prefix by \pref{lem:parity-induction}, we obtain
\begin{align*}
 \E_{\Phi_{i-1},\mathbf s}\bigl[\omega_{i,b}\mid S,\mathcal G_b(\Phi_{i-1})\bigr]
 &=2n^2 k^{50\,001b}q^{-b}4^{-k}\sum_{\varnothing\ne I\subseteq S}
 \E_{\Phi_{i-1}}\bigl[Q(\chi_I)\mid S,\mathcal G_b(\Phi_{i-1})\bigr]\\
 &\le 2n^2 k^{50\,001b}q^{-b}4^{-k}\sum_{\varnothing\ne I\subseteq S}
 (k^2 2^{-k})^b k^{-|I|}\\
 &\le 2n^2 k^{50\,005b}4^{-k}(2^k-1)\le n^2 k^{50\,005b}.
\end{align*}
Here $q^{-b}(k^2 2^{-k})^b=k^{4b}$, and each of the $2^k-1$ nonempty subsets $I\subseteq S$ contributes a factor $k^{-|I|}\le1$.

Let $\mathcal G$ be the event that $\mathcal G_b(\Phi_{i-1})$ holds for every $i,b$. Since $b\le\kappa n$, \pref{thm:local-uniformity} yields $\Pr[\mathcal G]=1-o_n(1)$. For events $A\subseteq B$ with $\Pr[A]\ge1/2$ and a function $X$ of $\Phi$ nonnegative on $B$, we have
\[
 \E_\Phi[X\mid B]\ge\Pr[A\mid B]\,\E_\Phi[X\mid A]\ge\tfrac12\E_\Phi[X\mid A].
\]
For $m\ge1$, apply Markov's inequality to the random formula $\Phi$ conditional on $\mathcal G$. We then take $A=\mathcal G$ and $B=\mathcal G_b(\Phi_{i-1})$ and use the bound on each coefficient averaged over $S$.
\[
 \Pr\!\left[\sum_{i=1}^m\omega_{i,b}>2n^2m k^{50\,006b}\,\middle|\,\mathcal G\right]
 \le\frac{\sum_{i=1}^m\E_\Phi[\omega_{i,b}\mid\mathcal G]}{2n^2m k^{50\,006b}}
 \le\frac{2\sum_{i=1}^m\E_\Phi[\omega_{i,b}\mid\mathcal G_b(\Phi_{i-1})]}{2n^2m k^{50\,006b}}
 \le k^{-b}.
\]
The probability that $\sum_i\omega_{i,b}>2n^2m k^{50\,006b}$ for some $b$ is at most $\Pr[\mathcal G^c]+\sum_{b\ge(\ln n)/k}k^{-b}=o_n(1)$.

With high probability the sum bound and \pref{lem:projected-insertion} hold at every scale. For each $\mathrm{e}^{-\gamma n}\le\eta\le1/n$, take $b=\lceil\log_2(1/\eta)/k\rceil$ as in \eqref{eq:scale} and set $\omega_i=\omega_{i,b}$. Since $2^{-kb}\le\eta$, the inequality of \pref{thm:functional} follows. For large $k$, $40\cdot 50\,006\log_2 k\le k$. By \eqref{eq:scale}, we conclude
\[
 \sum_{i=1}^m\omega_i
 \le 2n^2m k^{50\,006b}
 \le 2n^2m\,2^{kb/40}
 \le 2n^2m\,\eta^{-1/20}=m\Gamma.\qedhere
\]
\end{proof}

\end{manuscriptpart}

\begin{manuscriptpart}
\begin{proof}[Proof of \pref{lem:projected-insertion}]
Recall from \pref{sec:repair} that $\mathcal G_{\mathrm{rep}}$ is the intersection of $\mathcal G_{\mathrm{ex}}$ (the solution count and small-set excess bounds of \pref{lem:excess}) and the event that every $\Phi_i-F$ with $|F|\le\kappa n$ is $\mathrm{e}^{-\kappa n}$-locally uniform on average (\pref{thm:local-uniformity}). It holds with high probability and ensures that all prefixes are satisfiable.

We first bound the middle factor in \eqref{eq:covariance-factorization}. For each $i,b$, apply \pref{lem:layer-extension} to $\Phi_{i-1}$ with $R$ and to $\Phi_i$ with each fixed singleton $\{v\}$, $v\in[n]$. For fixed $b$, $R$ depends only on $\vbl(c_i)$ and is therefore independent of $\Phi_{i-1}$.
By a union bound over these applications, the total failure probability is at most $\Pr[\mathcal G_{\mathrm{rep}}^c]+mn(n+1)n^{-4}=o_n(1)$.

For $\Phi_{i-1}$, \pref{lem:layer-extension}\conditionref{item:ext-ratio} shows $\Xi\le k^{10^4b}$.
For $\Phi_i$, the union bound allows us to choose $v\in\vbl(c_i)$ after seeing $c_i$. Deleting $v$ removes $c_i$, so $\Omega_{i-1}\subseteq\mathcal X_{\{v\}}(\Phi_i)$. Applying part~\conditionref{item:ext-ratio} again, we obtain
\[
 \frac{Z(\Phi_{i-1})}{Z(\Phi_i)}
 \le\frac{|\mathcal X_{\{v\}}(\Phi_i)|}{Z(\Phi_i)}
 \le k^{10^4b}.
\]

\begingroup
Combining the two bounds and cancelling $Z(\Phi_{i-1})$, we have
\[
 \Xi\frac{Z(\Phi_{i-1})}{Z(\Phi_i)}
 =\underbrace{\max_U\frac{|\mathcal X_U(\Phi_{i-1})|}{Z(\Phi_{i-1})}}_{\Xi\,\le\,k^{10^4b}}
 \underbrace{\frac{Z(\Phi_{i-1})}{Z(\Phi_i)}}_{\le\,k^{10^4b}}
 =\max_U\frac{|\mathcal X_U(\Phi_{i-1})|}{Z(\Phi_i)}
 \le k^{2\cdot10^4b}.
\]

We next bound $\mathcal D(\widehat f)$, the last factor in \eqref{eq:covariance-factorization}. For nonconstant $f$, subtract $\min f$ from $f$. This preserves the difference of means, $\mathcal E_{i-1}(f,f)$ and $\osc(f)$.

Since $0\le f\le\osc(f)$ and $k^bq^{-b}2^{-kb}=k^{3b}\ge1$, the extension from \pref{lem:layer-extension}\conditionref{item:ext-energy} for $\Phi_{i-1}$ satisfies
\begin{align*}
 \mathcal D(\widehat f)
 &= \E_{\mu_{i-1}}[f^2]+k^bq^{-b}\mathcal E_{\mathrm{lay}}(\widehat f,\widehat f)\\
 &\le \osc(f)^2
 +k^bq^{-b}\bigl(2n^2k^{10^4b}\mathcal E_{i-1}(f,f)+2^{-kb}\,\osc(f)^2\bigr)\\
 &\le k^bq^{-b}\bigl(2n^2k^{10^4b}\mathcal E_{i-1}(f,f)+2^{1-kb}\,\osc(f)^2\bigr).
\end{align*}

Substituting both bounds into \eqref{eq:covariance-factorization}, we obtain
\begin{align}
 \bigl(\E_{\mu_{i-1}}[f]-\E_{\mu_i}[f]\bigr)^2
 &\le Q(g_i)\,\underbrace{\left(\max_U\frac{|\mathcal X_U(\Phi_{i-1})|}{Z(\Phi_i)}\right)^2}_{\le\, k^{4\cdot10^4b}}\mathcal D(\widehat f)\notag\displaybreak[0]\\
 &\le k^{40\,001b}q^{-b}Q(g_i)\bigl(2n^2k^{10^4b}\mathcal E_{i-1}(f,f)+2^{1-kb}\,\osc(f)^2\bigr)\label{eq:insertion-coefficient}\\*
 &\le \underbrace{2n^2k^{50\,001b}q^{-b}Q(g_i)}_{\omega_{i,b}}
 \bigl(\mathcal E_{i-1}(f,f)+2^{-kb}\,\osc(f)^2\bigr).\notag\qedhere
\end{align}
\endgroup
\end{proof}
\end{manuscriptpart}

\begin{manuscriptpart}
\subsection{Parity bounds by induction on the deletion budget}\label{sec:parity-induction}

We fix the scale $b$ and prove \pref{lem:parity-induction} by induction on the remaining deletion budget $j$ from $0$ to $b$. Each deletion removes one variable and its incident clauses. Expanding these clauses can introduce spins outside $S$, so we allow larger supports.

For $0\le j\le b$, let $\Psi$ consist of $0\le m'\le m$ independent uniform $k$-clauses on a set $V$ of $N=n-b+j$ variables. Let $\mathcal G_j(\Psi)$ be the event that $\Psi-U$ is $\mathrm{e}^{-\kappa n}$-locally uniform on average for every $U\subseteq V$ with $|U|\le j$.

\begingroup
Write $Q_{\Psi,R,j}$ for $Q$ in \pref{lem:q-properties} with layers indexed by $\mathcal U(\Psi,R,j)$ and $t=k^bq^{-j}$. At $j=0$ only $U=\varnothing$ remains. At $j=b$ and $\Psi=\Phi_{i-1}$ we recover $Q$ in \eqref{eq:covariance-factorization}.
\endgroup

\Needspace{6\baselineskip}
\hypertarget{parity-induction-bound}{}We claim that for all fixed $I\subseteq R\subseteq V$ with $|I|\le2k^2b$ and $|R|\ge2k^2b+j$,
\[
 \E_\Psi\bigl[Q_{\Psi,R,j}(\chi_I)\mid\mathcal G_j(\Psi)\bigr]
 \le (k^2 2^{-k})^j k^{-|I|}+
 \begin{cases}
  0 & |I|\le3j,\\
  q^{j+1} & |I|>3j.
 \end{cases}
\]
At $j=b$ and $m'=i-1$, $\Phi_{i-1}$ has the distribution of $\Psi$ independently of $S$. The first case proves \pref{lem:parity-induction} since $|I|\le k\le3b$ for $I\subseteq S$ and $n$ large enough that $(\ln n)/k\ge k$.

The induction bound fixes $I,R$ and averages over formulas. For a fixed formula, local uniformity on average bounds the mean squared local bias over variables for each typical solution. Permutation symmetry connects these two averages.

First, it suffices to retain $2k^2b+j$ seeds including $I$. Restricting an extension with nonzero base function to the retained layers preserves the covariance and the positive second moment, while $\Xi$ and $\mathcal D$ can only decrease. Thus removing seeds can only increase $Q$.

Fix $\varnothing\ne I_0\subseteq R_0\subseteq V$ with $|I_0|\le2k^2b$ and $|R_0|=2k^2b+j$. Independently of $\Psi$, draw a uniform $|R_0|$-subset $R$ of $V$, then a uniform $v\in R$. Choose $I$ uniformly among the $|I_0|$-subsets of $R$ containing $v$ and set $I_-=I\setminus\{v\}$.
Every such pair $(I,R)$ is a permutation of $(I_0,R_0)$. Relabeling the variables preserves the distribution of $\Psi$ and the event $\mathcal G_j(\Psi)$. Relabeling $\Psi,R,I$ together also preserves $Q_{\Psi,R,j}(\chi_I)$. Thus the conditional expectation depends only on the two set sizes, and
\[
\begin{aligned}
 \E_\Psi\bigl[Q_{\Psi,R_0,j}(\chi_{I_0})\mid\mathcal G_j(\Psi)\bigr]
 &=\E_{\Psi,R,v,I_-}\bigl[Q_{\Psi,R,j}(\chi_I)\mid\mathcal G_j(\Psi)\bigr]\\
 &=\E_\Psi\!\left[\E_{R,v,I_-}\bigl[Q_{\Psi,R,j}(\chi_I)\bigr]\;\middle|\;\mathcal G_j(\Psi)\right].
\end{aligned}
\]
In the inner expectation, $\Psi$ and $j$ are fixed. Each draw of $R$ determines the layers of $Q_{\Psi,R,j}$, and $v,I_-$ determine $I$.

Taking $U=\varnothing$ in $\mathcal G_j(\Psi)$ ensures that $\Psi$ is locally uniform on average. We bound the inner expectation by resampling the interiors around separated variables. Write $Q=Q_{\Psi,R,j}$ and recall $\xi_k=k2^{-k/2}$.

\begin{lemma}[Parity bounds by local resampling]\label{lem:local-averaging}
For every support size $1\le |I|\le2k^2b$,
\[
 \E_{\Psi,R,v,I_-}\bigl[Q(\chi_I)\mid\mathcal G_j(\Psi)\bigr]\le (4\xi_k)^{|I|}+q^{j+1}.
\]
\end{lemma}

We prove this lemma in \pref{sec:local-averaging}.

For $|I|>3j$, this suffices for the induction bound. After factoring out $k^{-|I|}$, each group of three factors of $4k\xi_k$ contributes at most $k^22^{-k}$. For $|I|=1$, however, $4\xi_k$ is independent of $j$ while the induction bound decreases with $j$.

For $1\le |I|\le3j$, we use the cavity method~\cite{MPZ02,MZ02,MMZ06,KMRTSZ07,CMR22}.
As in the analysis of pinned marginals by Wang, Yin, Yu, and Zhang~\cite[proof of Lemma~6.9]{WYYZ26}, we remove $v\in I$ and its incident clauses.
Write $\Psi'=\Psi-\{v\}$ for the cavity formula and let $\partial v$ be the other variables in the removed clauses.
To compare $Q$ before and after deletion, we must track how summing over the spin at $v$ changes both the parity and the second moment of the test function.

For an assignment $\sigma$ outside $v$, count the spins at $v$ that satisfy all deleted clauses. Let $W(\sigma)$ be half their number and $W_v(\sigma)$ half their sum. Each $\sigma\in\Omega_{\Psi'}$ thus has $2W(\sigma)$ extensions to a solution of $\Psi$. Summing $\chi_I$ over those extensions yields $2\chi_{I_-}(\sigma)W_v(\sigma)$.

After deleting $v$, a further deletion of $U$ corresponds to deleting $U\cup\{v\}$ in $\Psi$. Thus $|U|+1\le j$, leaving a budget of $j-1$.

Set $R'=(R\setminus\{v\})\cup\partial v$ and $Q'=Q_{\Psi',R',j-1}$. The scale $b$ stays fixed, so the coefficient of $\mathcal E_{\mathrm{lay}}$ changes from $k^bq^{-j}$ to $k^bq^{1-j}$. Since $|R'|\ge2k^2b+j-1$, the reduced formula has enough seeds for the induction at $j-1$.

\begin{lemma}[Single-variable deletion]\label{lem:single-deletion}
For $1\le |I|\le3j$,
\[
 \E_{\Psi,R,v,I_-}\bigl[Q(\chi_I)\mid\mathcal G_j(\Psi)\bigr]
 \le 2\E_{\Psi,R,v,I_-}\bigl[Q'(\chi_{I_-}W_v)+k^{-|I_-|}Q'(W)\mid\mathcal G_j(\Psi)\bigr]+2q^j.
\]
\end{lemma}

We prove this lemma in \pref{sec:single-deletion}.

We expand $\chi_{I_-}W_v$ and $W$ in the Fourier basis of the deleted clauses' literal signs. Averaging over these signs leaves $Q'$ evaluated on spin parities, so we can apply induction on $\Psi'$.

\begin{lemma}[Averaging over the deleted clauses]\label{lem:parity-contraction}
Assume the \hyperlink{parity-induction-bound}{induction bound} at $j-1$ for all admissible $m',I,R$. For $1\le |I|\le3j$,
\[
 \E_{\Psi,R,v,I_-}\bigl[Q'(\chi_{I_-}W_v)+k^{-|I_-|}Q'(W)\mid\mathcal G_j(\Psi)\bigr]
 \le 32\cdot2^{-k}(k^22^{-k})^{j-1}k^{-|I_-|}+\tfrac52 q^j.
\]
\end{lemma}

We prove this lemma in \pref{sec:sign-average}.

\begin{proof}[Proof of \pref{lem:parity-induction}]
For $I=\varnothing$, $\chi_I\equiv1$ and $Q(1)=0$ by \pref{lem:q-properties}\conditionref{item:q-quadratic}. Now let $I\ne\varnothing$. For $j\ge1$, assume the \hyperlink{parity-induction-bound}{induction bound} at $j-1$ for every admissible choice of $m',I,R$.

By the symmetry argument before \pref{lem:local-averaging}, it suffices to bound the joint expectation over $\Psi,R,v,I_-$ conditional on $\mathcal G_j(\Psi)$.

For $|I|>3j$, including the base case $j=0$, \pref{lem:local-averaging} and $(4k\xi_k)^3\le k^22^{-k}\le1$ yield
\begin{align*}
 \E_{\Psi,R,v,I_-}\bigl[Q(\chi_I)\mid\mathcal G_j(\Psi)\bigr]
 &\le (4\xi_k)^{|I|}+q^{j+1}
 \le (4k\xi_k)^{3j}k^{-|I|}+q^{j+1}\\
 &\le(k^22^{-k})^j k^{-|I|}+q^{j+1}.
\end{align*}

For $1\le |I|\le3j$, we delete $v$ by \pref{lem:single-deletion} and apply \pref{lem:parity-contraction} to the resulting expectation.
\begin{align}
 \E_{\Psi,R,v,I_-}\bigl[Q(\chi_I)\mid\mathcal G_j(\Psi)\bigr]
 &\le 2\E_{\Psi,R,v,I_-}\bigl[Q'(\chi_{I_-}W_v)+k^{-|I_-|}Q'(W)\mid\mathcal G_j(\Psi)\bigr]+2q^j\notag\displaybreak[0]\\
 &\le 2\left(32\cdot2^{-k}(k^22^{-k})^{j-1}k^{-|I_-|}+\tfrac52 q^j\right)+2q^j\label{eq:parity-reduction}\\*
 &= \frac{64}{k}(k^22^{-k})^jk^{-|I|}+7q^j
 \le \frac{71}{k}(k^22^{-k})^jk^{-|I|}\le (k^22^{-k})^jk^{-|I|}.\notag
\end{align}
Here $|I_-|=|I|-1$ and $(k^22^{-k})^jk^{-|I|}=k^{4j-|I|}q^j\ge k^jq^j\ge kq^j$ since $|I|\le3j$ and $j\ge1$.
\end{proof}

\subsection{Local resampling and decay with support size}\label{sec:local-averaging}

We prove \pref{lem:local-averaging} by resampling disjoint tree interiors and bounding the resulting product of squared biases. Fix a formula $\Psi$ on $V$ that is $\mathrm e^{-\kappa n}$-locally uniform on average and has at most $k$ distinct variables per clause. Draw $w_1,\ldots,w_{2k^2b+j}$ uniformly without replacement from $V$. Let $R$ consist of all entries and $I$ of the first $|I|$, with $|I|$ fixed in advance. Set $v=w_1$ and $I_-=I\setminus\{v\}$.

By \cref{def:locally-tree-like,def:separated}, a seed $w\in R$ is separated if its factor-graph ball $B_{\Psi,r}(w)$ is a tree, every variable within distance $2r$ of $w$ occurs in at most $\Delta_0$ clauses, and $\operatorname{dist}_\Psi(w,u)>2r$ for every other $u\in R$. Thus if $\operatorname{dist}_\Psi(w_1,w_2)=2r$, neither seed is separated.

Fix the sequence. Let $D_{\mathrm{sep}}$ be all variables at distance $<r$ from a separated seed. Draw $X\sim\mu_\Psi$. Given $X=x$, keep all spins outside $D_{\mathrm{sep}}$, including the boundary, and draw a uniform completion $Y$,
\[
 Y_{V\setminus D_{\mathrm{sep}}}=x_{V\setminus D_{\mathrm{sep}}},\qquad
 Y_{D_{\mathrm{sep}}}\sim\operatorname{Unif}\bigl\{\sigma_{D_{\mathrm{sep}}}:\sigma\in\Omega_\Psi,\,
 \sigma_{V\setminus D_{\mathrm{sep}}}=x_{V\setminus D_{\mathrm{sep}}}\bigr\}.
\]
Given the exterior, the interiors are independent (\pref{lem:interiors}), and $X,Y$ are independent uniform completions. For $f:\Omega_\Psi\to\R$, set $(\mathsf L f)(x)=\E_Y[f(Y)\mid X=x]$. By symmetry, with $\mu=\mu_\Psi$,
\[
 \E_\mu[\chi_I\,\mathsf L f]=\E_{X,Y}[\chi_I(X)f(Y)]
 =\E_{X,Y}[\chi_I(Y)f(X)]=\E_\mu[(\mathsf L\chi_I)f].
\]

We copy at most $|R|$ blocks from $Y$ to $X$, one interior per separated seed. Each intermediate assignment has distribution $\mu$ by \pref{lem:interiors}\conditionref{item:interiors-independent}, verifying \conditionref{item:block-path} and \conditionref{item:block-mass} of \pref{lem:block-bound} with $\nu_{\max}=1/Z(\Psi)$. Each interior with its incident clauses is a tree, and we take $d=n_0$ by \pref{lem:ball-size}. For any extension $\widehat f$ with $f=\widehat f_\varnothing$, \eqref{eq:block-bound} and the base layer in \eqref{eq:weighted-energy} yield
\begin{equation}\label{eq:local-averaging}
 \E_\mu[(f-\mathsf Lf)^2]
 =\tfrac12\E_{X,Y}[(f(X)-f(Y))^2]
 \le\tfrac12|R|n_0 2^{n_0}\mathcal E_{\mathrm{lay}}(\widehat f,\widehat f)
 \le q^2 k^b\,\mathcal E_{\mathrm{lay}}(\widehat f,\widehat f).
\end{equation}
Here $|R|n_0 2^{n_0}\le3k^2bn_0 2^{n_0}\le q^2 k^b$ for large $n$, since $b\ge(\ln n)/k$ and $n_0$ depends only on $k$ and $\delta$.

We split $f$ into its fluctuation $f-\mathsf Lf$ and its conditional mean $\mathsf Lf$, as in the variance mixing argument of Martinelli, Sinclair, and Weitz~\cite{MSW04}. By exchangeability we can move $\mathsf L$ from $f$ to $\chi_I$ in the second term. For any $\psi:\Omega_\Psi\to\R$, Cauchy--Schwarz, $|\chi_I|=1$ and \eqref{eq:local-averaging} yield
\begin{align}
 \bigl|\E_\mu[(\chi_I-\psi)f]\bigr|
 &=\bigl|\E_\mu[\chi_I(f-\mathsf L f)]+\E_\mu[(\mathsf L\chi_I-\psi)f]\bigr|\notag\\*
 &\le\sqrt{q^2 k^b\mathcal E_{\mathrm{lay}}(\widehat f,\widehat f)}
 +\sqrt{\E_\mu[(\mathsf L\chi_I-\psi)^2]}\,\sqrt{\E_\mu[f^2]}\label{eq:parity-pairing}\\
 &\le\sqrt{\vphantom{\mathcal E_{\mathrm{lay}}(\widehat f)}q^{j+2}+\E_\mu[(\mathsf L\chi_I-\psi)^2]}\,
 \underbrace{\sqrt{\E_\mu[f^2]+k^bq^{-j}\mathcal E_{\mathrm{lay}}(\widehat f,\widehat f)}}_{\sqrt{\mathcal D(\widehat f)}}.\notag
\end{align}
The last step uses $q^2 k^b=q^{j+2}(k^bq^{-j})$ and Cauchy--Schwarz.

By \pref{lem:interiors}, each separated $w\in I$ contributes its conditional mean $\pm\beta_{\Psi,w}$ to $\mathsf L\chi_I$. The others lie outside $D_{\mathrm{sep}}$ and contribute $\pm1$. Set $\widehat\beta_w=\beta_{\Psi,w}$ for the former and $\widehat\beta_w=1$ for the latter. Thus
\begin{equation}\label{eq:conditional-parity}
 (\mathsf L\chi_I)^2=\prod_{w\in I}\widehat\beta_w^2.
\end{equation}

By \eqref{eq:gamma-small}, $|R|\le3k^2b$ and $N\ge n/2$ yield $n_0|R|\le2^{-k}N$. Given the other entries, $w_t$ is uniform over at least $N/2$ choices. As $2n_0|R|\le\xi_k^2 N$, \pref{lem:bias-product} with $\theta=\xi_k$ yields, for $\mathrm{Bias}_\Psi(\sigma)\le\xi_k N$,
\begin{equation}\label{eq:seed-bias-product}
 \E_{w_1,\ldots,w_{|R|}}\left[\prod_{t\in J}\widehat\beta_{w_t}(\sigma)^2\right]\le(4\xi_k)^{|J|}
 \qquad (J\subseteq[|R|]).
\end{equation}
The rest have $\mu$-mass $\le\mathrm e^{-\kappa n}\le q^{b+2}$ by \pref{def:locally-uniform} and $\kappa n\ge10k\Delta_k b\ge(b+2)\ln(1/q)$ from \eqref{eq:gamma-small}.

\begin{proof}[Proof of \pref{lem:local-averaging}]
Fix $\Psi,R,v,I_-$. Set $\psi=\E_\mu[\chi_I]$. Since $Y\sim\mu$, $\E_\mu[\mathsf L\chi_I]=\psi$. For each extension $\widehat f$ with $f=\widehat f_\varnothing$ and $\mathcal D(\widehat f)>0$, square \eqref{eq:parity-pairing} and divide both sides by $\mathcal D(\widehat f)$.
\begin{align*}
 \Cov_\mu(\chi_I,f)^2
 &=\bigl|\E_\mu[(\chi_I-\psi)f]\bigr|^2
 \le\bigl(q^{j+2}+\E_\mu[(\mathsf L\chi_I-\psi)^2]\bigr)\mathcal D(\widehat f),\\*
 \frac{\Cov_\mu(\chi_I,f)^2}{\mathcal D(\widehat f)}
 &\le q^{j+2}+\E_\mu[(\mathsf L\chi_I-\psi)^2]
 =q^{j+2}+\Var_\mu(\mathsf L\chi_I).
\end{align*}
The bound is independent of $\widehat f$. Taking the supremum and using $\Xi\ge1$ and \eqref{eq:conditional-parity}, we obtain
\begin{align*}
 Q(\chi_I)&\le\Xi^2Q(\chi_I)
 =\sup_{\widehat f:\,\mathcal D(\widehat f)>0}
 \frac{\Cov_\mu(\chi_I,\widehat f_\varnothing)^2}{\mathcal D(\widehat f)}
 \le q^{j+2}+\Var_\mu(\mathsf L\chi_I)\\*
 &\le q^{j+2}+\E_\mu[(\mathsf L\chi_I)^2]
 =q^{j+2}+\E_\mu\left[\prod_{w\in I}\widehat\beta_w^2\right].
\end{align*}
Now average over the positions, independently of $\sigma\sim\mu$. After interchanging the averages, we apply \eqref{eq:seed-bias-product} with $J=[|I|]$ when $\mathrm{Bias}_\Psi(\sigma)\le\xi_k N$ and bound the product by one otherwise.
\begin{align*}
 \E_{R,v,I_-}[Q(\chi_I)]
 &\le q^{j+2}+\E_{w_1,\ldots,w_{|R|}}\!\left[\E_{\sigma\sim\mu}\!\left[\prod_{t=1}^{|I|}\widehat\beta_{w_t}(\sigma)^2\right]\right]\displaybreak[0]\\
 &=q^{j+2}+\E_{\sigma\sim\mu}\!\left[\E_{w_1,\ldots,w_{|R|}}\!\left[\prod_{t=1}^{|I|}\widehat\beta_{w_t}(\sigma)^2\right]\right]\displaybreak[0]\\
 &\le q^{j+2}+(4\xi_k)^{|I|}+\Pr_{\sigma\sim\mu}[\mathrm{Bias}_\Psi(\sigma)>\xi_k N]\\*
 &\le (4\xi_k)^{|I|}+q^{j+2}+\mathrm{e}^{-\kappa n}
 \le (4\xi_k)^{|I|}+q^{j+1}.
\end{align*}
Here $\mathrm{e}^{-\kappa n}\le q^{b+2}\le q^{j+2}$ and $2q\le1$. Averaging over $\Psi$ given $\mathcal G_j(\Psi)$ proves \pref{lem:local-averaging}.
\end{proof}

\subsection{Handling small supports via the cavity method}\label{sec:small-supports}

For $1\le |I|\le3j$, the term $(4\xi_k)^{|I|}$ in \pref{lem:local-averaging} can exceed the \hyperlink{parity-induction-bound}{induction bound} $(k^22^{-k})^j k^{-|I|}$. We delete $v\in I$ (\pref{lem:single-deletion}) and average over its incident clauses (\pref{lem:parity-contraction}).

\subsubsection{Comparing the variational problems before and after deletion}\label{sec:single-deletion}

The test $f=\widehat f_\varnothing$ in \pref{lem:q-properties}\conditionref{item:q-variational} with $\varphi=\chi_I$ and $t=k^bq^{-j}$ may depend on the spin at $v$. Vertical edges control the cost of replacing $f$ by $h=\widehat f_{\{v\}}$, which ignores this spin. Write $\mu=\mu_\Psi$ and use primes for $(\Psi',R',j-1)$ with $\Psi'=\Psi-\{v\}$ and $R'=(R\setminus\{v\})\cup\partial v$.

To compare second moments, count the $2W(\sigma)$ extensions of each $\sigma\in\Omega_{\Psi'}$. This yields
\begin{equation}\label{eq:second-moment-shift}
 \E_\mu[h^2]-\E_{\mu'}[h^2]
 =\frac{\E_{\mu'}[Wh^2]}{\E_{\mu'}[W]}-\E_{\mu'}[h^2]
 =\frac{\Cov_{\mu'}(W,h^2)}{\E_{\mu'}[W]}.
\end{equation}
When $W(\sigma)=0$, only $\E_{\mu'}[h^2]$ counts $h(\sigma)^2$. For fixed $R,v$, neither $W$ nor $\mu'$ depends on $I_-$. We can therefore average $h^2$ over $I_-$ before applying the definition of $Q'(W)$. For test values $x,y$ at the endpoints of an edge, Cauchy--Schwarz applied to $x^2-y^2=(x+y)(x-y)$ yields
\begin{equation}\label{eq:average-squares}
 \bigl(\E_{I_-}[x^2-y^2]\bigr)^2
 \le \E_{I_-}[(x+y)^2]\,\E_{I_-}[(x-y)^2]
 \le 2\E_{I_-}[x^2+y^2]\,\E_{I_-}[(x-y)^2].
\end{equation}
If both second moments are at most $k^{-|I_-|}$, this is at most $4k^{-|I_-|}\E_{I_-}[(x-y)^2]$. To obtain such tests near the supremum in \pref{lem:q-properties}\conditionref{item:q-variational}, we take $\psi$ in \eqref{eq:parity-pairing} to be a truncation of $\mathsf L\chi_I$.

\Needspace{10\baselineskip}
\begin{lemma}[Tests for small supports]\label{lem:averaging-test}
Fix a formula $\Psi$ on $V$ that is $\mathrm e^{-\kappa n}$-locally uniform on average and has at most $k$ distinct variables per clause, and draw $R,v,I_-$ as in \pref{sec:parity-induction} with $1\le |I|\le3j$. One can assign to each $(R,v,I_-)$ an extension $\widehat f$ for $(\Psi,R,j)$ such that for every fixed $R,v$, every layer index $U$ and every $\sigma\in\mathcal X_U(\Psi)$,
\[
 |\widehat f_U(\sigma)|\le1\quad\text{for every }I_-,
 \qquad \E_{I_-}[\widehat f_U(\sigma)^2]\le k^{-|I_-|}.
\]
Moreover, the same families satisfy
\[
 \E_{R,v,I_-}\!\left[Q(\chi_I)-\frac{2\E_\mu[\chi_I\widehat f_\varnothing]-\mathcal D(\widehat f)-(\E_\mu[\chi_I])^2}{\Xi^2}\right]
 \le 3q^{j+2}.
\]
\end{lemma}

We prove this lemma at the end of \pref{sec:single-deletion}.

To express the linear term under $\mu'$, we count extensions. For a satisfiable formula $\Psi$ and $F\subseteq V$, write $\Psi'=\Psi-F$ and $\mu'=\mu_{\Psi'}$. For each assignment $\sigma$ outside $F$ and function $h$ on the full cube, set
\[
 W_h(\sigma)=2^{-|F|}\sum_{\tau\in\{-1,+1\}^F}h(\tau,\sigma)
 \prod_{c\in\Psi:\,\vbl(c)\cap F\ne\varnothing}\ind[(\tau,\sigma)\models c],
 \qquad W=W_1.
\]
Each $\sigma\in\Omega_{\Psi'}$ has $2^{|F|}W(\sigma)$ extensions to $\Omega_\Psi$, contributing $2^{|F|}W_h(\sigma)$ to the sum of $h$. Thus
\begin{equation}\label{eq:deletion-identities}
 Z(\Psi)=2^{|F|}Z(\Psi')\E_{\mu'}[W],\qquad
 \E_\mu[h]=\frac{\E_{\mu'}[W_h]}{\E_{\mu'}[W]}.
\end{equation}
For $F=\{v\}$ and $h$ independent of the spin at $v$, we have $W_h=hW$ and $W_{\chi_Ih}=\chi_{I_-}W_vh$.

We next compare the largest layer ratios $\Xi'$ and $\Xi$. For any satisfiable $\Psi$, $v\in R$ and $j\ge1$, take a layer index $U$ of $(\Psi',R',j-1)$.
Then $U\cup\{v\}$ is a layer index of $(\Psi,R,j)$. Indeed, every vertex of $\partial v$ is adjacent to $v$, so a component avoiding $v$ contains no vertex of $\partial v$. It is therefore a component of $U$ in $\Psi'$ and meets $R\setminus\{v\}$. The clauses of $\Psi$ avoiding $U\cup\{v\}$ are precisely those of $\Psi'$ avoiding $U$, so $\mathcal X_{U\cup\{v\}}(\Psi)=\{-1,+1\}^{\{v\}}\times\mathcal X_U(\Psi')$. By \eqref{eq:deletion-identities},
\[
 \frac{|\mathcal X_U(\Psi')|}{Z(\Psi')}
 =\frac{\frac{1}{2}|\mathcal X_{U\cup\{v\}}(\Psi)|}{\frac{1}{2\E_{\mu'}[W]}Z(\Psi)}
 =\E_{\mu'}[W]\,\frac{|\mathcal X_{U\cup\{v\}}(\Psi)|}{Z(\Psi)}
 \le\E_{\mu'}[W]\,\Xi,
\]
and maximizing over $U$ proves
\begin{equation}\label{eq:deletion-layer}
 \Xi'=\Xi(\Psi',R',j-1)=\max_{U\in\mathcal U(\Psi',R',j-1)}
 \frac{|\mathcal X_U(\Psi')|}{Z(\Psi')}\le\E_{\mu'}[W]\,\Xi.
\end{equation}

\begin{proof}[Proof of \pref{lem:single-deletion}]
Fix $\Psi$ as in \pref{lem:averaging-test} and fix $R,v$. For each $I_-$ take $\widehat f$ from that lemma and restrict it to the layers containing $v$.
Let $f=\widehat f_\varnothing$ and set
\[
 \widehat h_U(\sigma)=\widehat f_{U\cup\{v\}}(\tau,\sigma)
 \qquad(\sigma\in\mathcal X_U(\Psi')),
\]
with $h=\widehat h_\varnothing$. The layer correspondence above shows that $\widehat h$ is an extension on the reduced formula, since $\widehat f_{U\cup\{v\}}$ ignores the spin $\tau$ at $v$ and all spins in $U$.

Each reduced edge has two copies, one for each spin at $v$. By \eqref{eq:deletion-identities}, the ratio of their combined weight to the reduced weight is $2qZ(\Psi')/Z(\Psi)=q/\E_{\mu'}[W]$.
These copies are disjoint from the vertical edges from $\varnothing$ to $\{v\}$, which contribute $q\,\E_\mu[(f-h)^2]$ to the form in \eqref{eq:weighted-energy}, viewing $h$ as a function that ignores the spin at $v$.
Since $q(k^bq^{-j})=k^bq^{1-j}$ and $0<\E_{\mu'}[W]\le1$, we have
\begin{align*}
 k^bq^{-j}\mathcal{E}_{\mathrm{lay}}(\widehat f,\widehat f)
 &\ge k^bq^{1-j}\left(\frac{\mathcal E'_{\mathrm{lay}}(\widehat h,\widehat h)}{\E_{\mu'}[W]}+\E_\mu[(f-h)^2]\right)\\
 &\ge k^bq^{1-j}\bigl(\mathcal{E}'_{\mathrm{lay}}(\widehat h,\widehat h)+\E_\mu[(f-h)^2]\bigr).
\end{align*}
Expanding in $f-h$ and completing the square, we obtain
\begin{align*}
 2\chi_I f-f^2-k^bq^{1-j}(f-h)^2
 &=2\chi_I h-h^2+2(\chi_I-h)(f-h)-(1+k^bq^{1-j})(f-h)^2\\
 &\le 2\chi_I h-h^2+\frac{(\chi_I-h)^2}{1+k^bq^{1-j}}
 \le 2\chi_I h-h^2+4k^{-b}q^{j-1},
\end{align*}
since $|\chi_I|=1$ and $|h|\le1$ by \pref{lem:averaging-test}.

We express $2\E_\mu[\chi_Ih]-\E_\mu[h^2]$ under $\mu'$. Apply \eqref{eq:deletion-identities} to $\chi_Ih$ and $\chi_I$, and use \eqref{eq:second-moment-shift} for the second moment.
\begin{align*}
 \E_\mu[\chi_Ih]
 &=\frac{\E_{\mu'}[\chi_{I_-}W_vh]}{\E_{\mu'}[W]}
 =\frac{\Cov_{\mu'}(\chi_{I_-}W_v,h)}{\E_{\mu'}[W]}+\E_\mu[\chi_I]\E_{\mu'}[h],\\
 \E_\mu[h^2]
 &=\frac{\E_{\mu'}[Wh^2]}{\E_{\mu'}[W]}
 =\frac{\Cov_{\mu'}(W,h^2)}{\E_{\mu'}[W]}+\E_{\mu'}[h^2].
\end{align*}
Subtracting $\E_{\mu'}[h]$ leaves all edge differences unchanged, so $\mathcal D'(\widehat h-\E_{\mu'}[h])=\Var_{\mu'}(h)+k^bq^{1-j}\,\mathcal E'_{\mathrm{lay}}(\widehat h,\widehat h)$. Completing the square shows
\begin{align}
 2\E_\mu[\chi_If]-\mathcal D(\widehat f)-(\E_\mu[\chi_I])^2
 &\le 2\E_\mu[\chi_Ih]-\E_\mu[h^2]-k^bq^{1-j}\,\mathcal{E}'_{\mathrm{lay}}(\widehat h,\widehat h)-(\E_\mu[\chi_I])^2+4k^{-b}q^{j-1}\notag\displaybreak[0]\\
 &=\frac{2\Cov_{\mu'}(\chi_{I_-} W_v,h)-\Cov_{\mu'}(W,h^2)}{\E_{\mu'}[W]}\label{eq:reduced-test}\\*
 &\quad-\mathcal D'(\widehat h-\E_{\mu'}[h])-(\E_\mu[\chi_I]-\E_{\mu'}[h])^2+4k^{-b}q^{j-1}.\notag
\end{align}

We use half of $\mathcal D'(\widehat h-\E_{\mu'}[h])$ for each covariance in \eqref{eq:reduced-test}. For the first, subtracting $\E_{\mu'}[h]$ from $h$ leaves the covariance unchanged. By the definition of $Q'$, $\Xi'/\E_{\mu'}[W]\le \Xi$ from \eqref{eq:deletion-layer}, and $2ab\le 2a^2+b^2/2$,
\[
 \frac{2\Cov_{\mu'}(\chi_{I_-}W_v,h)}{\E_{\mu'}[W]}
 \le 2\Xi\sqrt{Q'(\chi_{I_-}W_v)\mathcal D'(\widehat h-\E_{\mu'}[h])}
 \le 2\Xi^2Q'(\chi_{I_-}W_v)+\tfrac12\mathcal D'(\widehat h-\E_{\mu'}[h]).
\]

For the second covariance, take the expectation over $I_-$ with $R,v$ fixed.
Each entry of $\widehat h$ has second moment over $I_-$ at most $k^{-|I_-|}$ by \pref{lem:averaging-test}, and hence $\E_{I_-}[(\E_{\mu'}[h])^2]\le\E_{\mu'}[\E_{I_-}[h^2]]\le k^{-|I_-|}$ by Jensen's inequality.
Apply \eqref{eq:average-squares} to $h,\E_{\mu'}[h]$ at each base assignment and to the endpoints of each horizontal and vertical edge. Summing with the weights of $\mathcal D'$ shows
\[
 \mathcal D'\bigl(\E_{I_-}[\widehat h^2-(\E_{\mu'}[h])^2]\bigr)
 \le 4k^{-|I_-|}\E_{I_-}\bigl[\mathcal D'(\widehat h-\E_{\mu'}[h])\bigr].
\]
Since $\E_{I_-}[(\E_{\mu'}[h])^2]$ is constant on $\Omega_{\Psi'}$, we obtain
\begin{align*}
 \frac{\bigl|\E_{I_-}[\Cov_{\mu'}(W,h^2)]\bigr|}{\E_{\mu'}[W]}
 &=\frac{\bigl|\Cov_{\mu'}(W,\E_{I_-}[h^2-(\E_{\mu'}[h])^2])\bigr|}{\E_{\mu'}[W]}
 \le \Xi\sqrt{Q'(W)\mathcal D'\bigl(\E_{I_-}[\widehat h^2-(\E_{\mu'}[h])^2]\bigr)}\\
 &\le 2\Xi\sqrt{k^{-|I_-|}Q'(W)\E_{I_-}[\mathcal D'(\widehat h-\E_{\mu'}[h])]}\\
 &\le 2\Xi^2 k^{-|I_-|}Q'(W)+\tfrac12\E_{I_-}[\mathcal D'(\widehat h-\E_{\mu'}[h])].
\end{align*}

Average \eqref{eq:reduced-test} over $I_-$ and substitute both bounds. The two terms with coefficient $1/2$ cancel $-\E_{I_-}[\mathcal D'(\widehat h-\E_{\mu'}[h])]$.
Discarding the nonpositive square, dividing by $\Xi^2\ge1$ and averaging over $R,v$, we conclude from \pref{lem:averaging-test} that
\begin{align*}
 \E_{R,v,I_-}[Q(\chi_I)]
 &\le \E_{R,v,I_-}\!\left[\frac{2\E_\mu[\chi_I f]-\mathcal D(\widehat f)-(\E_\mu[\chi_I])^2}{\Xi^2}\right]+3q^{j+2}\\
 &\le 2\E_{R,v,I_-}\bigl[Q'(\chi_{I_-}W_v)+k^{-|I_-|}Q'(W)\bigr]+4k^{-b}q^{j-1}+3q^{j+2}\\
 &\le 2\E_{R,v,I_-}\bigl[Q'(\chi_{I_-} W_v)+k^{-|I_-|}Q'(W)\bigr]+2q^j.
\end{align*}
Indeed, the errors from local resampling and the vertical edges from $\varnothing$ to $\{v\}$ total at most $3q^{j+2}+4k^{-b}q^{j-1}\le 5q^{j+1}\le2q^j$, since $b\ge(\ln n)/k$ ensures $k^{-b}\le q^2$ for large $n$.
Averaging this bound over $\Psi$ conditional on $\mathcal G_j(\Psi)$ proves \pref{lem:single-deletion}.
\end{proof}

\begin{proof}[Proof of \pref{lem:averaging-test}]
Fix $R,v$. By \eqref{eq:conditional-parity}, $(\mathsf L\chi_I)^2$ is a product of squared biases. We set $\psi=\mathsf L\chi_I$ when the mean squared bias over $R$ is small and $\psi=0$ otherwise. This controls $\E_{I_-}[\psi^2]$ at each assignment. We then maximize the variational expression with $\psi$ in place of $\chi_I$.

For each $\sigma\in\Omega_\Psi$, let $H_R(\sigma)=\sum_{w\in R}\widehat\beta_w(\sigma)^2$ and set $\psi=\ind[H_R\le |R|/(2k)]\,\mathsf L\chi_I$.
Draw the elements of $I_-$ successively without replacement from $R\setminus\{v\}$. Since $|I|\le3j\le3b\le |R|/2$, each draw has at least $|R|/2$ choices. On $H_R\le |R|/(2k)$ the conditional mean of each successive squared bias is at most $2H_R/|R|\le1/k$.
Bounding the factor for $v$ in \eqref{eq:conditional-parity} by one and iterating conditional expectation, we obtain pointwise
\[
 |\psi|\le1,\qquad
 \E_{I_-}[\psi^2]\le\ind[H_R\le |R|/(2k)]\,\E_{I_-}\!\left[\prod_{w\in I_-}\widehat\beta_w^2\right]\le k^{-|I_-|}.
\]

We transfer these bounds to a maximizer on the layers. At each assignment, collect the values for all $I_-$ into a vector $x$ with $\|x\|^2=\E_{I_-}[x_{I_-}^2]$. The vector $\psi(\sigma)$ lies in the closed convex set $K$ defined by $|x_{I_-}|\le1$ for all $I_-$ and $\|x\|^2\le k^{-|I_-|}$. For a family of extensions $\widehat g=(\widehat g^{I_-})_{I_-}$, completing the square yields
\begin{align*}
 &\E_{I_-}\bigl[2\E_\mu[\psi\widehat g^{I_-}_\varnothing]-\mathcal D(\widehat g^{I_-})\bigr]\\
 &\qquad=\E_\mu\bigl[\|\psi\|^2-\|\psi-\widehat g_\varnothing\|^2\bigr]
 -k^bq^{-j}\E_{I_-}\bigl[\mathcal E_{\mathrm{lay}}(\widehat g^{I_-},\widehat g^{I_-})\bigr].
\end{align*}
Nearest-point projection onto $K$ fixes $\psi$ and contracts distances. Projecting at every point of every layer therefore preserves the extension constraints and cannot increase the base error or any squared edge difference averaged over $I_-$. By compactness a maximum exists among families with values in $K$, hence also among all families. Since the unrestricted objective separates over $I_-$, each coordinate $\widehat f$ of this maximizer separately maximizes $2\E_\mu[\psi\widehat g_\varnothing]-\mathcal D(\widehat g)$.

We now bound the loss for $\chi_I$. For each $I_-$ and any extension $\widehat g$, set $\widehat h=\widehat g-\widehat f$. Along $\widehat f+t\widehat h$ the objective for $\psi$ has zero linear term by maximality at $t=0$ and quadratic term $-t^2\mathcal D(\widehat h)$. Taking $t=1$, using \eqref{eq:parity-pairing} and completing the square, we obtain
\begin{align*}
 &2\E_\mu[\chi_I\widehat g_\varnothing]-\mathcal D(\widehat g)-2\E_\mu[\chi_I\widehat f_\varnothing]+\mathcal D(\widehat f)\\
 &\qquad=2\E_\mu[(\chi_I-\psi)\widehat h_\varnothing]-\mathcal D(\widehat h)\\
 &\qquad\le 2\sqrt{q^{j+2}+\E_\mu[(\mathsf L\chi_I-\psi)^2]}\sqrt{\mathcal D(\widehat h)}-\mathcal D(\widehat h)
 \le q^{j+2}+\E_\mu[(\mathsf L\chi_I-\psi)^2].
\end{align*}
By \pref{lem:q-properties}\conditionref{item:q-variational}, taking the supremum over $\widehat g$ and dividing by $\Xi^2\ge1$ bounds the loss in \pref{lem:averaging-test} by the last expression.

We now average over $R$ to bound the truncation error. Fix $\sigma\in\Omega_\Psi$ with $\mathrm{Bias}_\Psi(\sigma)\le\xi_k N$ and draw $w_1,\ldots,w_{|R|}$ uniformly without replacement as in \pref{sec:local-averaging}.
By convexity, $16^x\le1+15x$ on $[0,1]$. Expanding the product and applying \eqref{eq:seed-bias-product} to each subset of positions shows
\[
 \E_R\bigl[16^{H_R(\sigma)}\bigr]
 \le\E_{w_1,\ldots,w_{|R|}}\left[\prod_{t=1}^{|R|}\bigl(1+15\,\widehat\beta_{w_t}(\sigma)^2\bigr)\right]
 \le(1+60\xi_k)^{|R|}
 \le 2^{|R|/k},
\]
since $60k\xi_k\le\ln 2$ for large $k$. By Markov's inequality,
\[
 \Pr_R\bigl[H_R(\sigma)>|R|/(2k)\bigr]\le 2^{|R|/k}\,16^{-|R|/(2k)}=2^{-|R|/k}\le 2^{-2kb}\le q^{j+2},
\]
since $|R|\ge 2k^2b$, $j\le b$, $b\ge(\ln n)/k\ge k$ for large $n$, and $q=2^{-k}k^{-2}$.

Using $(\mathsf L\chi_I-\psi)^2\le\ind[H_R>|R|/(2k)]$ and splitting according to $\mathrm{Bias}_\Psi\le\xi_k N$, we bound the average loss in \pref{lem:averaging-test} by
\[
 q^{j+2}+\E_{\sigma\sim\mu}\!\left[\Pr_R[H_R(\sigma)>|R|/(2k)]\right]
 \le q^{j+2}+\mathrm{e}^{-\kappa n}+q^{j+2}\le 3q^{j+2}.
\]
Here $\mathrm{e}^{-\kappa n}\le q^{b+2}$ by the bound after \eqref{eq:seed-bias-product}. This proves \pref{lem:averaging-test}.
\end{proof}

\subsubsection{Averaging over literal signs and variables in the deleted clauses}\label{sec:sign-average}

To prove \pref{lem:parity-contraction}, we use Fourier orthogonality in the literal signs of the deleted clauses. Summing over the spin at $v$ selects the terms in the expansions of $\chi_{I_-}W_v$ and $W$. Averaging over the signs cancels the cross terms in $Q'$. We then apply induction to the resulting spin parities and average over the other variables in the deleted clauses.

For the $d$ deleted clauses $c_1,\ldots,c_d$, spins $\sigma$ outside $v$ and spin $\tau$ at $v$, write
\[
 F_\tau(\sigma)=\prod_{a=1}^d\ind[(\tau,\sigma)\models c_a],
 \qquad W=\frac{F_{+1}+F_{-1}}2,\qquad W_v=\frac{F_{+1}-F_{-1}}2.
\]
In each $c_a$ put $u_{a,0}=v$ and list the other variables in an independent uniform order as the \emph{exterior tuple} $(u_{a,1},\ldots,u_{a,k-1})$. Write $\mathbf u$ for all exterior tuples and $\mathbf s=(s_{a,t})$ for the falsifying signs at all positions, including $t=0$.

For fixed $\mathbf u,\sigma,\tau$, apply \eqref{eq:clause-expansion} to each factor of $F_\tau$. Each term in the Fourier expansion in $\mathbf s$ selects a set $J_a\subseteq\{0,\ldots,k-1\}$ of positions in each clause. If $d_{\mathbf J}$ of the sets in $\mathbf J=(J_1,\ldots,J_d)$ are nonempty, the corresponding term is
\[
 (1-2^{-k})^{d-d_{\mathbf J}}(-2^{-k})^{d_{\mathbf J}}
 \Bigl(\prod_a\prod_{t\in J_a}s_{a,t}\Bigr)
 \tau^{|\{a:0\in J_a\}|}\prod_a\prod_{t\in J_a\setminus\{0\}}\sigma_{u_{a,t}}.
\]
Taking the half-difference selects odd powers of $\tau$ for $W_v$, and the half-sum selects even powers for $W$. Call these choices $\mathbf J$ odd and even, respectively. The squared coefficient and the number of selected positions outside $v$ are
\[
 w_{\mathbf J}=(1-2^{-k})^{2(d-d_{\mathbf J})}4^{-kd_{\mathbf J}},
 \qquad \ell(\mathbf J)=\sum_{a=1}^d |J_a\setminus\{0\}|.
\]
The parity support $U_{\mathbf J}$ starts at $I_-$ for $\chi_{I_-}W_v$ and at $\varnothing$ for $W$. Each selected position outside $v$ adds its variable to the support if absent and removes it if present, since $\sigma_u^2=1$.

Fix $\mathbf u$ and $\Psi'$ and average over the independent uniform signs $\mathbf s$. Two distinct choices differ at a position whose sign occurs exactly once in their cross term, even when clauses share variables. As in \eqref{eq:insertion-signs}, the first identity holds for any fixed quadratic form $Q'$. In the second, we assume $Q'(1)=0$ to omit the term with all $J_a$ empty.
\begin{equation}\label{eq:deleted-signs}
 \E_{\mathbf s}[Q'(\chi_{I_-}W_v)]=\sum_{\mathbf J\ \mathrm{odd}}w_{\mathbf J}Q'(\chi_{U_{\mathbf J}}),
 \qquad
 \E_{\mathbf s}[Q'(W)]=\sum_{\substack{\mathbf J\ \mathrm{even}\\\mathbf J\ne\varnothing}}w_{\mathbf J}Q'(\chi_{U_{\mathbf J}}).
\end{equation}

\begin{proof}[Proof of \pref{lem:parity-contraction}]
The event $\mathcal G_j(\Psi)$ can depend on the literal signs of the deleted clauses. To average over them, we condition on $\mathcal G_{j-1}(\Psi')$, which depends only on the remaining formula. Since $2\gamma\alpha_{\mathrm{rec}}(k)\le\delta$ and $N\ge(1-\gamma)n$,
\[
 \frac{m'}N\le\frac mN\le\frac{\alpha_{\mathrm{rec}}(k)-\delta}{1-\gamma}
 \le\alpha_{\mathrm{rec}}(k)-\frac{\delta}{2}.
\]
Thus \pref{thm:local-uniformity} with gap $\delta/2$ yields $\Pr_\Psi[\mathcal G_j(\Psi)]\ge1/2$ for large $n$, since $j\le b\le\kappa n\le2\kappa N$ and $\mathrm e^{-2\kappa N}\le\mathrm e^{-\kappa n}$.

For every $v$, the identity $\Psi'-U=\Psi-(U\cup\{v\})$ shows that $\mathcal G_j(\Psi)\subseteq\mathcal G_{j-1}(\Psi')$. Hence $\Pr_{\Psi,v}[\mathcal G_j(\Psi)\mid\mathcal G_{j-1}(\Psi')]\ge1/2$. Since $Q'$ is nonnegative, it suffices to bound the expectation conditional on $\mathcal G_{j-1}(\Psi')$ and multiply by two.

Fix $R,v,I_-$ and the indices of the $d$ clauses containing $v$. By \pref{sec:prelim-local}, $\Psi'$ has $m'-d$ independent uniform clauses on $V\setminus\{v\}$, and the exterior tuples are independent uniform $(k-1)$-tuples of distinct variables outside $v$. The signs $\mathbf s$, the tuples $\mathbf u$ and $\Psi'$ are independent. Conditioning on $\mathcal G_{j-1}(\Psi')$ changes only the distribution of $\Psi'$.

For fixed $\mathbf u$, the seed set $R'=(R\setminus\{v\})\cup\partial v$ and every $U_{\mathbf J}\subseteq R'$ are fixed. We first average over $\mathbf s$ by \eqref{eq:deleted-signs} and \pref{lem:q-properties}\conditionref{item:q-quadratic}, then over $\Psi'$ by induction. Indeed, $|R'|\ge2k^2b+j-1$, so for $|U_{\mathbf J}|\le2k^2b$,
\[
 \E_{\Psi'}\bigl[Q'(\chi_{U_{\mathbf J}})\mid\mathcal G_{j-1}(\Psi')\bigr]
 \le (k^22^{-k})^{j-1}k^{-|U_{\mathbf J}|}+q^j.
\]
For every support, \pref{lem:q-properties}\conditionref{item:q-variance} bounds $Q'(\chi_{U_{\mathbf J}})$ by one.

We next average $k^{-|U_{\mathbf J}|}$ over $\mathbf u$. If $\ell(\mathbf J)\le2k^2b-|I_-|$, each intermediate support has size at most $|I_-|+\ell(\mathbf J)\le2k^2b$. Reveal the selected entries in order. Each is uniform over at least $N-k+1$ variables, so it hits the support with probability at most $2k^2b/(N-k+1)\le k^{-2}$ by \eqref{eq:gamma-small}. A hit removes a variable and multiplies the weight by $k$, while a miss adds one and divides the weight by $k$. Iterating the conditional multiplier bound $k^{-2}k+(1-k^{-2})/k\le2/k$ yields
\[
 \E_{\mathbf u}[k^{-|U_{\mathbf J}|}]\le
 (2/k)^{\ell(\mathbf J)}
 \begin{cases}
 k^{-|I_-|} & \mathbf J\ \text{odd},\\
 1 & \mathbf J\ \text{even}.
 \end{cases}
\]
The factor $k^{-|I_-|}$ on $Q'(W)$ equalizes the initial weights. We bound it by one for the error and the longer choices. Substituting in \eqref{eq:deleted-signs} and applying \pref{lem:parity-weights} below yields
\begin{align*}
 &\E_{\mathbf u}\!\left[\E_{\Psi'}\!\left[\E_{\mathbf s}\bigl[Q'(\chi_{I_-}W_v)+k^{-|I_-|}Q'(W)\bigr]\;\middle|\;\mathcal G_{j-1}(\Psi')\right]\right]\\*
 &\quad\le (k^22^{-k})^{j-1}k^{-|I_-|}\sum_{\mathbf J\ne\varnothing} w_{\mathbf J}(2/k)^{\ell(\mathbf J)}
 +q^j\sum_{\mathbf J\ne\varnothing} w_{\mathbf J}
 +\sum_{\ell(\mathbf J)>2k^2b-|I_-|}w_{\mathbf J}\displaybreak[0]\\
 &\quad\le 16\cdot2^{-k}(k^22^{-k})^{j-1}k^{-|I_-|}+\tfrac14 q^j+2^{-(2k^2b-|I_-|)/(k-1)}\\*
 &\quad\le 16\cdot2^{-k}(k^22^{-k})^{j-1}k^{-|I_-|}+\tfrac54 q^j.
\end{align*}
Here $2k^2b-|I_-|\ge2kb(k-1)$ since $|I|\le3b$, and $2^{-2kb}\le q^j$. Averaging this uniform bound over $R,v,I_-$ and the incident clause indices given $\mathcal G_{j-1}(\Psi')$, we obtain
\begin{align*}
 &\E_{\Psi,R,v,I_-}\bigl[Q'(\chi_{I_-}W_v)+k^{-|I_-|}Q'(W)\mid\mathcal G_j(\Psi)\bigr]\\*
 &\quad\le 2\E_{\Psi,R,v,I_-}\bigl[Q'(\chi_{I_-}W_v)+k^{-|I_-|}Q'(W)\mid\mathcal G_{j-1}(\Psi')\bigr]\\*
 &\quad\le 2\left(16\cdot2^{-k}(k^22^{-k})^{j-1}k^{-|I_-|}+\tfrac54 q^j\right)
 =32\cdot2^{-k}(k^22^{-k})^{j-1}k^{-|I_-|}+\tfrac52 q^j.\qedhere
\end{align*}
\end{proof}

\begin{lemma}[Sums of squared parity coefficients]\label{lem:parity-weights}
For integers $k\ge2$ and $d\ge0$, let $\mathbf J=(J_1,\ldots,J_d)$ range over all $d$-tuples of subsets of $\{0,\ldots,k-1\}$. Write $\ell(\mathbf J)=\sum_a|J_a\setminus\{0\}|$ and let $w_{\mathbf J}$ be the product of $(1-2^{-k})^2$ for each empty $J_a$ and $4^{-k}$ for each nonempty $J_a$. For $h\ge0$,
\[
 \sum_{\mathbf J\ne\varnothing}w_{\mathbf J}(2/k)^{\ell(\mathbf J)}\le16\cdot2^{-k},
 \qquad \sum_{\mathbf J\ne\varnothing}w_{\mathbf J}\le\tfrac14,
 \qquad \sum_{\ell(\mathbf J)>h}w_{\mathbf J}\le2^{-h/(k-1)}.
\]
\end{lemma}

\begin{proof}
All sums vanish for $d=0$. Each index has total weight $(1-2^{-k})^2+(2^k-1)4^{-k}=1-2^{-k}$.

For the first sum, mark an index $a$ with $J_a\ne\varnothing$. Including or omitting position $0$ and excluding the empty set, we bound the contribution at $a$ by
\[
 4^{-k}\sum_{\varnothing\ne J_a\subseteq\{0,\ldots,k-1\}}(2/k)^{|J_a\setminus\{0\}|}
 =4^{-k}\bigl(2(1+2/k)^{k-1}-1\bigr)\le16\cdot4^{-k},
\]
since $(1+2/k)^{k-1}\le\mathrm e^2$. Drop the factors $2/k\le1$ elsewhere and sum over all $d$ marks. Each nonempty choice is counted at least once, so
\[
 \sum_{\mathbf J\ne\varnothing}w_{\mathbf J}(2/k)^{\ell(\mathbf J)}
 \le 16\cdot4^{-k}d(1-2^{-k})^{d-1}
 \le 16\cdot2^{-k}.
\]
The last step uses $d2^{-k}(1-2^{-k})^{d-1}\le1$ by the binomial theorem.

For the second sum, subtract the all-empty weight from the total to get $x-x^2\le1/4$ for $x=(1-2^{-k})^d$. Finally, $\ell(\mathbf J)\le(k-1)d_{\mathbf J}$. Doubling each nonempty weight changes the total per index to $(1-2^{-k})^2+2(2^k-1)4^{-k}=1-4^{-k}$, so
\[
 \sum_{\ell(\mathbf J)>h}w_{\mathbf J}
 \le 2^{-h/(k-1)}\sum_{\mathbf J}2^{d_{\mathbf J}}w_{\mathbf J}
 =2^{-h/(k-1)}(1-4^{-k})^d
 \le 2^{-h/(k-1)}.\qedhere
\]
\end{proof}

\Needspace{8\baselineskip}
The separate sums in \eqref{eq:deleted-signs} allow different quadratic forms for $\chi_{I_-}W_v$ and $W$.

\begin{lemma}[Averaging two quadratic forms]\label{lem:sign-average}
Fix $v\in V$, $|V|=N\ge k\ge2$, and $I_-\subseteq V\setminus\{v\}$ with $|I_-|\le L\le(N-k+1)/k^2$. Draw $d$ independent uniform $k$-clauses containing $v$. Given their exterior tuples $\mathbf u$, let $\mathcal Q_1,\mathcal Q_2$ be random nonnegative quadratic forms on functions of the remaining spins, independent of the clause signs, with $\mathcal Q_2(1)=0$.
Set $S_1=I_-\cup\partial v$ and $S_2=\partial v$. Suppose for $i=1,2$ and $U\subseteq S_i$ that $\E_{\mathcal Q_i}[\mathcal Q_i(\chi_U)\mid\mathbf u]$ is at most $4$ and, when $|U|\le L$, at most $Ak^{-|U|}+A_0$ for fixed $A,A_0\ge0$. Then
\[
 \E_{\mathbf u,\mathcal Q_1,\mathcal Q_2,\mathbf s}
 [\mathcal Q_1(\chi_{I_-} W_v)+k^{-|I_-|}\mathcal Q_2(W)]
 \le16\cdot2^{-k}Ak^{-|I_-|}+\tfrac14 A_0+4\cdot2^{-(L-|I_-|)/(k-1)}.
\]
\end{lemma}

\begin{proof}
Average over $\mathbf s$ by \eqref{eq:deleted-signs}, then over the forms given $\mathbf u$. The odd supports lie in $S_1$ and the even supports in $S_2$. For $\ell(\mathbf J)\le L-|I_-|$, each intermediate support has size at most $L$. As we reveal $\mathbf u$, the conditional probability of a hit is at most $L/(N-k+1)\le k^{-2}$. Both weights start at $k^{-|I_-|}$ with expected multiplier at most $k/k^2+1/k=2/k$ per selected exterior position. Using $4$ for longer choices, we bound the expectation by
\begin{align*}
 &Ak^{-|I_-|}\sum_{\mathbf J\ne\varnothing}w_{\mathbf J}(2/k)^{\ell(\mathbf J)}
 +A_0\sum_{\mathbf J\ne\varnothing}w_{\mathbf J}+4\sum_{\ell(\mathbf J)>L-|I_-|}w_{\mathbf J}\\
 &\quad\le16\cdot2^{-k}Ak^{-|I_-|}+\tfrac14 A_0+4\cdot2^{-(L-|I_-|)/(k-1)}
 \qquad\text{by \pref{lem:parity-weights}.}\qedhere
\end{align*}
\end{proof}

\Needspace{6\baselineskip}
To prove that $Q$ is quadratic, we eliminate one vertex at a time by the classical star--mesh transformation (iterative Kron reduction, see D\"orfler and Bullo~\cite{DB13}).

\begin{proof}[Proof of \pref{lem:q-properties}]
Fix the layers of $(\Psi,R,j)$ and any $t>0$. Recall that $\mu=\mu_\Psi$ and $\mathcal D(\widehat h)=\E_\mu[\widehat h_\varnothing^2]+t\mathcal E_{\mathrm{lay}}(\widehat h,\widehat h)$.
We first prove the variational identity in part~\conditionref{item:q-variational}. To remove the denominator, fix $\widehat g$ with $\mathcal D(\widehat g)>0$ and optimize over its scale. Completing the square in $a$ yields
\[
 \frac{\Cov_\mu(\varphi,\widehat g_\varnothing)^2}{\mathcal D(\widehat g)}
 =\max_{a\in\R}\bigl\{2a\Cov_\mu(\varphi,\widehat g_\varnothing)-a^2\mathcal D(\widehat g)\bigr\},
 \qquad a=\frac{\Cov_\mu(\varphi,\widehat g_\varnothing)}{\mathcal D(\widehat g)}
 \ \text{at the maximum}.
\]
Since $\mathcal D(a\widehat g)=a^2\mathcal D(\widehat g)$, optimizing over $a$ and $\widehat g$ amounts to optimizing over the single family $a\widehat g$. Families with $\mathcal D(\widehat g)=0$ have $\widehat g_\varnothing=0$ and contribute zero. Next shift every layer by the same constant, setting $\widehat h_U=\widehat g_U+\E_\mu[\varphi]$. This preserves all edge differences and changes the base term according to
\[
 2\Cov_\mu(\varphi,\widehat g_\varnothing)-\E_\mu[\widehat g_\varnothing^2]
 =2\E_\mu[\varphi\widehat h_\varnothing]-\E_\mu[\widehat h_\varnothing^2]-(\E_\mu[\varphi])^2.
\]
Thus, completing the square in $\widehat h_\varnothing$ in the last step, we obtain
\begin{align*}
 \Xi^2Q(\varphi)
 &=\sup_{\widehat g}\bigl\{2\Cov_\mu(\varphi,\widehat g_\varnothing)-\mathcal D(\widehat g)\bigr\}\\
 &=\sup_{\widehat h}\bigl\{2\E_\mu[\varphi\widehat h_\varnothing]-\mathcal D(\widehat h)\bigr\}-(\E_\mu[\varphi])^2\displaybreak[0]\\
 &=\Var_\mu(\varphi)-\inf_{\widehat h}
 \bigl\{\E_\mu[(\varphi-\widehat h_\varnothing)^2]+t\mathcal E_{\mathrm{lay}}(\widehat h,\widehat h)\bigr\}.
\end{align*}
The second line proves part~\conditionref{item:q-variational}. The infimum is nonnegative, so $\Xi^2Q(\varphi)\le\Var_\mu(\varphi)$. Since $Q(\varphi)\ge0$ and $\Xi\ge1$, this proves part~\conditionref{item:q-variance}.

For part~\conditionref{item:q-quadratic}, we represent the infimum as a minimization on a weighted graph. On layer $U$, use one free vertex for each distinct assignment outside $U$ realized in $\mathcal X_U(\Psi)$. Its value is $\widehat h_U(\sigma)$ for any $\sigma$ with that restriction. Thus the free vertex values can vary independently. For each $\sigma\in\Omega_\Psi$, join a fixed vertex of value $\varphi(\sigma)$ to the base vertex of value $\widehat h_\varnothing(\sigma)$ with weight $\mu(\sigma)$. Each squared difference in \eqref{eq:weighted-energy} joins two free vertices with weight $tq^{|U|}/Z(\Psi)$. Discard loops and add the weights of parallel edges.

To eliminate a free vertex of value $x$, hold all other values fixed. If the vertex is isolated, remove it. Otherwise let $y_1,\ldots,y_d$ be its neighbors' values and $w_1,\ldots,w_d$ the incident weights, with $w=\sum_{\ell=1}^d w_\ell$. Only the incident edges depend on $x$, and their contribution is
\[
\begin{aligned}
 \sum_{\ell=1}^d w_\ell(x-y_\ell)^2
 &=wx^2-2x\sum_\ell w_\ell y_\ell+\sum_\ell w_\ell y_\ell^2\\
 &=w\left(x-\frac{\sum_\ell w_\ell y_\ell}{w}\right)^2
   +\sum_\ell w_\ell y_\ell^2-\frac{(\sum_\ell w_\ell y_\ell)^2}{w}.
\end{aligned}
\]
The first square vanishes at the weighted mean $x=\sum_\ell w_\ell y_\ell/w$. Expanding $w=\sum_\ell w_\ell$ in the remaining terms cancels the diagonal terms $w_\ell^2y_\ell^2$. Grouping the two orders of each pair, we obtain
\[
\begin{aligned}
 \min_x\sum_{\ell=1}^d w_\ell(x-y_\ell)^2
 &=\frac{w\sum_\ell w_\ell y_\ell^2-(\sum_\ell w_\ell y_\ell)^2}{w}\\
 &=\frac1w\sum_{\ell<r}w_\ell w_r(y_\ell^2+y_r^2-2y_\ell y_r)
 =\sum_{\ell<r}\frac{w_\ell w_r}{w}(y_\ell-y_r)^2.
\end{aligned}
\]
We can therefore remove the vertex and its incident edges and add weight $w_\ell w_r/w$ between each pair of neighbors. This preserves the minimum for every choice of the remaining values. Eliminating all free vertices in a fixed order leaves only the fixed vertices. Each update depends only on the edge weights, so the resulting weights $w_{\sigma,\tau}\ge0$ are independent of $\varphi$. Hence
\[
 \Xi^2Q(\varphi)=\Var_\mu(\varphi)
 -\sum_{\{\sigma,\tau\}\subseteq\Omega_\Psi}w_{\sigma,\tau}\bigl(\varphi(\sigma)-\varphi(\tau)\bigr)^2.
\]
Both terms are quadratic in $\varphi$, and both vanish on constants. This proves part~\conditionref{item:q-quadratic}.
\end{proof}
\end{manuscriptpart}

\phantomsection
\section*{AI Methodology}
\addcontentsline{toc}{section}{AI Methodology}
During the preparation of this manuscript, the authors used ChatGPT (including GPT-6 Astra/Sol, GPT-6.1 Sol, GPT-6.2 Astra/Sol, and GPT-6.3 Astra), Gemini 4 Neon, and Claude Code (Claude Opus 5.5, Claude Opus 5.6, and Claude Fable 5.2) for mathematical research and manuscript preparation.

AI tools were used to draft and simplify proof arguments, propose alternative proofs and sharper constants, audit the manuscript for gaps, redundancy and inconsistent notation, search the literature and check cited statements against their sources, and draft and revise the text. AI-generated drafts and simplifications contributed materially to the arguments as presented.

The authors proposed using the fixed schedule in \pref{alg:sampler} for almost-uniform sampling of random $k$-SAT. ChatGPT drafted and simplified proofs of its guarantees, beginning with a manuscript of December~12, 2026; from December~15 the authors developed the present manuscript. From December~19 to~22, Claude Code audited the manuscript, checked the simplifications proposed by ChatGPT and Gemini against the proofs, surveyed the literature, drafted the introduction following the structure prescribed by the authors, and carried out revisions the authors selected.

The authors directed the research, assessed alternative approaches, and reviewed and revised the arguments incorporated into the manuscript, rewriting several sections themselves. They take full responsibility for the correctness, originality, and integrity of the work, including its proofs and references. \space

\bibliographystyle{alpha}
\bibliography{references}
\appendix
\begin{manuscriptpart}
\section{Deferred proofs}\label{sec:foundations}

In this appendix, we prove the auxiliary lemmas deferred from the main text.

\subsection{Solution counts, overlap, and excess}\label{sec:app-counts}

We use the satisfiability bound of Achlioptas and Peres~\cite{AP04}. They draw each clause as $k$ independent uniform literals. In their formula with $\lfloor(2^k\ln 2-2k+1)n\rfloor$ clauses, $O_k(1)$ clauses repeat a variable in expectation, hence fewer than $n$ with high probability, and the other clauses are independent clauses of our model. Their lower bound $2^k\ln 2-(k+1)(\ln 2)/2-1-o_k(1)$ on the satisfiability threshold exceeds $2^k\ln 2-2k+1$ for large $k$, so discarding the repeating and surplus clauses proves the following form.

\begin{theorem}[Satisfiability lower bound, {\cite[Theorem~2]{AP04}}]\label{thm:ap04}
For sufficiently large $k$, the formula $\Phi(k,n,\lfloor(2^k\ln 2-2k)n\rfloor)$ is satisfiable with high probability.
\end{theorem}

The next lemma bounds the solution count and the overlap of two solutions; Wang, Yin, Yu, and Zhang~\cite[Lemma~2.8]{WYYZ26} prove a solution-count lower bound over a wider density range. For the overlap, we bound the expected number of pairs of solutions at a given overlap, as M\'ezard, Mora, and Zecchina~\cite{MMZ05} do, and compare it with the square of the solution count.

\Needspace{4\baselineskip}
\begin{lemma}[Solution count and overlap]\label{lem:overlap}
Fix a sufficiently large integer $k$ and $C\ge 0$, and let $0\le m\le\alpha_*n+C$ be a deterministic integer. With high probability over $\Phi=\Phi(k,n,m)$,
\begin{align*}
 Z(\Phi)&\ge 2^n\exp\!\left(-\frac{n}{3\sqrt k}\right),\quad\Pr_{X,Y\sim\mu_\Phi}\left[\frac{|X\cdot Y|}{n}>\frac{\xi_k}{32}\right]\le\exp\!\left(-\frac{\xi_k^2n}{2^{15}}\right),
\end{align*}
where $X,Y$ are independent, $X\cdot Y=\sum_{v=1}^n X_vY_v$, and $\xi_k=k2^{-k/2}$ is as in \pref{sec:tail}.
\end{lemma}

\begin{proof}
We set $a=1-2^{-k}$, $z_0=\xi_k/32$, and $\eta_0=z_0^2/32$, and append independent clauses up to $m_*=\lfloor(2^k\ln 2-2k)n\rfloor$ (with $m\le m_*$ for large $k$ and $n$).
Conditionally on $\Phi$, the probability that some solution of $\Phi$ survives all $m_*-m$ appended clauses is at most $Z(\Phi)a^{m_*-m}$ by a union bound.
Whenever $Z(\Phi)<2^na^m\mathrm{e}^{-\eta_0 n}$, this survival probability is at most
\[
 2^na^{m_*}\mathrm{e}^{-\eta_0 n}\le
 \exp\bigl((2kn+1)2^{-k}-\eta_0 n\bigr)=o_n(1),
\]
since $\eta_0=k^22^{-k}/2^{15}$ exceeds $2k2^{-k}$ for $k>2^{16}$.
By \pref{thm:ap04}, the longer formula is satisfiable with high probability. Hence the count event $\mathcal G_{\mathrm{cnt}}=\{Z(\Phi)\ge 2^n a^m\mathrm{e}^{-\eta_0 n}\}$ holds with high probability, which proves the count bound since $-m\ln a+\eta_0 n\le 3n(\ln k)/k\le n/(3\sqrt k)$ for large $k$ and $n$.

For the overlap bound, consider two fixed assignments $\sigma,\tau\in\{-1,+1\}^n$ of absolute overlap $z=|\sigma\cdot\tau|/n$. A clause $c$ is false at both $\sigma$ and $\tau$ only if its $k$ variables lie among the $n_+\le n(1+z)/2$ coordinates where $\sigma$ and $\tau$ agree and its signs falsify $\sigma$ there, which has probability at most $2^{-k}(n_+/n)^k\le 4^{-k}(1+z)^k$. By inclusion--exclusion, each clause $c$ is satisfied by both assignments with probability at most $1-2\cdot 2^{-k}+4^{-k}(1+z)^k$, and dividing by $a^2=(1-2^{-k})^2$ shows
\[
 \frac{\Pr[\sigma,\tau\models c]}{a^2}
 \le 1+\frac{(1+z)^k-1}{(2^k-1)^2}
 \le\exp\!\left(\frac{(1+z)^k-1}{(2^k-1)^2}\right).
\]
Multiplying over $m$ independent clauses, for every $z\ge z_0$,
\[
 \frac{\Pr_\Phi[\sigma,\tau\models\Phi]}{a^{2m}}
 \le\exp\!\left(\frac{m((1+z)^k-1)}{(2^k-1)^2}\right)
 \le\exp(nz^2/4).
\]
Indeed, since $z\in[0,1]$, we have $z^j\le z^2$ for $j\ge 2$ and hence $(1+z)^k-1=kz+\sum_{j=2}^k\binom{k}{j}z^j\le kz+2^kz^2$: as $m2^k/(2^k-1)^2\le 3n(\ln k)/k\le n/8$, the second term contributes at most $nz^2/8$, and so does the first since $2^{-k}\ln k=o_k(z_0)$.

For independent uniform assignments $\sigma,\tau\in\{-1,+1\}^n$, each of the at most $n+1$ possible values of $z$ has probability at most $2\mathrm{e}^{-nz^2/2}$ by Hoeffding's inequality.
On $\mathcal G_{\mathrm{cnt}}$, we have $Z(\Phi)^{-2}\le 2^{-2n}a^{-2m}\mathrm{e}^{2\eta_0 n}$. Multiplying the fraction of solution pairs with overlap above $z_0$ by $\ind[\mathcal G_{\mathrm{cnt}}]$, applying this $Z(\Phi)^{-2}$ bound, dropping the indicator, and summing over $z>z_0$ (using $2\mathrm{e}^{-nz^2/2}\cdot\mathrm{e}^{nz^2/4}\le 2\mathrm{e}^{-nz_0^2/4}$) shows
\[
 \E_\Phi\Bigl[\ind[\mathcal G_{\mathrm{cnt}}]\,\Pr_{X,Y\sim\mu_\Phi}\bigl[|X\cdot Y|/n>z_0\bigr]\Bigr]
 \le 2(n+1)\exp(2\eta_0 n-nz_0^2/4)=2(n+1)\mathrm{e}^{-6\eta_0 n},
\]
as $z_0^2=32\eta_0$. Applying Markov's inequality at threshold $\mathrm{e}^{-\eta_0 n}=\exp(-\xi_k^2 n/2^{15})$ bounds the remaining failure probability by $2(n+1)\mathrm{e}^{-5\eta_0 n}=o_n(1)$, proving \pref{lem:overlap}.
\end{proof}

\begin{proof}[Proof of \pref{lem:excess}]
For a fixed $\ell$-set $F\subseteq[n]$ with $1\le\ell\le 2\kappa_0 n$, we set $\rho=n/(k\Delta_k\ell)>1$, choosing $\kappa_0$ small enough.
A single random clause $c$ has at least $j$ variables in $F$ with probability at most $(k\ell/n)^j$ by a union bound over positions. Using $\rho^{(k_c(F)-1)_+}\le 1+\sum_{j=2}^k \rho^{j-1}\ind[k_c(F)\ge j]$, independence across clauses, and $m\le 2\alpha_* n$,
\[
 \E\bigl[\rho^{\operatorname{ex}_\Phi(F)}\bigr]
 \le\exp\!\left(m\sum_{j=2}^k \rho^{j-1}(k\ell/n)^j\right)
 \le\exp\!\left(\frac{2k\alpha_*\ell}{\Delta_k-1}\right)\le\mathrm{e}^\ell.
\]

By Markov's inequality and a union bound over all $\ell$-element subsets of $[n]$, the probability that some $\ell$-set has excess greater than $11\ell/10$ is at most
\[
 \binom{n}{\ell} \rho^{-11\ell/10}\mathrm{e}^\ell
 \le\bigl[\mathrm{e}^2(k\Delta_k)^{11/10}(\ell/n)^{1/10}\bigr]^\ell.
\]
The expression in brackets is $O_k(1/n^{1/20})$ for $\ell\le\sqrt n$ and at most $1/2$ for larger $\ell$ if $\kappa_0$ is small enough.
Summing over $\ell$ shows this failure probability is $o_n(1)$, and together with \pref{lem:overlap} this proves $\Pr[\mathcal G_{\mathrm{ex}}]=1-o_n(1)$.
Deleting clauses can only increase the solution count and cannot increase the excess, so on $\mathcal G_{\mathrm{ex}}$ both bounds hold for every prefix $\Phi_i$, proving \pref{lem:excess}.
\end{proof}

\subsection{Deletion ratios, parity means, and local neighborhoods}\label{sec:app-deletion}

We now prove \cref{lem:counts,lem:local-tree}.

\begin{proof}[Proof of \pref{lem:counts}]
For~\conditionref{item:counts-incident}, fix $R\in\mathcal R$; the exploration of \pref{sec:repair-layers} with $J_0=\varnothing$ (accepted set $H$) and \eqref{eq:search-prob} show
\[
 \E_\Phi\left[\sum_{\substack{|F|\le2b\\ F\text{ attached to }R}}\mathrm{e}^{m_\Phi(F)}\right]
 \le q^{-2b}\mathrm{e}^{q|R|}
 \E_{\Phi,H}\bigl[\ind[|H|\le2b]\,\mathrm{e}^{(1+kq)m_\Phi(H)}\bigr].
\]
To bound the expectation on the right, we reveal the clauses incident to each accepted variable when it is accepted. After $j$ acceptances, the $\widetilde m$ unrevealed clauses are independent uniform $k$-clauses on the $n-j$ unaccepted variables, since the exploration expands only neighbors of accepted variables and otherwise uses only its own coins. Conditionally on the history, the next acceptance therefore reveals $\operatorname{Bin}(\widetilde m,k/(n-j))$ new clauses.

During the first $2b$ acceptances, at least $n-2b\ge n/2$ unaccepted variables remain, so the number of newly revealed clauses at each acceptance is conditionally dominated by $\operatorname{Bin}(m,2k/n)$ (counting zero if the exploration has stopped).
On $\{|H|\le 2b\}$, these counts sum to $m_\Phi(H)$. Since $m\le 9\alpha_*n/8$ for large $n$, iterating the binomial moment generating function over $2b$ acceptances and summing over all $R\in\mathcal R$ shows that the expected sum is at most
\[
 \mathrm{e}^{2kb}q^{-2b}
 \exp\!\Bigl(qk^2 b+9\cdot2^k b\ln k\bigl(\mathrm{e}^{1+kq}-1\bigr)\Bigr)
 \le\mathrm{e}^{16\cdot 2^k b\ln k},
\]
since $9(\mathrm{e}-1)<16$ and the other exponents are $o_k(2^k b\ln k)$. Because $\Delta_k b/5=20\cdot 2^k b\ln k$, Markov's inequality bounds the probability that any attached $F$ with $|F|\le 2b$ violates~\conditionref{item:counts-incident} by $\mathrm{e}^{-4\cdot 2^k b\ln k}\le\mathrm{e}^{-2kb}$.

For~\conditionref{item:counts-deletion}, assume $\mathcal G_{\mathrm{ex}}$ and~\conditionref{item:counts-incident}, and fix an attached set $F_0$ of size at most $b$ and a solution $x\in\Omega_\Phi$. Starting from $\Psi=\Phi$ and $F=F_0$, we delete clauses meeting $F$ one by one, keeping spins on $F$ fixed to $x_F$ and tracking
\[
 \widetilde Z(\Psi,F)=Z_\vartheta(\Psi,x_F)+Z_*,
 \qquad Z_*=2^n\mathrm{e}^{-n/(3\sqrt k)},
\]
where $Z_\vartheta(\Psi,x_F)$ restricts \eqref{eq:reweighted} to $\sigma\in\Omega_\Psi$ with $\sigma_F=x_F$. We spread $Z_*$ uniformly over all $2^n$ assignments, including nonsolutions, so that every point mass stays bounded even for pins with few satisfying extensions.

We repeatedly process the first remaining clause $c$ of $\Psi$ meeting $F$, stopping when no such clause remains or $|F|=2b$. Let $\pi$ be the augmented distribution on $\{-1,+1\}^n$ proportional to $\ind[\sigma\models\Psi\setminus\{c\},\,\sigma_F=x_F]\mathrm{e}^{\vartheta\,\mathrm{Bias}_{\Psi\setminus\{c\}}(\sigma)}+2^{-n}Z_*$ (of total weight $\widetilde Z(\Psi\setminus\{c\},F)$), and set $s_c=\Pr_{X\sim\pi}[X\models c]$.
Since $\vartheta\le 1/(c_{\mathrm{loc}}\Delta_k)\le 1/\Delta_k$ (as $c_{\mathrm{loc}}\ge 1$), every point mass of $\pi$ is at most
\[
 \frac{\mathrm{e}^{\vartheta n}+\mathrm{e}^{-n/(3\sqrt k)}}{2^n\mathrm{e}^{-n/(3\sqrt k)}}\le 2^{-n}\mathrm{e}^{n/\sqrt k}.
\]

If $s_c\ge 1/4$, we charge $Y_c=-\ln s_c\ge 0$ and set $F'=F$.
Otherwise we charge $Y_c=k/32$ and set $F'=F\cup\{v\}$, where $v$ is the first variable whose literal in $c$ is true under $x$ (a \emph{pin}). Such a variable exists since $x$ satisfies $c$, and $v\notin F$ since otherwise every pinned solution would satisfy $c$ (and the uniform part satisfies $c$ with probability $1-2^{-k}$), making $s_c\ge 1-2^{-k}$.
In either case we update $(\Psi,F)$ to $(\Psi\setminus\{c\},F')$; each pin lies in a clause meeting $F$, so $F$ stays attached. Every step satisfies
\[
 \widetilde Z(\Psi\setminus\{c\},F')\le\exp(Y_c+\vartheta c_{\mathrm{loc}})\,\widetilde Z(\Psi,F).
\]
Indeed, when $s_c\ge 1/4$ a fraction $s_c$ of $\widetilde Z(\Psi\setminus\{c\},F)$ satisfies $c$, and after a pin every pinned solution of $\Psi\setminus\{c\}$ satisfies $c$; $Z_*$ never changes, and \eqref{eq:bias-lipschitz} bounds each log-weight change by $\vartheta c_{\mathrm{loc}}$.

If $|F|$ reaches $2b$, at least $b$ pins have been charged, so $\sum_c Y_c\ge kb/32$.
Otherwise, at termination no remaining clause meets $F$, so the variables of $F$ are isolated with local bias zero and the restricted sum equals $Z_\vartheta(\Phi-F)$. Initially $\widetilde Z(\Phi,F_0)\le Z_\vartheta(\Phi)+Z_*\le 2Z_\vartheta(\Phi)$, since $Z_*\le Z(\Phi)\le Z_\vartheta(\Phi)$ on $\mathcal G_{\mathrm{ex}}$.
Since $m_\Phi(F)\le\Delta_k b/5$ and $\vartheta c_{\mathrm{loc}}\le 1/\Delta_k$, the factors $\mathrm{e}^{\vartheta c_{\mathrm{loc}}}$ multiply to at most $\mathrm{e}^b$; with \eqref{eq:deletion-lower} applied to $\Phi-F_0$ and $F\setminus F_0$ for the first inequality, we obtain
\[
 2^{|F_0|}Z_\vartheta(\Phi-F_0)
 \le \mathrm{e}^b2^{|F|}Z_\vartheta(\Phi-F)
 \le 2(2\mathrm{e})^{2b}\exp\!\Bigl(\sum_c Y_c\Bigr)Z_\vartheta(\Phi).
\]
In either case, violating~\conditionref{item:counts-deletion} requires $\sum_c Y_c\ge kb/32$, since $kb/16-2b\ln(2\mathrm{e})-\ln2\ge kb/32$ for large $k$.

To bound $\Pr[\sum_c Y_c\ge kb/32]$, we encode the pins and expose exterior literals in reverse order.
Fix a deterministic $F\subseteq[n]$ with $|F|\le 2b$, let $\mathcal I_F$ consist of $\Phi-F$ and the indices and signed literals on $F$ of the clauses meeting $F$ (\pref{sec:prelim-local}), and let $\mathcal A(F)$ be the event, determined by $\mathcal I_F$, that $F$ is attached, satisfies $\operatorname{ex}_\Phi(F)\le 11|F|/10<3b$, and meets at most $\Delta_k b/5$ clauses. We need only consider $\mathcal I_F$ satisfying $\mathcal A(F)$.

We write $k_c=k_c(F)$. Because every pinning clause meets $F$ in at least two variables, we record, for each clause $c$ with $k_c\ge 2$, which of its variables in $F$ it pinned (if any), together with the signs $x_{F_0}$. We keep only \emph{consistent records} in which each variable of $F$ is pinned by at most one clause, the remaining unpinned set $F_0$ has size at most $b$, and simulating the processing order from $F_0$ using the recorded pins ends at $F$. Each pin takes the sign of its literal in the clause that pinned it, so a consistent record determines $F_0$, $x_F$, the processing order, all pins, and the set of unprocessed clauses meeting $F$.
Since $1+k_c\le 4^{k_c-1}$ for $k_c\ge 2$ and $\operatorname{ex}_\Phi(F)\le 11|F|/10$, there are at most $2^{|F|}\prod_{c:\,k_c\ge 2}(1+k_c)\le 2^{|F|+2\operatorname{ex}_\Phi(F)}\le 2^{7b}$ consistent records.

For each consistent record, conditioning only on $\mathcal I_F$ (not on $\mathcal G_{\mathrm{ex}}$, \conditionref{item:counts-incident}, or the record occurring), we reveal the exterior literals of unprocessed clauses meeting $F$ (if any) and then of processed clauses in reverse order.
Let $\mathcal I_c$ comprise $\mathcal I_F$ and all exterior literals revealed before $c$; it determines $\Psi\setminus\{c\}$, the currently pinned variables and their signs, and hence $\pi$: earlier processed clauses have been deleted, while all unprocessed and later processed clauses meeting $F$ have been fully revealed.
By \pref{sec:prelim-local}, the $k-k_c$ exterior variables of $c$ remain a uniform subset of $[n]\setminus F$ with independent uniform signs, also given the previously revealed exteriors.

For each processed clause $c$, we compute $s_c$ and assign $Y_c=-\ln s_c$ if $s_c\ge 1/4$ and $Y_c=k/32$ if $s_c<1/4$, regardless of whether the rule would have chosen the recorded operations.
Whenever $\mathcal G_{\mathrm{ex}}$ and~\conditionref{item:counts-incident} hold and some attached $F_0$ violates~\conditionref{item:counts-deletion}, the realized pinning process produces a final set $F$ satisfying $\mathcal A(F)$ and a consistent record whose charges agree with the process and satisfy $\sum_c Y_c\ge kb/32$.

To bound the conditional exponential moment of $\sum_c Y_c$, set $\lambda=256$. On $s_c\ge 1/4$, convexity of $s\mapsto s^{-\lambda}$ on $[1/4,1]$ bounds $\exp(\lambda Y_c)\le 1+2\cdot 4^\lambda(1-s_c)$.
For each fixed assignment, all $k-k_c$ exterior signs must disagree with it to falsify $c$, so $\E[1-s_c\mid\mathcal I_c]\le 2^{k_c-k}$ by averaging over $\pi$.

On $s_c<1/4$, every exterior variable $w$ of $c$ satisfies $|\E_\pi[X_w]|>1/2$, since its literal in $c$ is true with probability $(1\pm\E_\pi[X_w])/2\le s_c$. Setting $u=\E_\pi[X]$, Jensen's inequality and comparison with the uniform cube show
\[
 \exp(\|u\|_2^2)\le\E_\pi[\exp(u\cdot X)]\le
 \mathrm{e}^{n/\sqrt k}\prod_v\cosh(u_v)
 \le\exp(n/\sqrt k+\|u\|_2^2/2).
\]
Thus $\|u\|_2^2\le 2n/\sqrt k$, so at most $8n/\sqrt k$ variables have $|\E_\pi[X_w]|>1/2$. Since $n-|F|\ge n/2$, the probability of drawing only such variables is at most $(16/\sqrt k)^{k-k_c}$. Using $\lambda\cdot k/32=8k$ and $\ln(\sqrt k/16)\ge 10$ for large $k$, we obtain
\begin{align*}
 \E\bigl[\mathrm{e}^{\lambda Y_c}\mid\mathcal I_c\bigr]
 &\le 1+2\cdot 4^\lambda 2^{k_c-k}+\mathrm{e}^{8k}(16/\sqrt k)^{k-k_c}\\
 &\le\mathrm{e}^{10(k_c-1)}
 \bigl(1+2\cdot 4^\lambda 2^{1-k}+\mathrm{e}^{-k}\bigr).
\end{align*}

By successive conditioning along the reverse processing order and $\operatorname{ex}_\Phi(F)<3b$, the log exponential moment of $\sum_c Y_c$ at $\lambda$ is at most $30b+\Delta_k b(2\cdot 4^\lambda 2^{1-k}+\mathrm{e}^{-k})=o_k(kb)$.
Markov's inequality therefore bounds the conditional probability that $\sum_c Y_c\ge kb/32$ by $\exp(-8kb+o_k(kb))\le\mathrm{e}^{-7kb}$.
Summing over the at most $2^{7b}$ consistent records shows that, conditionally on $\mathcal I_F$, the probability of a violation with final set $F$ is at most $2^{7b}\mathrm{e}^{-7kb}$ on $\mathcal A(F)$.

For every $\Phi$, by \eqref{eq:attached-count} with $J_0=\varnothing$ and $m_0=\Delta_k b$, summed over all $R\in\mathcal R$, at most $\mathrm{e}^{2kb}q^{-2b}k^b\le\mathrm{e}^{4kb}$ sets $F$ of size at most $2b$ satisfy $\mathcal A(F)$, since each contributes at least $q^{2b}$ to the sum ($2+2\ln 2<4$).
By a union bound over all deterministic $F$ with $|F|\le 2b$ and the tower property, together with the failure probability $\mathrm{e}^{-2kb}$ for~\conditionref{item:counts-incident}, the total failure probability in the lemma is at most $2^{7b}\mathrm{e}^{-7kb}\mathrm{e}^{4kb}+\mathrm{e}^{-2kb}\le\mathrm{e}^{-kb}$. This proves \pref{lem:counts}.
\end{proof}

The next lemma bounds squared means of parities under the reweighted measure~\eqref{eq:reweighted}.

\begin{lemma}[Squared means of parities]\label{lem:stationary-bias}
Fix a sufficiently large integer $k$, $C\ge 0$, integers $r,\Delta_0\ge1$ and $s\ge0$, a deterministic integer $0\le m\le\alpha_*n+C$, and a deterministic $0\le\vartheta=o_n(1)$.
With high probability over $\Phi=\Phi(k,n,m)$, the formula $\Phi$ is satisfiable and, writing $\nu=\mu_{\Phi,\vartheta}$ (see \eqref{eq:reweighted}) and the parity $\chi_U(\sigma)=\prod_{u\in U}\sigma_u$ for $U\subseteq[n]$ (with $\chi_\varnothing\equiv 1$),
\[
 \max_{J\subseteq[n]:\,|J|\le 1}\,\E_I\bigl[(\E_\nu[\chi_{I\cup J}])^2\bigr]\le(\xi_k/32)^s+o_n(1),
\]
where $I$ is a uniformly random $s$-subset of $[n]\setminus J$ and the $o_n(1)$ term is deterministic.
\end{lemma}

\begin{proof}
Since $0\le\mathrm{Bias}_\Phi\le n$ and $\vartheta\ge0$, we have $\nu(\sigma)\le\mathrm{e}^{\vartheta n}\mu_\Phi(\sigma)$ for every $\sigma\in\Omega_\Phi$.
For independent $X,Y\sim\nu$, pair probabilities grow by at most $\mathrm{e}^{2\vartheta n}$, so on the event of \pref{lem:overlap} the probability that $|X\cdot Y|/n>\xi_k/32$ is at most $\exp(-(\xi_k^2/2^{15}-2\vartheta)n)=o_n(1)$.
For $s=0$, the bound holds directly since $|\chi_J|=1$; assume $s\ge1$. Replacing the uniform $s$-subset $I\subseteq[n]\setminus J$ by $s$ independent uniform draws from $[n]$ changes the expectation by $O_s(1/n)$ from repetitions and hits on $J$. Thus, uniformly over $|J|\le 1$,
\[
 \E_I\bigl[(\E_\nu[\chi_{I\cup J}])^2\bigr]
 =\E_{X,Y}\bigl[\chi_J(X)\chi_J(Y)(X\cdot Y/n)^s\bigr]+O_s(1/n)
 \le(\xi_k/32)^s+o_n(1).
\]
This proves \pref{lem:stationary-bias}.
\end{proof}

We deduce \pref{lem:local-tree} from the local limit theorem of Wang, Yin, Yu, and Zhang~\cite{WYYZ26}.

\begin{lemma}[Poisson local limit, {\cite[Lemma~2.4]{WYYZ26}}]\label{lem:poisson-limit}
Fix integers $k\ge 2$, $r'\ge 0$, and $v\ge 1$, and a real $\alpha\ge 0$. As $n\to\infty$ with deterministic integers $m=m(n)\ge 0$ satisfying $m/n\to\alpha$, the factor-graph ball $B_{\Phi(k,n,m),r'}(v)$ converges in total variation, up to rooted isomorphism, to the truncation (a finite tree almost surely) at factor-graph distance $2r'$ from the root of the Poisson factor tree with $\operatorname{Pois}(k\alpha)$ child clauses per variable and $k-1$ child variables per clause.
\end{lemma}

\begin{proof}[Proof of \pref{lem:local-tree}]
By permutation symmetry, the distribution of $B_{\Psi,2r+1}(v)$ up to rooted isomorphism does not depend on $v$, so we may take $v=1$.
The ball $B_{\Psi,2r+1}(v)$ (factor-graph radius $4r+2$) contains $B_{\Psi,r}(v)$ and every clause incident to a variable $w$ with $\operatorname{dist}_\Psi(v,w)\le 2r$ (factor-graph distance at most $4r$), so its rooted isomorphism type determines whether $v$ is $(r,\Delta_0)$-locally tree-like.
Adding clauses cannot destroy cycles, increase distances, or decrease variable degrees, so the failure event is increasing in the clause set; since $\Phi(k,n,m')$ is a prefix of $\Phi(k,n,\lfloor\alpha_*n\rfloor)$, its probability is maximized at $m'=\lfloor\alpha_*n\rfloor$.

Applying \pref{lem:poisson-limit} with $r'=2r+1$ and $m=\lfloor\alpha_*n\rfloor$, at each fixed $\Delta_0$ total variation convergence shows that this probability converges as $n\to\infty$ to the probability of the same event for the limiting tree; since that tree has no cycles, this is the probability that some variable within factor-graph distance $4r$ of its root has degree above $\Delta_0$, which vanishes as $\Delta_0\to\infty$. This proves the first limit.

When $v$ is $(r,\Delta_0)$-locally tree-like, every variable in $B^\circ_{\Psi,r}(v)$ occurs in at most $\Delta_0$ clauses and $|B^\circ_{\Psi,r}(v)|\le n_0$ by \pref{lem:ball-size}, so $B_{\Psi,r}(v)$ contains at most $\Delta_0 n_0$ clauses and at most $n_0+(k-1)\Delta_0n_0$ variables, hence at most $(1+k\Delta_0)n_0$ vertices.
For every $\Delta_0\ge 1$ and $M_0\ge (1+k\Delta_0)n_0$, the probability in the second limit is therefore bounded by that in the first, so letting $\Delta_0\to\infty$ proves the second limit and \pref{lem:local-tree}.
\end{proof}
\end{manuscriptpart}

\begin{manuscriptpart}
\subsection{Stability of local marginals}\label{app:stability}

To prove \pref{lem:local-stability}, we derive a deterministic restoration identity~\eqref{eq:restore}, reduce the random ball to its boundary, and establish stability on any fixed set (\pref{lem:fixed-set}).

Fix integers $k\ge2$ and $r,\Delta_0\ge1$, a satisfiable formula $\Psi$ on $[n]$ with clauses of size at most $k$, and $\vartheta\ge0$. Write $\mu=\mu_\Psi$, $\nu=\mu_{\Psi,\vartheta}$ (with respect to $r,\Delta_0$), and $\mu_I,\nu_I$ for their marginals on $I\subseteq[n]$. For $h:\{-1,+1\}^n\to\R$, set $\mathrm{Diff}[h]=\E_\mu[h]-\E_\nu[h]$. Given $F\subseteq[n]$ meeting $d$ clauses of $\Psi$, set $\Psi'=\Psi-F$, $\mu'=\mu_{\Psi'}$, $\nu'=\mu_{\Psi',\vartheta}$, and $\mathrm{Diff}'[f]=\E_{\mu'}[f]-\E_{\nu'}[f]$ for $f:\{-1,+1\}^{[n]\setminus F}\to\R$.

For $h:\{-1,+1\}^n\to[-1,1]$, let $W_h$ and $W=W_1$ be as in \pref{sec:single-deletion} for $F$. Then $\E_{\mu'}[W_h]=\E_{\mu'}[W]\E_\mu[h]$ by \eqref{eq:deletion-identities}. Let $\widetilde\nu$ be $\nu'$ with independent uniform spins on $F$, conditioned on the $d$ clauses meeting $F$; then $\E_{\nu'}[W_h]=\E_{\nu'}[W]\E_{\widetilde\nu}[h]$.
Subtracting these two identities and adding and subtracting $\E_{\nu'}[W]\E_\nu[h]$ shows $\E_{\mu'}[W]\E_\mu[h]-\E_{\nu'}[W]\E_\nu[h]=\mathrm{Diff}'[W_h]+\varrho$, where $\varrho=\E_{\nu'}[W](\E_{\widetilde\nu}[h]-\E_\nu[h])$, and rearranging proves
\begin{equation}\label{eq:restore}
 \E_{\mu'}[W]\,\mathrm{Diff}[h]=\mathrm{Diff}'[W_h]-\E_\nu[h]\,\mathrm{Diff}'[W]+\varrho,
 \qquad |\varrho|\le 2\bigl(1-\mathrm{e}^{-2\vartheta c_{\mathrm{loc}}d}\bigr).
\end{equation}
Indeed, deleting the $d$ clauses meeting $F$ leaves $F$ isolated with local bias zero (as noted before \eqref{eq:deletion-lower}), so by \eqref{eq:bias-lipschitz} the unnormalized weights of $\nu$ and $\widetilde\nu$ on $\Omega_\Psi$ (and hence their normalizers) differ by at most $\mathrm{e}^{\pm\vartheta c_{\mathrm{loc}}d}$. Point probabilities therefore differ by at most $\mathrm{e}^{\pm 2\vartheta c_{\mathrm{loc}}d}$, so $\DTV{\widetilde\nu}{\nu}=\sum_{\sigma\in\Omega_\Psi}(\nu(\sigma)-\widetilde\nu(\sigma))_+\le 1-\mathrm{e}^{-2\vartheta c_{\mathrm{loc}}d}$; since $|h|\le1$ and $0\le\E_{\nu'}[W]\le1$, we have $|\varrho|\le 2\DTV{\widetilde\nu}{\nu}$.

The next lemma proves stability on any fixed set; we prove it after the proof of \pref{lem:local-stability}.

\begin{lemma}[Fixed-set stability]\label{lem:fixed-set}
Fix a sufficiently large integer $k$, integers $r,\Delta_0\ge1$ and $s\ge0$, and $C\ge0$. Let $0\le m'\le\alpha_*n+C$ be a deterministic integer and let $0\le\vartheta=o_n(1)$ be deterministic. With $\Psi=\Phi(k,n,m')$, $\mu=\mu_\Psi$, and $\nu=\mu_{\Psi,\vartheta}$ (with respect to $r,\Delta_0$), for every deterministic $I\subseteq[n]$ of size $s$,
\[
 \E_\Psi\bigl[\ind[Z(\Psi)>0]\,\DTV{\mu_I}{\nu_I}\bigr]=o_n(1).
\]
\end{lemma}

\begin{proof}[Proof of \pref{lem:local-stability}]
We explore the ball $B_{\Psi,r}(v)$ in $\Psi$. Let $F=B^\circ_{\Psi,r}(v)$ be its interior, $\partial F=\partial B_{\Psi,r}(v)$ its boundary, and $d$ the number of revealed clauses; these are exactly the clauses of $\Psi$ meeting $F$, so the ball has size $|F|+|\partial F|+d$.
Fix an integer cutoff $M_0\ge1$.

Condition on the explored ball (its interior $F$, boundary $\partial F$, and the indices and contents of the $d$ clauses meeting $F$), assumed to have size at most $M_0$. For each deterministic $F_0\subseteq[n]$, breadth-first exploration of $B_{\Psi,r}(v)$ inspects only clauses meeting its interior, so producing a given ball with interior $F_0$ is determined by the indices and contents of the clauses meeting $F_0$. By \pref{sec:prelim-local}, $\Psi'=\Psi-F$ consists of $m'-d$ independent uniform $k$-clauses on $[n]\setminus F$, with $m'-d\le\alpha_*(n-|F|)+\alpha_*M_0$. By permutation symmetry on $[n]\setminus F$, the conditional expectation of $\ind[Z(\Psi')>0]\,\DTV{\mu'_{\partial F}}{\nu'_{\partial F}}$ depends only on $(|F|,d,|\partial F|)$; since finitely many triples with sum at most $M_0$ occur, \pref{lem:fixed-set} on $n-|F|$ variables (with $C=\alpha_*M_0$) shows it is $o_n(1)$ uniformly over all balls of size at most $M_0$.

Conditionally on $v$ (independent of $\Psi$), \cref{lem:excess,lem:counts} with $\mathcal R=\{\{v\}\}$, $b=M_0$, and reweighting parameter $0$ ensure that, except with probability $\mathrm{e}^{-kM_0}+o_n(1)$, $\Psi$ is satisfiable and $2^{|F_0|}Z(\Psi-F_0)/Z(\Psi)\le\mathrm{e}^{kM_0/16}$ for every $F_0\subseteq[n]$ of size at most $M_0$ attached to $\{v\}$. Since $F=B^\circ_{\Psi,r}(v)$ is connected and contains $v$, it is attached to $\{v\}$, so on this event $|F|\le M_0$ ensures $1/\E_{\mu'}[W]=2^{|F|}Z(\Psi-F)/Z(\Psi)\le\mathrm{e}^{kM_0/16}$ by \eqref{eq:deletion-identities}.

For any $h:\{-1,+1\}^{\partial F}\to[0,1]$ (viewed on $\{-1,+1\}^n$; on $\Omega_\Psi$, one such $h$ is $\beta_{\Psi,v}^2$), the function $W_h-\E_\nu[h]W$ depends only on $\partial F$ and takes values in $[-\E_\nu[h],1-\E_\nu[h]]$; adding $\E_\nu[h]$ shifts it into $[0,1]$, so $|\mathrm{Diff}'[W_h-\E_\nu[h]W]|\le\DTV{\mu'_{\partial F}}{\nu'_{\partial F}}$.
Let $\mathcal G_{\mathrm{ball},M_0}$ be the event that $|F|+|\partial F|+d\le M_0$, $\Psi$ is satisfiable, and $1/\E_{\mu'}[W]\le\mathrm{e}^{kM_0/16}$. Taking the supremum over $h$ in \eqref{eq:restore} on $\mathcal G_{\mathrm{ball},M_0}$ shows
\begin{equation}\label{eq:ball-tv}
 \DTV{\mu_{\partial F}}{\nu_{\partial F}}
 \le\mathrm{e}^{kM_0/16}\Bigl(\DTV{\mu'_{\partial F}}{\nu'_{\partial F}}
          +2\bigl(1-\mathrm{e}^{-2\vartheta c_{\mathrm{loc}} M_0}\bigr)\Bigr).
\end{equation}

On $\mathcal G_{\mathrm{ball},M_0}$, taking $h=\beta_{\Psi,v}^2$ bounds the integrand by the left-hand side of \eqref{eq:ball-tv}; on $\mathcal G_{\mathrm{ball},M_0}^c$, it is at most $1$. Since $Z(\Psi)>0$ ensures $Z(\Psi')>0$, we have $\ind[\mathcal G_{\mathrm{ball},M_0}]\le\ind[|F|+|\partial F|+d\le M_0]\,\ind[Z(\Psi')>0]$. Using \eqref{eq:ball-tv} with this bound and taking expectations shows $\mathcal G_{\mathrm{ball},M_0}$ contributes $o_n(1)$ at each fixed $M_0$, while $\Pr[\mathcal G_{\mathrm{ball},M_0}^c]\le o_{M_0}(1)+\mathrm{e}^{-kM_0}+o_n(1)$ by \pref{lem:local-tree} and the ratio bound. Taking $\limsup_{n\to\infty}$ and then $M_0\to\infty$ proves \pref{lem:local-stability}.
\end{proof}

\begin{proof}[Proof of \pref{lem:fixed-set}]
To absorb $1/\E_{\mu'}[W]$ via \eqref{eq:deletion-layer}, for a satisfiable formula $\Psi$ on $V$, $R\subseteq V$, $j\ge0$, and $h:\{-1,+1\}^V\to\R$, define the nonnegative quadratic form (vanishing on constants, with $\Xi(\Psi,R,j)$ from \pref{def:layers})
\[
 Q^{\mathrm{Diff}}_{\Psi,R,j}(h)=\frac{\mathrm{Diff}[h]^2}{\Xi(\Psi,R,j)^2}.
\]
We first prove by induction on the fixed integer $j\ge0$ that for every deterministic $s$-subset $I\subseteq[n]$,
\begin{equation}\label{eq:spin-products}
 \limsup_{n\to\infty}\E_\Psi\bigl[Q^{\mathrm{Diff}}_{\Psi,I,j}(\chi_I)\bigr]\le (k^2 2^{-k})^j k^{-s},
\end{equation}
for all fixed $s\ge0$, all fixed $C\ge0$, and all deterministic sequences satisfying $0\le m'\le\alpha_*n+C$ and $0\le\vartheta=o_n(1)$.
By symmetry, the expectation in \eqref{eq:spin-products} is unchanged when $I$ is uniform among $s$-subsets of $[n]$, independent of $\Psi$.

For $s=0$ (any $j\ge0$), we have $\chi_\varnothing=1$ and $\mathrm{Diff}[1]=0$. At $j=0$ and $s\ge1$, we apply \pref{lem:stationary-bias} with $J=\varnothing$ to both $\mu$ ($\vartheta=0$) and $\nu$ (using the symmetrized $I$). With $(\E_\mu[\chi_I]-\E_\nu[\chi_I])^2\le 2(\E_\mu[\chi_I])^2+2(\E_\nu[\chi_I])^2$, $\Xi(\Psi,I,0)=1$, and $\mathrm{Diff}[\chi_I]^2\le 4$ off the high-probability event, the limit superior is at most $4(\xi_k/32)^s\le k^{-s}$.

Now let $j,s\ge1$, and draw $v\sim\operatorname{Unif}([n])$ and a uniform $(s-1)$-subset $I_-$ of $[n]\setminus\{v\}$ so that $I=I_-\cup\{v\}$. Let $d$ be the number of clauses of $\Psi$ meeting $v$, and recall $W_v$ and $\partial v$ from \pref{sec:parity-induction}.
Whenever $\Psi$ is satisfiable, we apply \eqref{eq:restore} with $F=\{v\}$ and $h=\chi_I$; then $W_h=\chi_{I_-} W_v$.
By \eqref{eq:deletion-layer} and monotonicity of $\Xi(\Psi,R,j)$ in $R$,
\[
 \E_{\mu'}[W]\Xi(\Psi,I,j)\ge \Xi(\Psi',I_-\cup\partial v,j-1)\ge \Xi(\Psi',\partial v,j-1)\ge1.
\]
Write $\mathcal Q_1=Q^{\mathrm{Diff}}_{\Psi',I_-\cup\partial v,j-1}$ and $\mathcal Q_2=Q^{\mathrm{Diff}}_{\Psi',\partial v,j-1}$.
By \pref{lem:stationary-bias} with $s-1$ in place of $s$, there is a deterministic $\varepsilon_n=o_n(1)$ such that the event $\mathcal G_{\mathrm{stab}}$ (depending only on $\Psi$) that $\Psi$ is satisfiable and $\E_{I'}[(\E_\nu[\chi_{I'\cup\{w\}}])^2]\le k^{1-s}+\varepsilon_n$ for every $w\in[n]$ (uniform $(s-1)$-subset $I'\subseteq[n]\setminus\{w\}$) holds with probability $1-o_n(1)$.

On $\mathcal G_{\mathrm{stab}}$, dividing \eqref{eq:restore} by $\E_{\mu'}[W]\Xi(\Psi,I,j)\ge1$ writes $\mathrm{Diff}[\chi_I]/\Xi(\Psi,I,j)=a_1-a_2+a_3$, with $|a_1|\le2$ ($|\chi_{I_-}W_v|\le1$), $|a_2|\le1$ ($W\in[0,1]$, $|\E_\nu[\chi_I]|\le1$), and $|a_3|\le|\varrho|\le2$. Since $(a_1-a_2+a_3)^2=(a_1-a_2)^2+a_3(2(a_1-a_2)+a_3)\le 2a_1^2+2a_2^2+8|a_3|$,
\[
 Q^{\mathrm{Diff}}_{\Psi,I,j}(\chi_I)
 \le 2\mathcal Q_1(\chi_{I_-} W_v)
   +2(\E_\nu[\chi_I])^2\mathcal Q_2(W)
   +8|\varrho|.
\]

On $\mathcal G_{\mathrm{stab}}$, we average over $I_-$ conditionally on $(\Psi,v)$, using that $\mathcal Q_2(W)\le 1$ (since $W\in[0,1]$ and $\Xi(\Psi',\partial v,j-1)\ge1$) is independent of $I_-$ and that $|\varrho|\le 4\vartheta c_{\mathrm{loc}}d$ (since $1-\mathrm{e}^{-2\vartheta c_{\mathrm{loc}}d}\le 2\vartheta c_{\mathrm{loc}}d$).
Taking expectations over $(\Psi,v)$ with $\E_{\Psi,v}[d]=km'/n=O_k(1)$, bounding $Q^{\mathrm{Diff}}_{\Psi,I,j}(\chi_I)\le 4$ on $\mathcal G_{\mathrm{stab}}^c$, and dropping $\ind[\mathcal G_{\mathrm{stab}}]\le 1$ on the nonnegative right-hand side, we obtain
\begin{equation}\label{eq:stab-step}
 \E_{\Psi,v,I_-}\bigl[Q^{\mathrm{Diff}}_{\Psi,I,j}(\chi_I)\bigr]\le
 2\E_{\Psi,v,I_-}\bigl[\mathcal Q_1(\chi_{I_-} W_v)+k^{1-s}\mathcal Q_2(W)\bigr]+o_n(1).
\end{equation}

Fix $v$, $I_-$, and the indices of the $d$ clauses meeting $v$; by \pref{sec:prelim-local}, $\Psi'$ consists of $m'-d$ independent uniform $k$-clauses on $[n]\setminus\{v\}$.
Fix an integer $L\ge s$ (so $L\le(n-k+1)/k^2$ for large $n$), and set $S_1=I_-\cup\partial v$ and $S_2=\partial v$. Given the exterior tuples, each $\mathcal Q_i$ ($i\in\{1,2\}$) is independent of all signs of the $d$ clauses meeting $v$, vanishes on constants, is at most four on parities ($|\mathrm{Diff}'[\chi_U]|\le2$, $\Xi(\Psi',S_i,j-1)\ge1$), and for every $U\subseteq S_i$ with $|U|\le L$ satisfies
\[
 \E\bigl[\mathcal Q_i(\chi_U)\mid\text{exterior tuples}\bigr]
 \le A k^{-|U|}+o_n(1),\qquad A=(k^2 2^{-k})^{j-1}.
\]
Indeed, seed monotonicity ensures $\mathcal Q_i(\chi_U)\le Q^{\mathrm{Diff}}_{\Psi',U,j-1}(\chi_U)$, and we apply the induction hypothesis at $j-1$ on $n-1$ variables with offset $C+\alpha_*$ (since $m'-d\le\alpha_*(n-1)+C+\alpha_*$); the $o_n(1)$ error is uniform over $0\le d\le m'$ (otherwise a worst $d$ for each $n$ contradicts the hypothesis) and $|U|\le L$.

Applying \pref{lem:sign-average} with $N=n$, this $A$, $A_0=o_n(1)$, and $\mathcal Q_1,\mathcal Q_2$, averaging over $(v,I_-)$ and the incident clause indices, and substituting into \eqref{eq:stab-step} bounds the limit superior in \eqref{eq:spin-products} by
\[
 32\cdot 2^{-k}A k^{1-s}+8\cdot2^{-(L-s+1)/(k-1)}.
\]
As $32\cdot2^{-k}Ak^{1-s}=(32/k)(k^22^{-k})^jk^{-s}\le(k^22^{-k})^jk^{-s}$ ($k\ge32$), letting $L\to\infty$ proves \eqref{eq:spin-products}.

Next, by \cref{lem:excess,lem:counts} with $\mathcal R=\{I\}$, $b=j$ for fixed $j\ge\max\{1,s\}$, and reweighting parameter $0$, the formula $\Psi$ is satisfiable and $\Xi(\Psi,I,j)\le\mathrm{e}^{kj/16}$ except with probability $\mathrm{e}^{-kj}+o_n(1)$. By Cauchy--Schwarz and \eqref{eq:spin-products} (using $|\mathrm{Diff}[\chi_I]|\le2$ off this event),
\[
 \limsup_{n\to\infty}\E_\Psi\bigl[|\mathrm{Diff}[\chi_I]|\bigr]
 \le \bigl(\mathrm{e}^{k/16} k2^{-k/2}\bigr)^j k^{-s/2}+2\mathrm{e}^{-kj}.
\]
Letting $j\to\infty$, the right-hand side vanishes for sufficiently large $k$; since $s\ge0$ was arbitrary, this proves $\E_\Psi[\ind[Z(\Psi)>0]\,|\mathrm{Diff}[\chi_U]|]=o_n(1)$ for every $U\subseteq I$. Expanding each indicator $\ind[\sigma_I=\tau]=\prod_{u\in I}(1+\tau_u\sigma_u)/2$ then shows $\E_\Psi[\ind[Z(\Psi)>0]\,\DTV{\mu_I}{\nu_I}]=o_n(1)$, proving \pref{lem:fixed-set}.
\end{proof}
\end{manuscriptpart}

\begin{manuscriptpart}
\subsection{Normal relaxed solutions}\label{sec:repair-typical-proof}

To prove \pref{lem:repair-typical}, we obtain the incident-clause and layer-size bounds from \pref{lem:counts}, expose each $F$ to bound failing assignments via disjoint bad triples and \pref{lem:bias-product}, and sum over $F$.

\begin{proof}[Proof of \pref{lem:repair-typical}]
Let $b$, $\Psi$, and $R$ be as in \pref{lem:layer-extension}, and condition on $R$ (which is independent of $\Psi$).
Each set $F\in\mathcal F$ has $|F|\le 4b$ and is attached to one of the at most $n\le\mathrm{e}^{kb}\le\mathrm{e}^{10kb}$ seed sets $R\cup\{w\}$ (as $b\ge(\ln n)/k$), each of size at most $3k^2b+1\le 5k^2b$.
Applying \pref{lem:counts} to $\Psi$ with $5b\le\kappa_0 n$ (by \eqref{eq:gamma-small}) in place of $b$ and $\vartheta=0$, the probability that $\mathcal G_{\mathrm{ex}}$ holds for $\Psi$ while some $F\in\mathcal F$ violates either $m_\Psi(F)\le\Delta_k b$ or $|\mathcal X_F|=2^{|F|}Z(\Psi-F)\le\mathrm{e}^{5kb/16}Z(\Psi)$ is at most $\mathrm{e}^{-5kb}\le n^{-5}$.
Let $\mathcal G_{\mathrm{typ}}$ be the intersection of $\mathcal G_{\mathrm{rep}}$ and the event that both bounds above hold for all $F\in\mathcal F$.

To bound $|\mathcal B|$, fix a deterministic $F\subseteq[n]$ with $|F|\le 4b$ and condition on $\mathcal I_F$, which consists of $\Psi-F$ and the indices and signed literals on $F$ of the clauses meeting $F$ (\pref{sec:prelim-local}). Let $\mathcal G_{\mathrm{exp}}(F)$ require $F\in\mathcal F$, $m_\Psi(F)\le\Delta_k b$, $\operatorname{ex}_\Psi(F)\le 11|F|/10$, and average local uniformity of $\Psi-F$ with exceptional mass at most $\mathrm{e}^{-\kappa n}$ (\pref{def:locally-uniform}). Then $\mathcal I_F$ determines $\mathcal G_{\mathrm{exp}}(F)$. We list the exterior occurrences of each clause meeting $F$ in an independent uniform random order. On $\mathcal G_{\mathrm{exp}}(F)$ there are at most $k\Delta_k b$ of them, with $n_0 k\Delta_k b\le 2^{-k}(n-|F|)$ by \eqref{eq:gamma-small} ($|F|\le 4b\le n/2$), and by \pref{sec:prelim-local}, given all other occurrences, each exterior occurrence of a clause $c$ meeting $F$ is uniform among the $n-|F|-(k-k_c(F))+1\ge(n-|F|)/2$ remaining variables for large $n$.

Fix $\sigma\in\mathcal X_F$ with $\mathrm{Bias}_{\Psi-F}(\sigma_{[n]\setminus F})\le\xi_k(n-|F|)$; with $\widehat\beta$ as before \pref{lem:bias-product}, call an exterior occurrence \emph{bad} if it is not good ($\widehat\beta>k^{-2}$), counting repeated variables separately. By \pref{lem:bias-product} with $\theta=\xi_k$ (as $2\cdot2^{-k}\le\xi_k^2$) and Markov's inequality for $\prod\widehat\beta^2$, with $\zeta=4k^4\xi_k$, any prescribed $t$ occurrences are all bad with conditional probability (given $\mathcal I_F$) at most $\zeta^t$.

Let $g_c=g_c(F,\sigma)$ and let $h_c$ be the number of bad exterior occurrences of $c$. Then $k-g_c=k_c(F)+h_c$, and since $k_c(F)\ge1$ and $h_c-2\le 3\lfloor h_c/3\rfloor$, each term satisfies $(k-g_c-3)_+\le k_c(F)-1+3\lfloor h_c/3\rfloor$, so summing over all clauses meeting $F$ shows $\sum_{c\text{ meeting }F}(k-g_c-3)_+\le\operatorname{ex}_\Psi(F)+3\sum_{c\text{ meeting }F}\lfloor h_c/3\rfloor$.
Here $\operatorname{ex}_\Psi(F)\le 22b/5$, so a violation of part~\conditionref{item:repair-normal} requires $3000b$ disjoint triples of bad occurrences, each triple within a single clause.
There are at most $N_{\mathrm{tr}}=\lfloor\Delta_k b\rfloor k(k-1)(k-2)/6$ candidate triples, so a union bound over disjoint choices bounds the failure probability by
\[
 \binom{N_{\mathrm{tr}}}{3000b}\zeta^{9000b}
 \le\left(\frac{\mathrm{e}\Delta_k\binom{k}{3}\zeta^3}{3000}\right)^{3000b}
 \le\mathrm{e}^{-1000kb},
\]
since the logarithm of the base is $-(\ln 2)k/2+O(\ln k)\le -k/3$.

Set $\mathcal B(F)=\{\sigma\in\mathcal X_F:\text{part~\conditionref{item:repair-normal} fails}\}$ on $\mathcal G_{\mathrm{exp}}(F)$ and $\mathcal B(F)=\varnothing$ otherwise. At most an $\mathrm{e}^{-\kappa n}\le\mathrm{e}^{-1000kb}$ fraction of $\mathcal X_F$ exceeds the bias threshold ($\kappa n\ge 10k\Delta_k b$ by \eqref{eq:gamma-small}), so $\E[|\mathcal B(F)|/|\mathcal X_F|\mid\mathcal I_F]\le 2\mathrm{e}^{-1000kb}$ on $\mathcal G_{\mathrm{exp}}(F)$.

Set $\mathcal B=\bigcup_{|F|\le 4b}\mathcal B(F)$. On $\mathcal G_{\mathrm{typ}}$, every $F\in\mathcal F$ satisfies $\mathcal G_{\mathrm{exp}}(F)$, so part~\conditionref{item:repair-normal} holds outside $\mathcal B$. By \eqref{eq:attached-count} ($J_0=\varnothing$, $m_0=\Delta_k b$) summed over the $n\le\mathrm{e}^{kb}$ seed sets $R\cup\{w\}$, at most $\mathrm{e}^{kb}q^{-4b}k^b\le\mathrm{e}^{4kb}$ sets $F$ satisfy $\mathcal G_{\mathrm{exp}}(F)$, since each contributes at least $q^{4b}$ ($1+4\ln 2<4$). Taking ratios to be zero off their events, on $\mathcal G_{\mathrm{typ}}$ we have $|\mathcal B|\le\sum_{|F|\le4b}|\mathcal B(F)|$ and $|\mathcal X_F|\le\mathrm{e}^{5kb/16}Z(\Psi)$ when $\mathcal B(F)\ne\varnothing$. Dropping $\ind[\mathcal G_{\mathrm{typ}}]$ and applying the tower property with the two bounds above shows
\[
 \E\left[\ind[\mathcal G_{\mathrm{typ}}]\frac{|\mathcal B|}{Z(\Psi)}\right]
 \le\mathrm{e}^{5kb/16}\sum_{|F|\le 4b}\E\left[\ind[\mathcal G_{\mathrm{exp}}(F)]\frac{|\mathcal B(F)|}{|\mathcal X_F|}\right]
 \le 2\mathrm{e}^{(5/16+4-1000)kb}
 \le\mathrm{e}^{-950kb}.
\]

By Markov's inequality, $\mathcal G_{\mathrm{typ}}$ holds while $|\mathcal B|$ exceeds $2^{-10^2 kb}Z(\Psi)$ with probability at most $2^{10^2 kb}\mathrm{e}^{-950kb}\le n^{-800}$.
Hence, conditionally on $R$, $\mathcal G_{\mathrm{rep}}$ holds while the conclusion of \pref{lem:repair-typical} fails with probability at most $n^{-5}+n^{-800}\le n^{-4}$, and averaging over $R$ proves \pref{lem:repair-typical}.
\end{proof}
\end{manuscriptpart}

\end{document}